\pdfoutput=1
\documentclass[aps,prl,twocolumn,nofootinbib,noeprint,superscriptaddress,floatfix,10pt]{revtex4-2}
\usepackage{amsmath,amssymb,amsfonts}
\usepackage{amsthm}
\usepackage{bm}
\usepackage{booktabs}
\usepackage{dsfont}
\usepackage{graphicx}
\makeatletter
\newcommand{\includegraphicsnogroup}[2][]{%
    \begingroup
    \ifdefined\Gread@transgroupfalse
        \let\Gread@transgrouptrue\Gread@transgroupfalse
    \fi
    \includegraphics[#1]{#2}%
    \endgroup
}
\makeatother
\graphicspath{{./}{fig/}}
\usepackage{mathtools,mleftright}
\mleftright
\usepackage{xcolor}
\usepackage[ruled,linesnumbered]{algorithm2e}
\SetKwComment{Comment}{\quad$\triangleright$\ }{}
\SetCommentSty{textit}
\usepackage{hyperref}

\hypersetup{
    colorlinks=true,
    linkcolor=blue!55!black,
    citecolor=blue!55!black,
    urlcolor=blue!55!black,
    bookmarksdepth=2
}

\newtheorem{theorem}{Theorem}
\newtheorem{proposition}{Proposition}
\newtheorem{lemma}{Lemma}
\newtheorem{corollary}{Corollary}

\DeclareMathOperator{\Tr}{Tr}
\DeclareMathOperator{\Var}{Var}
\DeclareMathOperator{\score}{score}
\DeclareMathOperator{\poly}{poly}
\DeclareMathOperator{\MAE}{MAE}
\DeclareMathOperator{\MaxCut}{MaxCut}
\DeclareMathOperator{\popcount}{popcount}
\DeclareMathOperator{\diag}{diag}
\DeclareMathOperator{\Span}{span}
\DeclareMathOperator{\pr}{pr}
\DeclareMathOperator{\SE}{SE}
\newcommand{\ket}[1]{\lvert #1\rangle}
\newcommand{\bra}[1]{\langle #1\rvert}
\newcommand{\braket}[1]{\langle #1\rangle}
\newcommand{\bbE}{\mathbb{E}}
\newcommand{\bbF}{\mathbb{F}}
\newcommand{\bbP}{\mathbb{P}}
\newcommand{\bbR}{\mathbb{R}}
\newcommand{\bbZ}{\mathbb{Z}}
\newcommand{\rme}{\mathrm{e}}
\newcommand{\rmd}{\mathrm{d}}
\newcommand{\rmi}{\mathrm{i}}
\newcommand{\rmF}{\mathrm{F}}
\newcommand{\rmH}{\mathrm{H}}
\newcommand{\rmP}{\mathrm{P}}
\newcommand{\rmS}{\mathrm{S}}
\newcommand{\rmc}{\mathrm{c}}
\newcommand{\rmr}{\mathrm{r}}
\newcommand{\rmw}{\mathrm{w}}
\newcommand{\sfA}{\mathsf{A}}
\newcommand{\whE}{\widehat{E}}
\newcommand{\cB}{\mathcal{B}}
\newcommand{\cC}{\mathcal{C}}
\newcommand{\cG}{\mathcal{G}}
\newcommand{\cM}{\mathcal{M}}
\newcommand{\cO}{\mathcal{O}}
\newcommand{\cR}{\mathcal{R}}
\newcommand{\cS}{\mathcal{S}}
\newcommand{\Cliff}{\mathcal{C}\!\ell}
\def\I2{I\otimes I}
\newcommand{\CX}{\mathrm{CNOT}}
\newcommand{\SW}{\mathrm{SWAP}}
\newcommand{\IS}{\mathrm{iSWAP}}
\newcommand{\CZ}{\mathrm{CZ}}

\newcommand{\eref}[1]{Eq.~\eqref{#1}}
\newcommand{\Eref}[1]{Equation~\eqref{#1}}
\newcommand{\fref}[1]{Fig.~\ref{#1}}
\newcommand{\Fref}[1]{Figure~\ref{#1}}
\newcommand{\sref}[1]{Sec.~\ref{#1}}
\newcommand{\Sref}[1]{Section~\ref{#1}}
\newcommand{\thref}[1]{Theorem~\ref{#1}}
\newcommand{\pref}[1]{Proposition~\ref{#1}}
\newcommand{\coref}[1]{Corollary~\ref{#1}}
\newcommand{\tabref}[1]{Table~\ref{#1}}
\newcommand{\aref}[1]{Appendix~\ref{#1}}
\newcommand{\smref}[1]{SM Sec.~\ref{#1}}
\newcommand{\Algref}[1]{Algorithm~\ref{#1}}
\newcommand{\rcite}[1]{Ref.~\cite{#1}}

\newcommand{\setappendixequation}[1]{\setcounter{equation}{0}\renewcommand{\theequation}{#1\arabic{equation}}\renewcommand{\theHequation}{#1\arabic{equation}}}
\makeatletter
\newcommand{\EMappendixlabel}[2]{\phantomsection\def\@currentlabel{#1}\label{#2}\setappendixequation{#1}}
\newcommand{\EMappendix}[3]{\noindent\EMappendixlabel{#1}{#2}\emph{Appendix #1: #3.}\ }
\newenvironment{EMproof}[1]{\par\pushQED{\qed}\normalfont\noindent\emph{#1.}\ \ignorespaces}{\popQED\par}
\makeatother
\newcommand{\Ftwo}{\bbF_2}
\newcommand{\Sp}{\mathrm{Sp}}
\newcommand{\cA}{\mathcal{A}}
\newcommand{\cN}{\mathcal{N}}
\newcommand{\cP}{\mathcal{P}}
\newcommand{\cW}{\mathcal{W}}
\newcommand{\cX}{\mathcal{X}}
\newcommand{\Zsub}{\mathcal Z}
\newcommand{\lref}[1]{Lemma~\ref{#1}}
\DontPrintSemicolon

\begin{document}
\let\originaladdcontentsline\addcontentsline
\renewcommand{\addcontentsline}[3]{}

\newcommand{\papertitle}{Joint Optimization of Shallow Clifford Measurements for Molecular Energy Estimation}
\title{\papertitle}
\author{Luyu Lu}
\affiliation{State Key Laboratory of Surface Physics, Department of Physics, and Center for Field Theory and Particle Physics, Fudan University, Shanghai 200433, China}
\affiliation{Institute for Nanoelectronic Devices and Quantum Computing, Fudan University, Shanghai 200433, China}
\affiliation{Shanghai Research Center for Quantum Sciences, Shanghai 201315, China}

\author{Wen-Yuan Liu}
\email{wyliu@zju.edu.cn}
\affiliation{Institute for Advanced Study in Physics and School of Physics, and Zhejiang Key Laboratory of Micro-nano Quantum Chips and Quantum Control, Zhejiang University, Hangzhou 310027, China}

\author{Huangjun Zhu}
\email{zhuhuangjun@fudan.edu.cn}
\affiliation{State Key Laboratory of Surface Physics, Department of Physics, and Center for Field Theory and Particle Physics, Fudan University, Shanghai 200433, China}
\affiliation{Institute for Nanoelectronic Devices and Quantum Computing, Fudan University, Shanghai 200433, China}
\affiliation{Shanghai Research Center for Quantum Sciences, Shanghai 201315, China}
\affiliation{Hefei National Laboratory, Hefei 230088, China}
\date{\today}

\begin{abstract}
Estimating molecular energies on quantum computers requires coordinating circuit selection with shot allocation. From a state-independent confidence bound, we derive marginal gains that guide both tasks and concentrate shots on a compact circuit library. Optimal continuous shot fractions are independent of the total budget and can be rounded once to construct a repeatable batch. At depth two and beyond, sequential gate fixing can obscure interlayer dependencies induced by overlapping light cones and favor identity gates in the deepest two-qubit layer. We instead optimize a smooth product ensemble of Clifford circuits jointly across layers using exact tensor-network gradients. Conditional projection then yields a deterministic circuit without decreasing the expected score. Across seven molecules with $8$--$20$ qubits, our method reduces the estimated shot count for chemical accuracy relative to product-basis ShadowGrouping by a median of $55\%$ at depth two and $64\%$ at depth three (up to a factor of $8.1$), while cutting the number of distinct circuits on HCl by over two orders of magnitude.
\end{abstract}

\maketitle
\clubpenalty=10000
\widowpenalty=10000
\renewcommand{\topfraction}{0.92}
\renewcommand{\textfraction}{0.08}
\renewcommand{\floatpagefraction}{0.82}
\raggedbottom

\emph{Introduction}---Estimating the energy $E_\rho=\Tr(\rho H)$ of an unknown $n$-qubit state $\rho$ for a molecular or many-body Hamiltonian $H$ is central to variational quantum algorithms, quantum chemistry, and quantum simulation~\cite{PeruzzoEtAl14VQE,KandalaEtAl17Hardware}. Since $H$ typically contains hundreds or thousands of noncommuting Pauli terms, measuring each term separately can require prohibitively many shots~\cite{WeckerHT15,HugginsEtAl21LowRank}. Joint measurement of commuting Pauli terms via grouping or classical shadows lowers the shot count~\cite{VerteletskyiYI20QWC,HuangKP20,HadfieldEtAl20LBCS,WuEtAl23}.

\begin{figure*}[!t]
    \centering
    \includegraphicsnogroup[width=\textwidth]{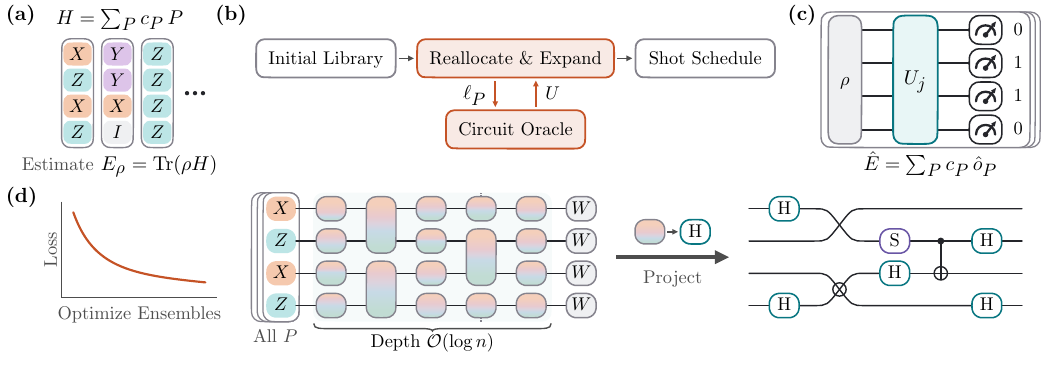}
    \caption{Overview of the measurement-schedule framework and shallow
    Clifford circuit oracle.
    (a)~Estimating the energy of an unknown state $\rho$ from the Pauli
    expansion of the Hamiltonian $H$. Jointly measuring the globally commuting strings $XZXZ$ and
    $ZZZZ$ requires an entangled basis.
    (b)~From an initial library, the outer loop alternates shot
    reallocation with oracle queries using marginal gains $\ell_P$ to
    seek a circuit $U$ maximizing total gain. Adding circuits scoring
    above $1$ concentrates shots onto a compact set to form a shot
    schedule, which reduces to a single repeatable batch for our confidence
    bound.
    (c)~Over many shots on independent copies of $\rho$,
    computational-basis readout after each circuit $U_j$ gives parity
    samples for every string diagonalized by $U_j$, whose averages form
    the empirical energy estimate.
    (d)~Our shallow Clifford oracle jointly optimizes a smooth gate
    ensemble across layers (left) via a tensor network linking all
    strings $P$ to a diagonal readout boundary $W$ (center), and projects
    each gate into a deterministic circuit $U$ (right). The schematic loss
    curve shows the negative expected score.}
    \label{fig:overview}
\end{figure*}

The depth of the measurement circuit governs which commuting sets can be measured together. Without entangling gates, product-basis measurements access only qubit-wise commuting sets and miss globally commuting pairs such as $XZXZ$ and $ZZZZ$ [\fref{fig:overview}(a)]. At the opposite extreme, general Clifford circuits diagonalize any commuting Pauli set, but can require nonlocal gates and a circuit depth that grows with system size~\cite{YenVI20FC,CrawfordEtAl21,YenGI23Deterministic}. Shallow Clifford circuits of depth $D=\cO(\log n)$ bridge these two regimes~\cite{HuChoiYou23,IppolitiEtAl23,HuEtAl25RobustShallow} while remaining classically tractable via tensor networks~\cite{AkhtarHuYou23,BertoniEtAl24}. In these randomized ensembles, however, the distribution of circuits is independent of the Hamiltonian $H$, so shots may be spent on Pauli terms that contribute little to the energy.

Tailoring measurements to $H$ requires choosing both the circuits and their shot counts, yet many methods treat these decisions separately or greedily. Some methods first construct a circuit library and then allocate shots~\cite{LiEtAl25ROGS,MillerEtAl24HT}, whereas ShadowGrouping~\cite{GreschK25} and derandomized shadows~\cite{HuangKP21,VanKirk24DSS} construct settings one shot at a time without revisiting earlier choices. At large budgets, such shot-by-shot schedules can accumulate hundreds of thousands of distinct circuits. Recent work accelerates ShadowGrouping and relates its greedy allocation to global optimization over the generated groups, but remains restricted to local Pauli bases~\cite{MurtaEtAl26FastPauli}. Other approaches coordinate circuit selection and shot allocation using product bases~\cite{ZhangEtAl23CLBCS,ZhaoEtAl26VGMC} or train generative models for a fixed shot budget~\cite{Dai26FlowMeas}. The former cannot exploit entangling measurements, while the latter does not address the construction of a single batch for repeated use at different budgets.

A separate challenge arises within a circuit with multiple entangling layers. The benefit of a gate depends on the gates in other layers, yet sequential methods such as derandomized shallow shadows~\cite{VanKirk24DSS} fix one gate at a time while averaging over the unfixed gates. This can obscure the benefit of coordinated choices and limit the gain from added depth.

Here, we unify schedule design and shallow circuit search around a state-independent confidence bound (\fref{fig:overview}). Marginal gains derived from the bound guide both the selection of new circuits and the reallocation of shots among existing circuits. We show that an optimal continuous allocation can be realized using a compact set of circuits and that its optimal shot fractions are independent of the total budget. Thus, one can construct a measurement batch once and repeat it without reoptimization. To exploit entangling gates, we optimize a smooth product ensemble jointly across all layers using exact tensor-network gradients. We then project the optimized ensemble onto a deterministic circuit without decreasing the expected score.

Across seven molecular Hamiltonians on $8$--$20$ qubits, joint optimization consistently outperforms sequential gate fixing at matched depth. Relative to product-basis ShadowGrouping~\cite{GreschK25}, a repeatable batch reduces the estimated shot count for chemical accuracy by a median of $55\%$ at depth two and $64\%$ at depth three. Proofs, algorithmic details, and additional benchmarks appear in the End Matter and Supplemental Material (SM).

\emph{Confidence bound and shot allocation}---To estimate the energy $E_\rho=\Tr(\rho H)$, we expand $H=\sum_{P\in\cM}c_P P$ over a nonempty set $\cM$ of nonidentity $n$-qubit Pauli strings with real nonzero coefficients $c_P$; any identity term contributes a known constant and is omitted. In a fixed $b$-shot schedule, each shot applies a prescribed Clifford circuit $U$ to an independent copy of $\rho$ and measures it in the computational basis [\fref{fig:overview}(c)]. Whenever $UPU^\dagger$ is diagonal (a signed product of $I$ and $Z$ operators), we say that $U$ \emph{hits} $P$, and the readout yields a $\pm 1$ parity sample with expectation $\Tr(\rho P)$. Write $h(U,P)=1$ for a hit and $0$ otherwise. A schedule \emph{covers} $H$ if it hits each $P\in\cM$ in $N_P\ge 1$ shots. Averaging those $N_P$ samples gives an estimate $\widehat o_P$ of $\Tr(\rho P)$. From these estimates and hit counts, we define the empirical energy estimator $\whE$ and a state-independent bound $\sigma$ on its standard deviation by
\begin{equation}
    \whE=\sum_{P\in\cM}c_P\widehat o_P,
    \qquad
    \sigma=\sum_{P\in\cM}\frac{|c_P|}{\sqrt{N_P}}.
    \label{eq:grouped-estimator}
\end{equation}

\begin{theorem}[Confidence bound]
\label{thm:confidence}
For any state $\rho$ and any fixed covering schedule on independent copies of $\rho$, the estimator $\whE$ in \eref{eq:grouped-estimator} is unbiased and satisfies, for every $\epsilon>0$,
\begin{equation}
    \Var\bigl(\whE\bigr)\le\sigma^2,
    \qquad
    \bbP\bigl(|\whE-E_\rho|\ge\epsilon\bigr)
       \le 2\rme^{-\epsilon^2/(2\sigma^2)}.
    \label{eq:energy-tail}
\end{equation}
\end{theorem}

\begin{figure*}[!t]
    \centering
    \includegraphics[width=\textwidth]{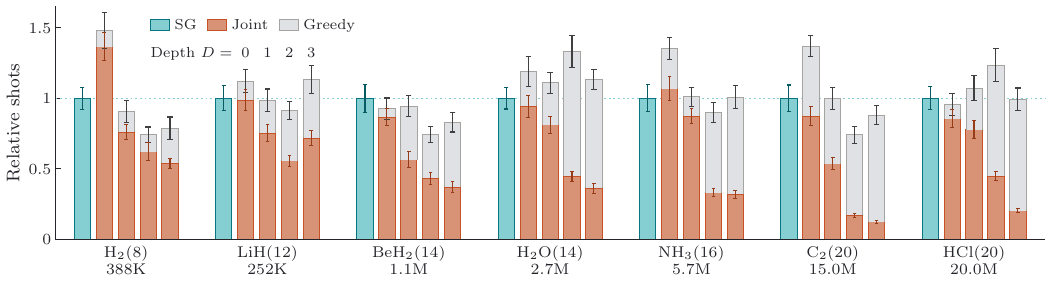}
    \caption{Shots required for chemical accuracy ($1.6$~mHa) on seven
    molecules, relative to product-basis ShadowGrouping (\textsf{SG}).
    Each label gives the qubit count in parentheses and the \textsf{SG}
    shot count below in thousands (K) or millions (M).
    For each molecule, the teal bar marks \textsf{SG} at $1$ (dotted
    line). The remaining bars show depths $D=0$--$3$ from left to right,
    as labeled for LiH. At each depth, the orange bar shows
    joint ensemble optimization (\textsf{Joint}), and the full height
    shows gate-by-gate fixing (\textsf{Greedy}).
    Error bars show $\pm 1$ standard error (End Matter).}
    \label{fig:benchmark}
\end{figure*}

The proof of \thref{thm:confidence} in \aref{app:proof-confidence} uses independence across shots and allows arbitrary correlations between the Pauli outcomes within each shot. The bound $\sigma$ coincides with the objective of ShadowGrouping~\cite{GreschK25}. Sharper confidence bounds and related loss functions are discussed in \smref{sec:sm-confidence}.

Consider a finite covering library $\cB=\{U_1,\ldots,U_J\}$ of Clifford circuits. Finding optimal integer shot counts is NP-hard in general, even for a supplied library of polynomial size (\smref{app:complexity}). We therefore relax the counts to continuous fractions $q_j\ge0$ that sum to $1$. Define the fraction $\eta_P$ of shots hitting $P$, called its hit rate, and the objective $f$ by
\begin{equation}
    \eta_P=\sum_{j=1}^Jq_jh(U_j,P),\qquad
    f(\eta)=\sum_{P\in\cM}\frac{|c_P|}{\sqrt{\eta_P}}.
    \label{eq:main-rate}
\end{equation}
Here, $\eta=(\eta_P)_{P\in\cM}$ has positive entries for a covering allocation. We call $h_U=(h(U,P))_{P\in\cM}$ the hit vector of $U$. Substituting $N_P=b\eta_P$ into \eref{eq:grouped-estimator} yields $\sigma=b^{-1/2}f(\eta)$. Minimizing $f$ over the attainable hit rates is a convex optimization problem. More importantly, the optimal fractions are independent of the budget $b$, so one can round them once to construct a covering batch of $b_0$ shots. Repeating this batch preserves its hit rates while reducing $\sigma$ as $b^{-1/2}$. At most $K-1$ extra shots suffice to match the continuous loss of an allocation supported on $K$ circuits (\smref{app:price-rounding}). This contrasts with exponential derandomization bounds~\cite{HuangKP21,VanKirk24DSS}, which are tied to a preset accuracy or budget.

To guide shot reallocation and circuit selection, we define the marginal gain $\ell_P$ as the negative derivative of $f$ with respect to $\eta_P$. A term with a larger coefficient magnitude or a lower hit rate receives a higher priority. The sum of gains over all terms hit by a circuit, normalized by its average over the current allocation, defines the score:
\begin{equation}
    \ell_P=\frac{|c_P|}{2\eta_P^{3/2}},
    \qquad
    \score(U;\eta)=\frac{\sum_{P\text{ hit by }U}\ell_P}{\sum_{P\in\cM}\eta_P\ell_P}.
    \label{eq:prices}
\end{equation}

The denominator in \eref{eq:prices} is the current average gain, equal to $f(\eta)/2$. For a covering hit-rate vector $\eta$ on $\cB$, write $s_{\max}=\max_{U\in\cB}\score(U;\eta)$ and denote the minimum of $f$ by $f^\star_{\cB}$.

\begin{theorem}[Schedule optimization]
\label{thm:score}
On any finite covering library $\cB$, the minimizing hit-rate vector $\eta^\star$ is unique and realizable with at most $|\cM|$ circuits. A covering allocation is optimal on $\cB$ if and only if \mbox{$s_{\max}=1$}. Adding a circuit $U\notin\cB$ strictly lowers the minimum if and only if $\score(U;\eta^\star)>1$.
\end{theorem}

More generally, the maximum score certifies the quality of any covering allocation:
\begin{equation}
    f(\eta)s_{\max}^{-1/2}\le f^\star_{\cB}\le f(\eta).
    \label{eq:score-certificate}
\end{equation}

The score criterion in \thref{thm:score} guides both steps of our schedule optimization [\fref{fig:overview}(b)]. On a fixed library, a majorization--minimization (MM) update adjusts shot fractions to favor higher-scoring circuits. Starting with positive fractions on all circuits with nonzero hit vectors, the update converges to the optimal hit rates (\aref{app:proof-score}). To expand the library, we seek a circuit with a score above $1$. Exact search is NP-hard even for product measurements (\smref{app:complexity}), so we use a heuristic search routine, or oracle. At a library optimum, finding a circuit scoring above $1$ guarantees strict improvement, whereas failing to find one does not certify global optimality.

\emph{Joint search for shallow Clifford circuits}---We use a brickwall layout on a periodic chain of even length $n\ge4$. The circuit consists of $D$ alternating layers of disjoint gates on nearest-neighbor pairs, with layers of one-qubit Clifford gates at all boundaries. Only the two-qubit layers contribute to the depth $D$. At $D=0$, the circuit defines a product basis; at $D=1$, each pair can be measured in a product or rotated Bell basis~\cite{Ippoliti24BellShadows}.

At depth $D\ge2$, overlapping light cones couple gates across layers. Conjugation by a two-qubit gate can spread the support of a Pauli operator to another qubit. The layout bounds this spread by the forward light cone of the initial support. When successive two-qubit layers overlap, the changes propagate along the chain and determine whether the resulting Pauli string is diagonal. Thus, the usefulness of a gate in one layer can depend strongly on the gates in another. For example, on four qubits, the strings $XZXZ$ and $ZZZZ$ commute globally but anticommute on each pair in either of the two brickwall matchings. They cannot be measured together at depth one. A circuit of depth two can measure both together with the string $IIYY$. With a competing target $YYXI$, however, fixing the second-layer gates first while averaging over the other gates can favor identity gates in that layer and miss $XZXZ$ (\aref{app:em-oracle}).

To account for such dependencies, we assign a probability distribution to each gate slot. Sampling the slots independently defines a product ensemble $\Pi$ of Clifford circuits [\fref{fig:overview}(d)]. Although slots are sampled independently, their distributions are optimized jointly to maximize the expected circuit score.

The search space can be reduced without losing measurement power: six one-qubit Clifford gates representing the permutations of the Pauli axes and four two-qubit gates ($\I2$, $\CX$, $\SW$, and $\IS$) suffice on any fixed layout of this type. On a six-qubit ring, omitting $\IS$ rules out some measurements attainable at depth two (\smref{sec:app-cliff-depth}). For a product ensemble, averaging over the gate at each slot gives a local transfer tensor on unsigned Pauli labels. Contracting these tensors with the boundary for diagonal readout gives the hit probability of each Pauli string. We can thus compute the expected score and its gradient exactly in $\cO\left(|\cM|nD\,4^{2D}\right)$ operations for $D\ge1$ (\aref{app:em-oracle} and \smref{sec:app-tensor}). The gradient at one slot depends on the distributions in the other slots. Thus, the optimization accounts for their interactions before any gate is fixed.

After optimization, we fix the gates sequentially. For each slot, we choose the gate that maximizes the expected score conditional on the choices already made. This procedure, called conditional projection, never decreases the expectation and produces a deterministic circuit $U$ such that
\begin{equation}
    \score(U;\eta)\ge\bbE_{U'\sim\Pi}[\score(U';\eta)].
    \label{eq:score-projection}
\end{equation}
At a library optimum, an expected score above $1$ therefore guarantees a circuit that strictly improves the library. Retaining the better of the optimized and initial projections also guarantees at least the score of direct greedy projection from the same initial ensemble (\smref{sec:app-oracle-projection}). The optimization itself remains heuristic, rather than a certified solution to the circuit-search problem.

\begin{figure}[!tbp]
    \centering
    \includegraphics[width=0.96\columnwidth]{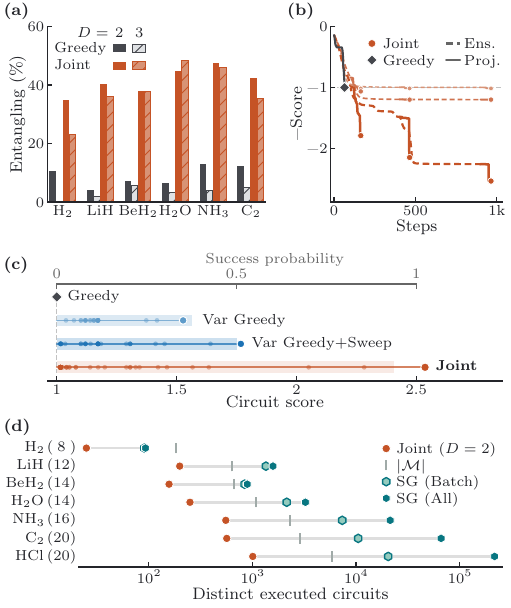}
    \caption{Deep-layer entanglement, single-call oracle performance, and
    circuit compression.
    (a)~Shot-weighted fraction of entangling gates ($\CX$ and
    $\IS$) in the deepest two-qubit layer across six molecules
    at $D=2$ and $D=3$.
    (b)~Single-call optimization of $-\score$ (improving below $-1$) on a
    fixed $D=2$ NH$_3$ library: three \textsf{Joint} runs follow
    ensemble updates (Ens., dashed) with projection branches (Proj.,
    solid) ending at deterministic circuits (dots), whereas deterministic
    \textsf{Greedy} stops at $-1$ (diamond).
    (c)~Same test over $64$ perturbed starts comparing \textsf{Joint},
    deterministic \textsf{Greedy} (diamond), and perturbed gate fixing
    without (\textsf{Var Greedy}) or with (\textsf{Var Greedy+Sweep})
    single-gate sweeps. Shaded bars show the success probability of
    improving the library (top axis); small and large dots mark
    individual and best improving scores (bottom axis).
    (d)~Distinct circuits in one $D=2$ \textsf{Joint} batch compared with
    the $|\cM|$ bound (\thref{thm:score}), and with \textsf{SG} over the
    same batch size [\textsf{SG (Batch)}] or up to chemical accuracy
    [\textsf{SG (All)}].}
    \label{fig:mechanism}
\end{figure}

\emph{Molecular benchmarks}---We simulate ideal measurements on a common reference state for each of seven molecular Hamiltonians ($8$--$20$ qubits, $184$--$5{,}834$ Pauli terms): H$_2$, LiH, BeH$_2$, H$_2$O, NH$_3$, C$_2$, and HCl. We estimate the shot count required for a mean absolute error (MAE) of $1.6$~mHa (millihartree), the conventional threshold for chemical accuracy. Within the same outer loop for shot reallocation at $D=0$--$3$, we compare \textsf{Greedy} (direct conditional projection) with \textsf{Joint} (ensemble optimization before projection), benchmarking both against product-basis ShadowGrouping (\textsf{SG}). The two methods share the gate alphabet and outer loop; their differences lie in the search for individual circuits. The errors are relative to the reference-state energy of the retained Hamiltonian, not the exact ground-state energy; the thresholds are empirical rather than confidence guarantees. Protocol details and fixed-shot comparisons with additional baselines, including derandomized shallow shadows~\cite{VanKirk24DSS}, appear in \aref{app:em-benchmarks} and \smref{app:numerics}.

Relative to \textsf{SG}, \textsf{Greedy} and \textsf{Joint} diverge sharply as circuit depth increases (\fref{fig:benchmark}). Across the seven molecules, the median \textsf{Greedy}-to-\textsf{SG} ratio shows little gain with depth ($1.19$, $1.00$, $0.90$, and $0.99$ for $D=0$--$3$) and worsens from $D=2$ to $D=3$ on five molecules. \textsf{Joint} already matches \textsf{SG} without entangling gates at $D=0$ (median ratio $0.94$), lowers this ratio monotonically to $0.76$, $0.45$, and $0.36$ at $D=1$--$3$, and outperforms \textsf{Greedy} in all $28$ matched-depth comparisons. Every molecule improves with each added layer except LiH at $D=3$. There, the deeper schedule still lowers $f(\eta)$, yet requires more shots on the reference state since $\sigma$ is a state-independent upper bound rather than the actual estimation error. The shot reductions relative to \textsf{SG} reach factors of $4.9$ on HCl and $8.1$ on C$_2$ at $D=3$, possibly because shallow entangling layers can jointly measure sets of long Jordan--Wigner strings that commute globally but not qubit-wise.

The limited improvement of \textsf{Greedy} with depth is accompanied by a loss of entangling gates in its deepest two-qubit layer [\fref{fig:mechanism}(a)]. Across six molecules (H$_2$ through C$_2$), the shot-weighted fraction of entangling gates ($\CX$ and $\IS$) in that layer drops to $0\%$--$13\%$ at $D=2$ and $D=3$, with $\I2$ accounting for $87\%$--$100\%$. In the same layers, \textsf{Joint} retains $23\%$--$48\%$ entangling gates, increasing the average number of hits per shot at $D=3$ by $32\%$--$69\%$.

To isolate the inner search in a single oracle query, we freeze the hit rates $\eta$ at an intermediate $D=2$ library for NH$_3$ [\fref{fig:mechanism}(b,c)]. Deterministic \textsf{Greedy} reaches only the break-even score of $1$ and leaves the library unimproved. Across $64$ paired perturbed starts, direct projection (\textsf{Var Greedy}) improves the library in $24$ runs, and adding cyclic single-gate sweeps (\textsf{Var Greedy+Sweep}) raises this count to $32$. \textsf{Joint} instead raises the expected score and projects it without loss [\eref{eq:score-projection}], improving the library in $60$ runs with a peak score of $2.54$. Thus, in this test, neither random restarts nor local single-gate sweeps match joint ensemble optimization.

Iterative shot reallocation also concentrates shots onto a compact set of circuits rather than appending settings shot by shot [\fref{fig:mechanism}(d)]. Across the seven molecules, a $D=2$ \textsf{Joint} batch keeps the number of distinct circuits below a third of the $|\cM|$ bound (\thref{thm:score}) and reduces this count over $b_0$ shots relative to \textsf{SG} by a factor of up to $20$. Repeating this batch reaches chemical accuracy without redesign or recompilation: on HCl, \textsf{Joint} uses roughly $10^3$ distinct circuits while \textsf{SG} uses over $2\times 10^5$, widening the reduction to a factor of more than $200$.

\emph{Discussion}---Our framework separates circuit search from shot allocation through marginal gains. The break-even criterion extends to differentiable convex objectives of hit rates with nonnegative gains and positive average gain (\smref{app:schedule}), while budget-independent fractions follow when the budget enters only as a positive scalar factor. Applications include estimation of gradients by parameter shifts, Hamiltonian moments~\cite{VanKirk24DSS}, and quantum subspace expansions~\cite{McCleanEtAl17QSE}. Optimizing the sharper confidence scale from \smref{sec:sm-confidence} may further reduce shot counts; objectives based on state-dependent covariances generally require knowledge of the state or estimates of its covariances. On hardware, the benefit of added depth must be weighed against gate and readout errors~\cite{ChenEtAl21RobustShadows,FariasEtAl25RobustUltraShallow,BriegerEtAl25ShadowStability}.

The classical cost of circuit design can be amortized over repeated batches, but exact contraction is exponential in depth. Faster search with certified bounds on the maximum score, as well as quantitative convergence rates for MM, remain important goals. Approximate contraction with correlated gate ensembles~\cite{VerstraeteMC08} may enable deeper circuits and higher-dimensional layouts; generative models~\cite{Dai26FlowMeas} may accelerate search across Hamiltonian families. Joint optimization can also be explored for matchgate measurements of Majorana monomials~\cite{ZhaoRM21Fermionic,WanEtAl23Matchgate} and measurements on multiple copies of a state~\cite{KingEtAl24TriplyEfficient,HuangEtAl22Advantage,HugginsEtAl21VirtualDistillation}.

\emph{Acknowledgments}---This work is supported by the Shanghai Science and Technology Innovation Action Plan (Grant No.~24LZ1400200), the National Natural Science Foundation of China (Grant No.~92576101), the Quantum Science and Technology--National Science and Technology Major Project (Grant No.~2024ZD0300101), and the National Key Research and Development Program of China (Grant No.~2022YFA1404204). \mbox{W.-Y.~Liu} acknowledges support from the National Natural Science Foundation of China (Grant Nos.~12534009 and 12674189).

\emph{AI Use Disclosure}---During the preparation of this work, the authors used several large language models (primarily ChatGPT, GLM, and DeepSeek, among others, across multiple releases) to assist with manuscript drafting, numerical and plotting code, and checking derivations and proof steps. All proofs, code, and text were independently verified by the authors, who take full responsibility for the manuscript.

\bibliography{ref}

% ===================== End Matter =====================
\section*{End Matter}
\let\addcontentsline\originaladdcontentsline

\EMappendixlabel{A}{app:proof-confidence}
\begin{EMproof}{Appendix A: Proof of \thref{thm:confidence} (Confidence bound)}
Although Pauli outcomes within a shot may be correlated, distinct shots are independent.
Write $w_P=|c_P|$, $h_{t,P}=h(U^{(t)},P)$, and let $o_{t,P}$ be the parity outcome in shot $t$ on a hit (zero otherwise). Here, $U^{(t)}$ is the circuit used in that shot. The hit count is $N_P=\sum_t h_{t,P}$. Write $\whE=\sum_{t=1}^b\whE_t$, where each shot contribution and its magnitude bound are
\begin{equation}
    \begin{split}
    \whE_t&=\sum_P\frac{c_Ph_{t,P}o_{t,P}}{N_P},\\
    W_t&=\sum_P\frac{w_Ph_{t,P}}{N_P}.
    \end{split}
    \label{eq:cert-shot}
\end{equation}
Each parity sample on a hit has mean $\Tr(\rho P)$, so summing the means gives $E_\rho$. Also, $|\whE_t|\le W_t$ and distinct shot outcomes are independent. Consequently, the variance is at most $\sum_tW_t^2$. The vector $(h_{t,P})_{t=1}^b$ has Euclidean norm $\sqrt{N_P}$. Applying the triangle inequality to the weighted sum $(W_t)_{t=1}^b$ gives
\begin{equation}
    \left(\sum_tW_t^2\right)^{1/2}\le\sum_P\frac{w_P}{N_P}\sqrt{N_P}=\sigma.
    \label{eq:em-envelope}
\end{equation}
Hoeffding's inequality for independent variables in intervals of width $2W_t$ gives the two-sided tail bound in \eref{eq:energy-tail}.
\end{EMproof}
Additional bounds that account for joint hits and the spectrum of each shot observable are established in \smref{sec:sm-confidence}.

\EMappendixlabel{B}{app:proof-score}
\begin{EMproof}{Appendix B: Proof of \thref{thm:score} (Schedule optimization)}
Recall that $h_U$ is the hit vector of $U$. The attainable hit rates on $\cB$ form the convex hull of these vectors.
Coverage ensures that some allocation has all hit rates positive. The loss $f$ diverges when any hit rate tends to zero and is strictly convex on the positive region. Since the convex hull is compact, $f$ has a unique minimizing hit-rate vector $\eta^\star$. Shifting a fraction $t$ of shots from any covering allocation toward $U$ changes its hit rates to $\eta(t)=(1-t)\eta+th_U$ and gives
\begin{equation}
    \left.\frac{\rmd f(\eta(t))}{\rmd t}\right|_{t=0^+}
    =\frac{1}{2}f(\eta)\bigl[1-\score(U;\eta)\bigr].
    \label{eq:em-dir-deriv}
\end{equation}
By convexity, an allocation is optimal precisely when every such derivative is nonnegative for $U\in\cB$. Indeed, every feasible direction is a weighted sum of directions toward the library circuits. By \eref{eq:main-rate}, averaging the numerator of \eref{eq:prices} with weights $q_j$ gives its denominator. The average score is therefore $1$, and this criterion is equivalent to \mbox{$s_{\max}=1$}; every circuit with positive fraction at an optimum then has score $1$.

All hit vectors with positive fraction at the optimum belong to the same affine hyperplane, on which all circuit scores equal $1$. Its dimension is at most $|\cM|-1$ because the vector of marginal gains is nonzero. By Carath\'eodory's theorem, any point in their convex hull has a representation with at most $|\cM|$ points. Indeed, if more points are used, they are affinely dependent, so the coefficients can be varied while preserving their sum and the represented vector until one coefficient vanishes. This gives the sparsity bound. Finally, applying the directional criterion on the enlarged library at $\eta^\star$ gives the insertion test: the newly added hit vector is $h_U$, and the derivative in its direction is negative precisely when $\score(U;\eta^\star)>1$.
\end{EMproof}

Applying Jensen's inequality with weights proportional to $|c_P|/\sqrt{\eta_P}$ gives the score certificate in \eref{eq:score-certificate}; the proof for general inverse powers and the stronger rank bound appear in \smref{app:schedule}.

\begin{figure}[!bp]
    \centering
    \includegraphics[width=\columnwidth]{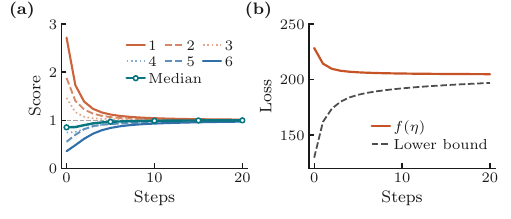}
    \caption{Fixed-library MM reallocation from uniform fractions on the
    executed $D=2$ NH$_3$ library ($554$ circuits).
    (a)~Six representative circuit scores ($1$--$6$) and the library
    median (teal) approaching $1$, with remaining circuits in gray.
    (b)~Loss $f(\eta)$ (solid) and certified lower bound
    $f(\eta)s_{\max}^{-1/2}$ (dashed) on $f^\star_{\cB}$.}
    \label{fig:em-mm}
\end{figure}

For reallocation on a fixed library, we construct a separable convex upper bound that agrees with $f$ at the current allocation. Minimizing this upper bound gives the majorization--minimization (MM) update~\cite{HunterL04}
\begin{equation}
    q_j^{\mathrm{new}}
    =\frac{q_j s_j^{2/3}}{\sum_{k=1}^J q_k s_k^{2/3}},
    \qquad
    s_j=\score(U_j;\eta).
    \label{eq:mm-update}
\end{equation}
This update adjusts shot fractions to favor higher-scoring circuits [\fref{fig:em-mm}(a)]. It converges to the optimal hit rates when initialized with positive fractions on every nonzero hit vector. The score certificate monitors the remaining optimality gap [\fref{fig:em-mm}(b)]. See \smref{app:price-mm} for the proof of convergence.

\EMappendix{C}{app:em-oracle}{Circuit search with tensor networks}For marginal gains $\ell_P>0$, let $R_\ell(U)$ denote the sum of the gains of all targets hit by $U$. At fixed $\eta$, this reward is proportional to $\score(U;\eta)$. Sampling gate $g\in\cG_a$ independently with probability $\pi_{a,g}$ at each slot $a$ forms the product ensemble $\Pi=\bigotimes_a\pi_a$, on which we maximize the expected gain $\cR_\ell(\Pi)=\sum_P\ell_P\,\bbE_{U'\sim\Pi}[h(U',P)]$. Let $\cR_\ell(a,g)$ denote the conditional expectation with slot $a$ fixed to $g$. Choosing $g$ sequentially to maximize $\cR_\ell(a,g)$ conditioned on previously fixed slots never decreases the expectation, returning a deterministic circuit $U$ with $R_\ell(U)\ge\cR_\ell(\Pi)$ and yielding \eref{eq:score-projection}. On the four-qubit $D=2$ example with gains $(1,1,0.85,0.85)$ on $(XZXZ,ZZZZ,YYXI,IIYY)$, greedy projection visiting the deepest two-qubit layer first yields $R_\ell=1.85$, whereas a joint choice of gates attains $R_\ell=2.85$. These are the exact depth-one and depth-two optima, respectively (\smref{sec:oracle-depth-separation}).

\begin{figure}[!tbp]
    \centering
    \includegraphics[width=\columnwidth]{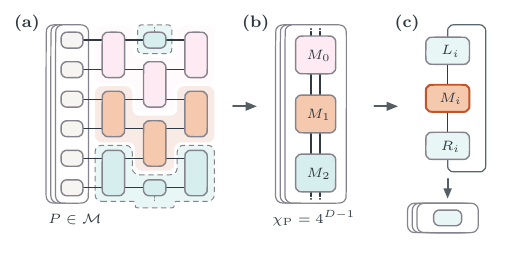}
    \caption{Depth-first contraction of a periodic brickwall ($D=3$).
    (a)~Two-qubit gates grouped into $n/2$ pair blocks (dashed outline:
    periodic wrap) across all $P\in\cM$, leaving $D-1$ wires per cut.
    (b)~Depth contraction yields a periodic ring of $n/2$ pair matrices
    $M_i(P)$ of bond dimension $\chi_{\rmP}=4^{D-1}$.
    (c)~Prefix ($L_i$) and suffix ($R_i$) products close the trace around
    $M_i$, giving all hit probabilities and pair environments in $\cO(n)$
    matrix products per string.}
    \label{fig:em-tn}
\end{figure}

Since $h(U,P)$ ignores Pauli signs, each gate permutes unsigned Pauli labels ($\{I,X,Y,Z\}$ per wire), while the readout boundary accepts $\{I,Z\}$ on each qubit [\fref{fig:em-tn}(a)]. On an even periodic chain ($D\ge 1$), absorbing one-qubit maps into adjacent two-qubit gates and contracting along depth first reduces each $P\in\cM$ to a ring of $n/2$ pair transfer matrices $M_0(P),\ldots,M_{n/2-1}(P)$ of bond dimension $\chi_{\rmP}=4^{D-1}$, as illustrated in \fref{fig:em-tn}(b):
\begin{equation}
    \bbE_{U'\sim\Pi}[h(U',P)]=\Tr[M_0(P)\cdots M_{n/2-1}(P)].
    \label{eq:em-trace}
\end{equation}
Prefix and suffix products close this trace around each pair block [\fref{fig:em-tn}(c)] to evaluate all hit probabilities and single-slot conditional expectations $\cR_\ell(a,g)$ in $\cO\left(|\cM|n\,4^{3D}\right)$ operations in the dense implementation used for the benchmarks. Contracting the internal tensors of each column directly into the boundary improves the bound to $\cO\left(|\cM|nD\,4^{2D}\right)$ (\smref{sec:app-tensor}). Under the softmax parametrization $\pi_{a,g}\propto\exp(\beta\theta_{a,g})$ ($\beta>0$), these conditional expectations yield the exact gradient
\begin{equation}
    \frac{\partial\cR_\ell}{\partial\theta_{a,g}}
    =\beta\pi_{a,g}\bigl[\cR_\ell(a,g)-\cR_\ell(\Pi)\bigr].
    \label{eq:em-grad}
\end{equation}

\EMappendix{D}{app:em-benchmarks}{Schedule construction and benchmark protocol}From a greedy covering library, the outer loop alternates MM updates [\eref{eq:mm-update}] with oracle queries using sharpened gains $\ell_P^\gamma$ ($\gamma\ge 1$) in place of $\ell_P$, admits circuits scoring above $1$ under the original gains $\ell_P$, and rounds the final allocation once into a repeatable covering $b_0$-shot batch (\smref{app:schedule}). Within each \textsf{Joint} query, we optimize $\theta$ from multiple starts with Adam~\cite{KingmaB15} using \eref{eq:em-grad}, apply sequential conditional projection, and refine the projected circuit via cyclic single-gate sweeps. When $\gamma>1$, projection guarantees an improvement only for the sharpened reward; the original score is checked separately [\smref{app:oracle}; single-query ablation settings for \fref{fig:mechanism}(b,c) appear in \smref{app:numerics}].

Across all seven molecules, every method shares the same Hamiltonian and reference matrix-product state. For each of the nine arms of \fref{fig:benchmark}, we evaluate the mean absolute error relative to the reference-state energy using five seeds of $100$ trajectories each. We fit a power law $Ab^{-c}$ for each seed to estimate the shot count for chemical accuracy ($1.6$~mHa) and report the median across seeds. Error bars in \fref{fig:benchmark} show $\pm 1$ standard error across $1{,}000$ pooled-trajectory bootstrap replicates (\smref{app:numerics}).

% ===================== Supplemental Material =====================
\onecolumngrid
\clearpage
\hypertarget{supplemental-material}{}
\begin{center}
{\large\bfseries Supplemental Material for}\\[4pt]
{\large\bfseries \papertitle}\\[6pt]
Luyu Lu, Wen-Yuan Liu, and Huangjun Zhu
\end{center}

\setcounter{section}{0}
\setcounter{subsection}{0}
\setcounter{subsubsection}{0}
\setcounter{equation}{0}
\setcounter{figure}{0}
\setcounter{table}{0}
\setcounter{theorem}{0}
\setcounter{lemma}{0}
\setcounter{proposition}{0}
\setcounter{corollary}{0}
\setcounter{secnumdepth}{3}
\setcounter{tocdepth}{2}
\renewcommand{\thesection}{S\arabic{section}}
\renewcommand{\thesubsection}{\thesection.\arabic{subsection}}
\renewcommand{\thesubsubsection}{\thesubsection.\arabic{subsubsection}}
\makeatletter\def\p@subsection{}\def\p@subsubsection{}\makeatother
\renewcommand{\theequation}{S\arabic{equation}}
\renewcommand{\thefigure}{S\arabic{figure}}
\renewcommand{\thetable}{S\arabic{table}}
\renewcommand{\thetheorem}{S\arabic{theorem}}
\renewcommand{\thelemma}{S\arabic{lemma}}
\renewcommand{\theproposition}{S\arabic{proposition}}
\renewcommand{\thecorollary}{S\arabic{corollary}}
\renewcommand{\theHsection}{S\arabic{section}}
\renewcommand{\theHsubsection}{\theHsection.\arabic{subsection}}
\renewcommand{\theHsubsubsection}{\theHsubsection.\arabic{subsubsection}}
\renewcommand{\theHequation}{S\arabic{equation}}
\renewcommand{\theHfigure}{S\arabic{figure}}
\renewcommand{\theHtable}{S\arabic{table}}
\providecommand{\theHtheorem}{}
\providecommand{\theHlemma}{}
\providecommand{\theHproposition}{}
\providecommand{\theHcorollary}{}
\renewcommand{\theHtheorem}{S\arabic{theorem}}
\renewcommand{\theHlemma}{S\arabic{lemma}}
\renewcommand{\theHproposition}{S\arabic{proposition}}
\renewcommand{\theHcorollary}{S\arabic{corollary}}
\makeatletter
\@ifundefined{c@algocf}{}{\setcounter{algocf}{0}\renewcommand{\thealgocf}{S\arabic{algocf}}\providecommand{\theHalgocf}{}\renewcommand{\theHalgocf}{S\arabic{algocf}}}
\@ifundefined{c@algorithm}{}{\setcounter{algorithm}{0}\renewcommand{\thealgorithm}{S\arabic{algorithm}}\providecommand{\theHalgorithm}{}\renewcommand{\theHalgorithm}{S\arabic{algorithm}}}
\makeatother

\begingroup\small\tableofcontents\endgroup
\bigskip

We use the notation of the main text. In particular, $\cM$ is the set of nonidentity Pauli terms in the Hamiltonian, $w_P=|c_P|>0$, and $h(U,P)$ indicates whether circuit $U$ hits $P$. A covering schedule gives positive hit counts $N_P$ for every $P\in\cM$. We distinguish the total number of shots $b$ from the batch size $b_0$. Depth $D$ counts only the two-qubit layers.

We first derive sharper confidence bounds and discuss a family of loss functions in \sref{sec:sm-confidence}. We then establish the general results on shot allocation and describe the schedule algorithm in \sref{app:schedule}. \Sref{app:oracle} develops the reduced Clifford alphabet, the conditional projection guarantee, and the contraction algorithm. We prove the two hardness results in \sref{app:complexity} before describing simulation, statistics, and additional numerical results in \sref{app:numerics}.

\section{Refined confidence bounds and loss functions}\label{sec:sm-confidence}

\subsection{Spectral and commutation-based bounds}\label{app:cert-proofs}

We refine \thref{thm:confidence}, proved in \aref{app:proof-confidence}. Consider a fixed covering schedule on independent copies of $\rho$. We use the shot contributions $\whE_t$ and the bounds $W_t$ defined in \eref{eq:cert-shot}, and write $o_P=\Tr(\rho P)$, so that $\widehat o_P$ is unbiased for $o_P$. Set $\sigma_E^2=\sum_tW_t^2$. Although outcomes from distinct shots are independent, outcomes within the same shot may be correlated; their joint distribution matters for the refined bound.

For each shot, define the observable $A_t$ and its aggregate squared half-range $v$ by
\begin{equation}
    A_t=\sum_{P\in\cM}\frac{c_Ph_{t,P}}{N_P}P,\qquad
    v=\frac{1}{4}\sum_{t=1}^b[\lambda_{\max}(A_t)-\lambda_{\min}(A_t)]^2.
    \label{eq:shot-range}
\end{equation}
Here, $\lambda_{\max}$ and $\lambda_{\min}$ denote the largest and smallest eigenvalues. A bound depending only on the counts and commutation relations is
\begin{equation}
    v_{\rmc}=\sum_{\substack{P,Q\in\cM\\PQ=QP}}\frac{2w_Pw_Q}{N_P+N_Q},
    \label{eq:comm-bound}
\end{equation}
where the sum includes ordered pairs and the diagonal.

\begin{proposition}[Refined confidence bound]
\label{prop:cert-spectral}
For any state $\rho$ and any fixed covering schedule on independent copies of $\rho$, the estimator $\whE$ is unbiased and, for every $\epsilon>0$,
\begin{equation}
    \Var\bigl(\whE\bigr)\le v\le\sigma_E^2\le v_{\rmc}\le\sigma^2,\qquad
    \bbP\bigl(|\whE-E_\rho|\ge\epsilon\bigr)\le 2\exp\left(-\frac{\epsilon^2}{2v}\right).
    \label{eq:cert-spectral}
\end{equation}
\end{proposition}

\begin{proof}
To derive the tail bound, we first establish the exponential-moment bound, valid for all $z\in\bbR$,
\begin{equation}
    \log\bbE\left[\rme^{z(\whE-E_\rho)}\right]\le \frac{z^2v}{2}.
    \label{eq:cert-mgf-shots}
\end{equation}
At the maximally mixed state, $\Var\bigl(\whE\bigr)=\sum_P c_P^2/N_P$. In particular, $1\le\sigma^2/v_{\rmc}\le\sigma^2/v\le|\cM|$, and the bounds are sharp uniformly over Hamiltonians and schedules, as the following argument shows.

The summands in \eref{eq:cert-shot} are independent outcomes of measurements of the observables $A_t$ in \eref{eq:shot-range}. Indeed, all the terms hit in a shot are diagonal in its measurement basis, so the measured value of $A_t$ is the corresponding weighted sum of parity outcomes. Since $\sum_t A_t=H$, the mean of their sum is $E_\rho$.

Write $l_t=\lambda_{\min}(A_t)$ and $u_t=\lambda_{\max}(A_t)$ for the endpoints of the range of the outcome. The variance of a random variable in $[l_t,u_t]$ is at most $(u_t-l_t)^2/4$ (its mean-square deviation from the interval midpoint is at most this value). Independence therefore gives $\Var\bigl(\whE\bigr)\le v$.

Hoeffding's lemma~\cite{Hoeffding63} states that for a real random variable $Y$ in an interval $[l,u]$ and any real $z$,
\begin{equation}
    \log\bbE\left[\rme^{z(Y-\bbE Y)}\right]\le\frac{z^2(u-l)^2}{8}.
    \label{eq:hoeffding-lemma}
\end{equation}
Applying this inequality to each independent shot contribution and adding the logarithms yields \eref{eq:cert-mgf-shots}. Markov's inequality for the exponential gives, for $z>0$,
\begin{equation}
    \bbP(\whE-E_\rho\ge\epsilon)\le\exp\left(-z\epsilon+\frac{z^2v}{2}\right).
    \label{eq:chernoff-shot}
\end{equation}
Taking $z=\epsilon/v$ (with $v>0$ as shown below) and applying the same argument to the negative of the error gives the two-sided tail bound.

It remains to compare the confidence scales. The spectrum of $A_t$ is contained in $[-W_t,W_t]$, so $v\le\sigma_E^2$. Let $N_{PQ}=\sum_t h_{t,P}h_{t,Q}$ count joint hits. If $P$ and $Q$ anticommute, then $N_{PQ}=0$, since diagonal operators commute. Otherwise, $N_{PQ}\le\min(N_P,N_Q)$. Consequently,
\begin{equation}
    \sigma_E^2=\sum_{P,Q\in\cM}\frac{w_Pw_QN_{PQ}}{N_PN_Q}
    \le\sum_{\substack{P,Q\in\cM\\PQ=QP}}\frac{2w_Pw_Q}{N_P+N_Q}
    =v_{\rmc}\le\sum_{P,Q\in\cM}\frac{w_Pw_Q}{\sqrt{N_PN_Q}}=\sigma^2.
    \label{eq:cert-geometry}
\end{equation}
The first inequality uses $N_{PQ}/(N_PN_Q)\le 1/\max(N_P,N_Q)$, which is at most $2/(N_P+N_Q)$; the last uses the arithmetic--geometric mean inequality. All pair sums are over ordered pairs, including the diagonal.

At the maximally mixed state, each $A_t$ is traceless, as the Hamiltonian contains no identity term. Pauli orthogonality gives
\begin{equation}
    \Var\bigl(\whE\bigr)=\sum_t 2^{-n}\Tr\left(A_t^2\right)=\sum_P\frac{c_P^2}{N_P}>0.
    \label{eq:mixed-variance}
\end{equation}
In particular, $v>0$. By Cauchy--Schwarz and \eref{eq:mixed-variance},
\begin{equation}
    \sigma^2\le |\cM|\sum_P\frac{c_P^2}{N_P}\le |\cM|v.
    \label{eq:sharp-confidence-factor}
\end{equation}
Both ratios $\sigma^2/v_{\rmc}$ and $\sigma^2/v$ equal $1$ for distinct one-qubit $Z$ operators with positive coefficients measured in one computational basis. Both equal $|\cM|$ for pairwise anticommuting targets with equal coefficient magnitudes and equal hit counts: each shot hits at most one target, so $v=v_{\rmc}=\sum_P c_P^2/N_P$. For this latter example, choose $n$ large enough that $|\cM|\le2n+1$; the strings $Z_1\cdots Z_{j-1}X_j$ and $Z_1\cdots Z_{j-1}Y_j$ ($1\le j\le n$), together with $Z_1\cdots Z_n$, pairwise anticommute.
\end{proof}

We use $\sigma$ to design our schedules; the sharper scales above can also certify a completed schedule.

\subsection{Inverse-power losses and their design properties}\label{sec:sm-inverse-loss}

To compare $\sigma$ against steeper penalties on undersampled Pauli terms, set $L_0=\sum_Pw_P$ and $\bm N=(N_P)_{P\in\cM}$. For positive counts, define the inverse-power loss $L_\alpha(\bm N)$ ($\alpha>0$) and the associated error bound $\sigma_\alpha(\bm N)>0$ ($\alpha\ge1/2$), written $\sigma_\alpha$ when $\bm N$ is fixed, by
\begin{equation}
    L_\alpha(\bm N)=\sum_{P\in\cM}w_PN_P^{-\alpha},\qquad
    \sigma_\alpha(\bm N)^2=L_0^{\,2-1/\alpha}L_\alpha(\bm N)^{1/\alpha},
    \label{eq:inverse-power-loss}
\end{equation}
so that $\sigma_{1/2}=L_{1/2}(\bm N)=\sigma$ and $\sigma_1^2=L_0L_1(\bm N)$.

\begin{proposition}[Generalized $L_\alpha$ confidence bounds]
\label{prop:cert-general}
For any positive hit-count vector $\bm N=(N_P)_{P\in\cM}$, the error bound $\sigma_\alpha$ in \eref{eq:inverse-power-loss} is nondecreasing in $\alpha$ on $[1/2,\infty)$. Consequently, for every fixed covering schedule, every $\alpha\ge1/2$, and every $\epsilon>0$,
\begin{equation}
    \sigma_E\le\sigma_{1/2}\le\sigma_\alpha,\qquad
    \Var\bigl(\whE\bigr)\le\sigma_\alpha^2,\qquad
    \bbP\bigl(|\whE-E_\rho|\ge\epsilon\bigr)
       \le 2\exp\left(-\frac{\epsilon^2}{2\sigma_\alpha^2}\right).
    \label{eq:cert-general}
\end{equation}
\end{proposition}

\begin{proof}
Set $a_P=w_P/L_0$ and $x_P=N_P^{-1/2}$, so that $a_P>0$ and $\sum_P a_P=1$. Then $L_\alpha(\bm N)=L_0\sum_P a_Px_P^{2\alpha}$, and substituting into \eref{eq:inverse-power-loss} yields the weighted power mean
\begin{equation}
    \sigma_\alpha
      =L_0\left(\sum_{P\in\cM}a_Px_P^{2\alpha}\right)^{1/(2\alpha)}.
    \label{eq:cert-power-mean}
\end{equation}
The weighted power mean is nondecreasing in its positive order. Explicitly, for $\alpha_2>\alpha_1\ge1/2$, Jensen's inequality applied to the concave function $y^{\alpha_1/\alpha_2}$ gives
\begin{equation}
    \left(\sum_P a_Px_P^{2\alpha_1}\right)^{1/(2\alpha_1)}
    \le\left(\sum_P a_Px_P^{2\alpha_2}\right)^{1/(2\alpha_2)}.
    \label{eq:power-mean-order}
\end{equation}
Thus, $\sigma_{\alpha_1}\le\sigma_{\alpha_2}$. Taking $\alpha_1=1/2$ and $\alpha_2=\alpha$, and combining with \eref{eq:cert-geometry}, gives $\sigma_E\le\sigma_{1/2}\le\sigma_\alpha$. Substituting $\sigma=\sigma_{1/2}\le\sigma_\alpha$ into \thref{thm:confidence} then establishes \eref{eq:cert-general}.
\end{proof}

Inverting the tail bound in \eref{eq:cert-general} at failure probability $\delta\in(0,1)$ certifies the confidence radius $\epsilon=\sigma_\alpha\sqrt{2\log(2/\delta)}$. In particular, radius $\epsilon>0$ is certified whenever $L_{1/2}(\bm N)\le\epsilon/\sqrt{2\log(2/\delta)}$ or $L_1(\bm N)\le\epsilon^2/[2L_0\log(2/\delta)]$. Since $\sigma_{1/2}\le\sigma_\alpha$ for every $\alpha\ge1/2$, the exponent $\alpha=1/2$ gives the tightest variance and tail bound in this family.

\emph{Design properties.} Repeating every shot $\nu\ge 1$ times scales $L_\alpha$ and $\sigma_\alpha$ homogeneously as
\begin{equation}
    L_\alpha(\nu\bm N)=\nu^{-\alpha}L_\alpha(\bm N),\qquad
    \sigma_\alpha(\nu\bm N)=\nu^{-1/2}\sigma_\alpha(\bm N).
    \label{eq:cert-scaling}
\end{equation}
For each individual $P\in\cM$, its $N_P$ parity outcomes come from distinct independent shots, so Hoeffding's inequality gives
\begin{equation}
    \bbP(|\widehat o_P-o_P|\ge\epsilon)
       \le 2\exp\left(-\frac{N_P\epsilon^2}{2}\right),
    \qquad \epsilon>0.
    \label{eq:cert-hoeffding}
\end{equation}
For any $\alpha>0$, substitute $x=N_P\epsilon^2/2$ in the integral of each term of the tail bound. The differential becomes
\begin{equation}
    \epsilon^{2\alpha-1}\,\rmd\epsilon=2^{\alpha-1}N_P^{-\alpha}x^{\alpha-1}\,\rmd x.
    \label{eq:integral-substitution}
\end{equation}
The resulting integral of $x^{\alpha-1}\rme^{-x}$ over the positive real axis equals the gamma function $\Gamma(\alpha)$. Thus, integrating the weighted bound in \eref{eq:cert-hoeffding} over $\epsilon>0$ recovers $L_\alpha$ up to a constant factor:
\begin{equation}
    \int_0^\infty\epsilon^{2\alpha-1}
       \left[\sum_{P\in\cM}2w_P\exp\left(-\frac{N_P\epsilon^2}{2}\right)\right]\,\rmd\epsilon
       =2^\alpha\Gamma(\alpha)L_\alpha(\bm N).
    \label{eq:cert-integral}
\end{equation}
The first and second moments can be bounded even more directly. Because each individual estimator averages independent parity samples, $\bbE\bigl[(\widehat o_P-o_P)^2\bigr]=(1-o_P^2)/N_P\le 1/N_P$. Cauchy--Schwarz then gives
\begin{equation}
    \sum_{P\in\cM}w_P\bbE\bigl[|\widehat o_P-o_P|\bigr]\le L_{1/2}(\bm N),\qquad
    \sum_{P\in\cM}w_P\bbE\bigl[(\widehat o_P-o_P)^2\bigr]\le L_1(\bm N).
    \label{eq:cert-moment}
\end{equation}
Whereas \eref{eq:cert-moment} bounds individual Pauli errors separately, \pref{prop:cert-general} controls their correlated energy combination.

Thus, the exponent $\alpha\ge1/2$ captures a design trade-off: $\alpha=1/2$ gives the smallest bound $\sigma_\alpha$ in this family at fixed counts, whereas larger exponents (such as $\alpha=1$, which bounds the weighted sum of individual Pauli mean-square errors) reflect a stronger preference for balancing coverage across undersampled terms. Crucially, the design exponent does not restrict the final guarantee: \thref{thm:confidence} applies directly to the realized counts of any fixed schedule, so a schedule designed with $L_1$ still inherits the tighter $\sigma_{1/2}\le\sigma_1$ bound (motivating the $L_{1/2}$ versus $L_1$ comparison in \sref{app:numerics}).

Fixed-$\epsilon$ exponential proxies~\cite{HuangKP21,VanKirk24DSS} instead evaluate the integrand of \eref{eq:cert-integral} at a single target accuracy $\epsilon$, so the resulting schedule must be tuned to a preset budget or precision (\sref{app:numerics}). Integrating over all scales removes this tuning parameter while preserving the homogeneous scaling of \eref{eq:cert-scaling}, leading to the scale-free marginal gains developed next.

\section{Continuous shot allocation and schedule construction}\label{app:schedule}

\subsection{Schedule compression and optimality for inverse-power losses}\label{app:price-proofs}

Minimizing $L_\alpha(\bm k)$ over integer shot counts $\bm m=(m_1,\ldots,m_J)$ (with hit-count vector $\bm k=(k_P)_{P\in\cM}$) for a fixed budget $b_0$ is NP-hard even on a polynomial-size circuit library (\sref{app:complexity}). We therefore relax integer counts to continuous shot fractions over a finite covering circuit family $\cC_D$ on the prescribed depth-$D$ layout (identity gates are allowed). This family is typically too large to enumerate explicitly. We solve this continuous relaxation iteratively on a compact working library $\cB\subseteq\cC_D$, adding new circuits from $\cC_D$ only when they strictly improve the library optimum.

Consider any finite covering subfamily $\cX=\{U_1,\ldots,U_J\}\subseteq\cC_D$, discarding any circuit that hits no term in $\cM$. Write $h_{jP}=h(U_j,P)\in\{0,1\}$ for the hit indicator of circuit $U_j$ on Pauli string $P$, and collect its entries into the hit row $h_j=(h_{jP})_{P\in\cM}$. Assigning nonnegative shot fractions $q=(q_1,\ldots,q_J)$ that sum to $1$ (so $q$ lies in the simplex $\Delta_J$) gives the per-shot hit-rate vector $\eta=(\eta_P)_{P\in\cM}$ with entries
\begin{equation}
    \eta_P=\sum_{j=1}^J h_{jP}q_j.
    \label{eq:price-hit}
\end{equation}
For a fixed exponent $\alpha>0$, we generalize the main-text loss $f=f_{1/2}$ to
\begin{equation}
    \cA_\alpha(q)=f_\alpha(\eta)=\sum_{P\in\cM}w_P\eta_P^{-\alpha},\qquad
    \cA^\star_{\cX}=\min_{q\in\Delta_J}\cA_\alpha(q).
    \label{eq:price-master}
\end{equation}
Here, $f_\alpha(\eta)=+\infty$ whenever any hit rate vanishes, and the exponent is suppressed in $\cA^\star_{\cX}$. For $\alpha=1/2$ and $\cX=\cB$, this minimum is $f^\star_{\cB}$ in the main text. The minimum is attained, as shown in \pref{prop:price-structure}. If integer shot counts $m_j$ sum to $b_0\ge 1$, then the fractions $q_j=m_j/b_0$ give hit counts $k_P=b_0\eta_P$ and loss $L_\alpha(\bm k)=b_0^{-\alpha}\cA_\alpha(q)$. The set of optimal continuous allocations is therefore independent of the batch budget $b_0$.

To see how reallocating shots affects the objective, we differentiate $f_\alpha(\eta)$ at any covering allocation ($\eta>0$, componentwise). This yields each term's marginal gain $\ell_P$, a circuit's total gain $R_\ell(U)$, and its normalized score $\score_\alpha(U;\eta)$, reducing to $\score(U;\eta)$ in the main text when $\alpha=1/2$. The gains also depend on the fixed exponent, but we suppress this dependence in the notation:
\begin{equation}
    \ell_P=-\frac{\partial f_\alpha}{\partial\eta_P}=\alpha w_P\eta_P^{-\alpha-1},
    \qquad
    R_\ell(U)=\sum_{P\in\cM}h(U,P)\ell_P,\qquad
    \score_\alpha(U;\eta)=\frac{R_\ell(U)}{\alpha f_\alpha(\eta)}.
    \label{eq:price-prices}
\end{equation}
For equal coefficient magnitudes and $\eta_P<\eta_Q$, the marginal-gain ratio is $(\eta_Q/\eta_P)^{\alpha+1}$, showing that larger exponents $\alpha$ penalize undersampled terms more strongly at the cost of a looser bound on the variance at fixed counts when both exponents are at least $1/2$ (\pref{prop:cert-general}). Writing $s_j=\score_\alpha(U_j;\eta)$, the chain rule gives
\begin{equation}
    \frac{\partial\cA_\alpha}{\partial q_j}=-R_\ell(U_j)=-\alpha f_\alpha(\eta)s_j.
    \label{eq:allocation-derivative}
\end{equation}
Summing over circuits yields the balance identities
\begin{equation}
    \sum_{j=1}^J q_j R_\ell(U_j)=\sum_{P\in\cM}\ell_P\eta_P=\alpha f_\alpha(\eta),
    \qquad
    \sum_{j=1}^J q_j s_j=1.
    \label{eq:price-identity}
\end{equation}
Thus, the shot-weighted average score of any covering allocation equals the break-even value $1$.

Let $r$ denote the rank of the hit vectors:
\begin{equation}
    r=\dim\Span\{h_j:1\le j\le J\}\le|\cM|.
\end{equation}

\begin{proposition}[Schedule compression]
\label{prop:price-structure}
Every covering allocation on $\cX$ can be compressed to at most $r$ circuits without decreasing any hit rate. The minimum $\cA^\star_{\cX}$ is attained at a unique hit-rate vector $\eta^\star>0$, realizable using at most $r$ circuits.
\end{proposition}

\begin{proof}
Since $\cX$ covers $\cM$, the uniform allocation $q_j=1/J$ gives positive hit rates and a finite objective value. Let $C$ be the value of the objective at the uniform allocation. Any allocation with objective at most $C$ satisfies $\eta_P\ge(w_P/C)^{1/\alpha}>0$ for every $P$. The resulting sublevel set is closed in the compact simplex $\Delta_J$, and the objective is continuous there. Thus, it attains its minimum at some allocation $q^\star$ with positive hit rates $\eta^\star$. For positive hit rates, the Hessian of $f_\alpha$ is diagonal with positive entries $\alpha(1+\alpha)w_P\eta_P^{-\alpha-2}$, so $f_\alpha$ is strictly convex and $\eta^\star$ is unique.

Consider a covering allocation $q$ supported on more than $r$ circuits, with hit-rate vector $\eta>0$. Linear dependence gives a nonzero real vector $z$ satisfying $\sum_j z_jh_j=0$ and $z_j=0$ whenever $q_j=0$. Choose its sign so that $\sum_j z_j\ge0$; since $z\ne0$, at least one entry is positive. Set $t=\min_{j:\,z_j>0}(q_j/z_j)>0$. Then $q'=q-tz$ is nonnegative, has at least one fewer positive entry than $q$, and satisfies $\sum_j q'_jh_j=\eta$. Since $q'\ge0$ and $\eta>0$, its entries sum to $1-t\sum_j z_j\in(0,1]$. Renormalizing $q'$ to sum to $1$ yields a covering allocation without decreasing any hit rate. Iterating eliminates all but at most $r$ circuits. Since $f_\alpha$ decreases strictly when any hit rate increases without decreasing another, this compression preserves the unique minimizing hit rates at an optimum. Finally, when the targets are pairwise anticommuting, no circuit hits more than one target, and coverage requires at least $|\cM|$ circuits.
\end{proof}

The example of pairwise anticommuting targets shows that the universal bound $|\cM|$ is tight.

Next, we show that the break-even score of $1$ characterizes both fixed-library optimality and whether a new circuit outside the current library can strictly improve the optimum.

\begin{theorem}[Break-even optimality and library insertion criteria]
\label{thm:price-score}
For a covering allocation $q$ on $\cX$ with hit rates $\eta$,
\begin{equation}
    q\text{ minimizes }\cA_\alpha\text{ on }\cX
      \quad\Longleftrightarrow\quad
    \max_{U\in\cX}\score_\alpha(U;\eta)=1.
    \label{eq:price-score-one}
\end{equation}
Furthermore, if $q$ is optimal on $\cB$ and $V\in\cC_D\setminus\cB$, then
\begin{equation}
    \cA^\star_{\cB\cup\{V\}}<\cA^\star_{\cB}
      \quad\Longleftrightarrow\quad \score_\alpha(V;\eta)>1.
    \label{eq:price-insertion}
\end{equation}
\end{theorem}

\begin{proof}
For $0\le t<1$, the hit rates $(1-t)\eta+th_U$ remain positive. By differentiation and \eref{eq:price-identity},
\begin{equation}
    \left.\frac{\rmd}{\rmd t}f_\alpha((1-t)\eta+th_U)\right|_{t=0^+}
       =\alpha f_\alpha(\eta)[1-\score_\alpha(U;\eta)].
    \label{eq:price-direction}
\end{equation}
Convexity implies that a sufficiently small positive step decreases $f_\alpha$ if and only if this derivative is negative. To establish sufficiency, take any competing covering vector $\eta'=\sum_j q'_jh_j$. Convexity gives
\begin{equation}
    f_\alpha(\eta')-f_\alpha(\eta)
    \ge\nabla f_\alpha(\eta)\cdot(\eta'-\eta)
    =\sum_j q'_j\nabla f_\alpha(\eta)\cdot(h_j-\eta).
    \label{eq:convex-score}
\end{equation}
The terms on the right are the directional derivatives in \eref{eq:price-direction}. If all derivatives are nonnegative, so is the loss difference. Conversely, any negative derivative gives a feasible improvement along that direction. The average-score identity \eref{eq:price-identity} then gives \eref{eq:price-score-one} and implies that every active circuit scores $1$. The same criterion on the enlarged library $\cB\cup\{V\}$ gives \eref{eq:price-insertion}.
\end{proof}

At a covering allocation, shifting a sufficiently small fraction of shots to $U\in\cC_D$ strictly lowers $f_\alpha$ if and only if $\score_\alpha(U;\eta)>1$. Every circuit with positive shot fraction scores $1$ at an optimum.

\subsection{Optimality certificates and extensions}\label{app:price-certificate-sec}

Beyond characterizing optimality, the largest score $s_{\max}$ also yields a closed-form lower bound on the optimal objective, certifying how close an iterate lies to the library optimum $\cA^\star_{\cB}$ or the full-family optimum $\cA^\star_{\cC_D}$.

\begin{theorem}[Score certificate]
\label{thm:price-certificate}
Let $q$ be a covering allocation supported in a finite family $\cX$, inducing positive hit rates $\eta$, and set $s_{\max}=\max_{U\in\cX}\score_\alpha(U;\eta)=\max_j s_j$. Then
\begin{equation}
    f_\alpha(\eta)s_{\max}^{-\alpha}
       \le\cA^\star_{\cX}\le f_\alpha(\eta).
    \label{eq:price-gap}
\end{equation}
\end{theorem}

\begin{proof}
For any competing covering hit-rate vector $\eta'$, define $p_P=w_P\eta_P^{-\alpha}/f_\alpha(\eta)$, so that $\sum_P p_P=1$. Jensen's inequality gives
\begin{equation}
 \frac{f_\alpha(\eta')}{f_\alpha(\eta)}
 =\sum_P p_P\left(\frac{\eta'_P}{\eta_P}\right)^{-\alpha}
 \ge\left(\sum_P p_P\frac{\eta'_P}{\eta_P}\right)^{-\alpha}
 \ge s_{\max}^{-\alpha}.
 \label{eq:certificate-proof}
\end{equation}
To see the last inequality, note that $p_P/\eta_P=\ell_P/[\alpha f_\alpha(\eta)]$ and write the competing vector as $\eta'=\sum_j q'_jh_j$. Then,
\begin{equation}
    \sum_Pp_P\frac{\eta'_P}{\eta_P}
    =\sum_j q'_j\score_\alpha(U_j;\eta)\le s_{\max}.
    \label{eq:score-certificate-average}
\end{equation}
Since $x^{-\alpha}$ is decreasing, this yields the claimed lower bound. Minimizing over $\eta'$ gives the lower bound in \eref{eq:price-gap}; the upper bound follows by feasibility.
\end{proof}

The relative optimality gap therefore satisfies
\begin{equation}
    \frac{f_\alpha(\eta)-\cA^\star_{\cX}}{f_\alpha(\eta)}\le 1-s_{\max}^{-\alpha}.
    \label{eq:relative-gap}
\end{equation}

\begin{corollary}[Full-family lower bound]\label{cor:price-full-family}
If $q$ is supported in a library $\cB\subseteq\cC_D$ and induces positive hit rates $\eta$, then
\begin{equation}
    \frac{f_\alpha(\eta)}
      {\bigl[\max_{U\in\cC_D}\score_\alpha(U;\eta)\bigr]^\alpha}
       \le\cA^\star_{\cC_D}.
    \label{eq:price-certificate}
\end{equation}
The same lower bound holds when $\max_{U\in\cC_D}\score_\alpha(U;\eta)$ is replaced by any certified upper bound, and a full-family maximum score of $1$ certifies global optimality on $\cC_D$.
\end{corollary}

\begin{proof}
Applying \thref{thm:price-certificate} with $\cX=\cC_D$ gives \eref{eq:price-certificate}. Replacing the denominator by any larger upper bound weakens the lower bound, and when $\max_{U\in\cC_D}\score_\alpha(U;\eta)=1$ both bounds coincide, certifying $\cA_\alpha(q)=\cA^\star_{\cC_D}$.
\end{proof}

A heuristic oracle's best returned score is only a lower bound on $\max_{U\in\cC_D}\score_\alpha(U;\eta)$ and therefore cannot certify \eref{eq:price-certificate}. All stated lower bounds also assume exact or controlled arithmetic.

\emph{General convex objectives.}
For any differentiable convex objective $g(\eta)$ with nonnegative marginal gains $\ell_P=-\partial g/\partial\eta_P$ and positive average gain, normalizing by $\sum_P\ell_P\eta_P>0$ preserves the directional-derivative sign in \eref{eq:price-direction} and hence the score-$1$ descent, optimality, and insertion tests (\thref{thm:price-score}). Strict convexity and attainment again ensure a unique minimizing hit-rate vector. The compression argument in \pref{prop:price-structure} is independent of the objective and preserves or improves any coordinatewise nonincreasing criterion. Positive scalar factorization of the budgeted objective yields budget-independent proportions, which inverse powers provide via homogeneity. By contrast, the closed-form MM update analyzed in \sref{app:price-mm} relies on the separable inverse-power form, and the score certificate (\thref{thm:price-certificate}) uses both convexity and inverse-power homogeneity.

\subsection{Convergence of the MM update}\label{app:price-mm}

On a fixed library, overlapping hits couple the circuits so the optimal fractions cannot be read off independently. To solve the fixed-library problem without black-box convex solvers, we construct a separable convex upper bound at the current allocation and minimize it in closed form via majorization--minimization (MM)~\cite{HunterL04}.

For a covering allocation $q$ on nonzero hit vectors, let $s_j=\score_\alpha(U_j;\eta)$. Consider the update
\begin{equation}
    q_j^{\mathrm{new}}=\frac{q_js_j^{1/(1+\alpha)}}{\sum_{k=1}^J q_ks_k^{1/(1+\alpha)}},\qquad j=1,\ldots,J.
    \label{eq:price-mm}
\end{equation}

\begin{theorem}[Convergence of MM reallocation]\label{thm:price-mm}
For a covering allocation $q$ on nonzero hit vectors and $\alpha>0$, the update in \eref{eq:price-mm} preserves the support of $q$ and decreases $\cA_\alpha$ strictly unless $q$ is optimal on its support. Repeated updates converge in objective value and hit rates to the optimum on the initial support.
\end{theorem}

\begin{proof}
We first establish the more precise estimate that each update satisfies
\begin{equation}
    \cA_\alpha(q^{\mathrm{new}})\le\cA_\alpha(q)\left(\sum_jq_js_j^{1/(1+\alpha)}\right)^{1+\alpha}\le\cA_\alpha(q).
    \label{eq:mm-decrease}
\end{equation}
Equality holds exactly when the supported circuits all score $1$, in which case the update leaves $q$ unchanged.

We restrict the library to the initial support. On that support, all initial fractions and scores are positive. The proof first establishes strict descent, then rules out convergence to a suboptimal point on the boundary.

\emph{Descent.} For a trial allocation $q'>0$ on the same support, let $r_{jP}=h_{jP}q_j/\eta_P$. These shares sum to one over $j$ and measure the contribution of each circuit to the hits on $P$. The ratio of the new and old hit rates is
\begin{equation}
    \frac{\eta'_P}{\eta_P}=\sum_j r_{jP}\frac{q'_j}{q_j}.
    \label{eq:mm-hit-ratio}
\end{equation}
Jensen's inequality for the convex function $x^{-\alpha}$ gives the separable upper bound
\begin{equation}
    f_\alpha(\eta')\le \sum_{P,j}w_P\eta_P^{-\alpha}r_{jP}
           \left(\frac{q'_j}{q_j}\right)^{-\alpha}
       = f_\alpha(\eta)\sum_j s_j q_j^{1+\alpha}(q'_j)^{-\alpha}
       =G(q'\mid q),
    \label{eq:price-mm-surrogate}
\end{equation}
where the equality follows from the definition of $s_j$ in \eref{eq:price-prices}. At $q'=q$, the upper bound is exact.

Each term in $G$ is strictly convex in the corresponding positive $q'_j$ and diverges at zero. Its unique minimum subject to $\sum_jq'_j=1$ is therefore in the interior. By the method of Lagrange multipliers, the derivatives of $G$ with respect to $q'_j$ all agree. They are proportional to $-s_j(q_j/q'_j)^{1+\alpha}$, so the minimizing $q'_j$ is proportional to $q_js_j^{1/(1+\alpha)}$. Normalization gives \eref{eq:price-mm}. This update preserves support and yields the first inequality in \eref{eq:mm-decrease}. The second follows from Jensen's inequality for the strictly concave function $x^{1/(1+\alpha)}$ and $\sum_j q_js_j=1$. Equality holds if and only if all supported scores are $1$, exactly the condition for optimality on the support by \thref{thm:price-score}. In this case, the update leaves $q$ unchanged.

\emph{Limits of the iterates.} Let $T$ be the update map, and let $q^{(t+1)}=T(q^{(t)})$ be the iterates. The loss never increases. All iterates thus lie in a compact sublevel set of the simplex on which every hit rate is bounded away from zero. In fact, a finite upper bound $C$ on the loss implies $\eta_P\ge(w_P/C)^{1/\alpha}$. The scores are positive and continuous on this set because every hit vector in the restricted library is nonzero. The map $T$ therefore extends continuously to this set, including allocations with zero entries.

The objective values converge since they decrease and are bounded below. Let $\bar q$ be a cluster point of the allocations, i.e., a subsequential limit. Continuity of $T$ and of the objective implies
\begin{equation}
    \cA_\alpha(T(\bar q))=\cA_\alpha(\bar q).
    \label{eq:mm-cluster}
\end{equation}
By the equality condition above, applied to the positive entries of $\bar q$, $T(\bar q)=\bar q$. Hence every cluster point is fixed by $T$. This also shows that the successive differences $q^{(t+1)}-q^{(t)}$ tend to zero: otherwise a subsequence on which their norms are bounded below would, by compactness and continuity of $T$, have a cluster point that is not fixed.

Each fixed point minimizes the loss on its own support. There are finitely many supports, and each covering support has a unique minimizing hit-rate vector by \pref{prop:price-structure}. Thus, the hit-rate vectors of the iterates have only finitely many possible cluster points. Choose pairwise disjoint closed balls around these points at positive pairwise distance. All sufficiently late iterates lie in their union; otherwise compactness would give another cluster point outside the balls. Since the successive differences of the hit rates tend to zero, the iterates eventually stay in just one ball. It follows that the hit-rate vectors converge to a single cluster point $\bar\eta$.

\emph{Global optimality.} Suppose that $\bar\eta$ were not optimal on the initial support. Then \thref{thm:price-score} would give a circuit $j$ in that support with limiting score strictly larger than $1$. By continuity, for all sufficiently large $t$, its score would satisfy $s_j^{(t)}\ge1+\varepsilon$ for some $\varepsilon>0$. The denominator in \eref{eq:price-mm} is at most $1$ by Jensen's inequality, as in \eref{eq:mm-decrease}. Consequently,
\begin{equation}
    q_j^{(t+1)}\ge (1+\varepsilon)^{1/(1+\alpha)}q_j^{(t)}.
    \label{eq:mm-geometric}
\end{equation}
The fraction is positive at every finite iteration, so this inequality would force it to grow without bound, contradicting $q_j^{(t)}\le1$. Thus, $\bar\eta=\eta^\star$ on the initial support. Continuity establishes convergence of the objective, as well as convergence of the maximum score on that support to $1$.
\end{proof}

Thus, initialization with positive fractions on the entire library gives global convergence and $\max_j s_j\to1$. At $\alpha=1/2$, \eref{eq:price-mm} reduces to \eref{eq:mm-update}. One may equivalently use the unnormalized gains $R_\ell(U_j)$ in place of $s_j$.

\begin{figure}[tbp]
    \centering
    \includegraphics[width=157.7mm]{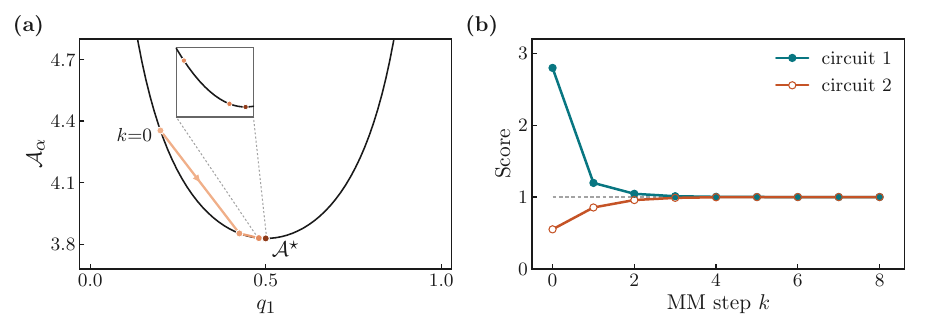}
    \caption{MM reallocation on rows $(1,1,0)$ and $(0,1,1)$ with unit
    coefficient magnitudes and $\alpha=1/2$.  From $q_1=0.2$, eight
    updates lower $\cA_{1/2}(q_1,1-q_1)=q_1^{-1/2}+1+(1-q_1)^{-1/2}$ toward
    its minimum $1+2\sqrt{2}$ at $q_1=1/2$, while the two scores
    approach $1$.}
    \label{fig:price-mm}
\end{figure}

\Fref{fig:price-mm} illustrates how repeated MM updates drive circuit scores toward $1$. For any two active circuits $j$ and $k$, \eref{eq:price-mm} adjusts their probability ratio by
\begin{equation}
    \frac{q_j^{\mathrm{new}}/q_k^{\mathrm{new}}}{q_j/q_k}
      =\left(\frac{s_j}{s_k}\right)^{1/(1+\alpha)},
\end{equation}
shifting mass toward higher-scoring circuits while tempering the update through the exponent $1/(1+\alpha)$.

\subsection{Library expansion algorithm and exact termination}
\label{app:price-colgen}

\begin{figure}[htbp]
    \centering
    \includegraphics{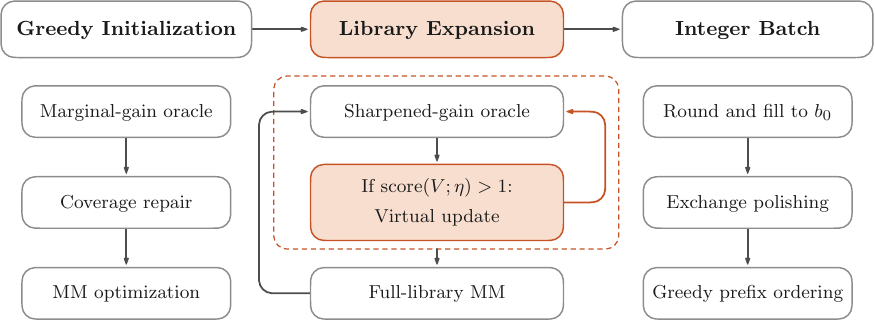}
    \caption{Construction of a repeatable covering $b_0$-shot integer batch.
    Left: greedy initialization builds a covering library $\cB$.
    Center: sharpened-gain queries and virtual updates expand the library
    between full-library MM updates.  Right: rounding, exchange polishing,
    and greedy ordering build the batch.  The schematic shows a threshold
    of $1$, whereas \Algref{alg:price-outer} requires an unsharpened score
    above $1+\delta_{\mathrm{ins}}$.}
    \label{fig:price-flow}
\end{figure}

We now combine fixed-library MM reallocation with oracle queries into a three-stage procedure (\fref{fig:price-flow}): (i)~initialize a covering library $\cB$, (ii)~iteratively expand $\cB$ by adding circuits scoring above $1$ (an instance of column generation~\cite{LuebbeckeD05}), and (iii)~reconstruct an ordered covering $b_0$-shot integer batch. Since exact score maximization is NP-hard in general (\sref{app:complexity}), the circuit-search step uses a heuristic oracle. \Algref{alg:price-outer} summarizes the full workflow, assuming that initialization can supply a covering batch within budget $b_0$. Its stages are detailed below.

\begin{algorithm}[htbp]
\caption{Iterative library expansion and integer batch construction}
\label{alg:price-outer}
\KwIn{Coefficient magnitudes $w_P>0$, exponent $\alpha>0$, batch budget
$b_0\ge1$, circuit oracle, query budget $S\ge0$, MM interval $S_{\mathrm{corr}}\ge1$,
and margin $\delta_{\mathrm{ins}}\ge0$.}
\KwOut{Ordered covering $b_0$-shot batch with hit counts $\bm k$.}
Initialize a covering library $\cB$ via regularized greedy queries
[\eref{eq:price-fill}] (with coverage repair), with empirical fractions $q>0$\;
Reallocate $q$ on $\cB$ by MM updates [\eref{eq:price-mm}] and compute $\eta$
via \eref{eq:price-hit}\;
\While{fewer than $S$ oracle queries have been made}{
    Query the oracle at sharpened priorities $\omega_P\propto\ell_P^\gamma$
    ($\gamma\in\{1,1.5,2,3\}$, within the remaining query budget) and select, if available, the new circuit $V\notin\cB$ of largest unsharpened $\score_\alpha(V;\eta)$\;
    \If{a new candidate $V$ exists with $\score_\alpha(V;\eta)>1+\delta_{\mathrm{ins}}$}{
        Append $V$ to $\cB$, choose $t\in(0,1)$ lowering
        $f_\alpha\bigl(\eta+t(h_V-\eta)\bigr)$ [\eref{eq:price-line}], scale existing fractions
        by $1-t$ with fraction $t$ on $V$, and update $\eta$\;
    }
    Every $S_{\mathrm{corr}}$ queries, reallocate $q$ on $\cB$ by MM updates
    [\eref{eq:price-mm}] and update $\eta$\;
}
Run final MM reallocation on $\cB$\;
Round $b_0 q$ into a covering $b_0$-shot multiset $\bm m$ using
\eref{eq:price-lex} (retaining the warm baseline if better)\;
Polish $\bm m$ by improving single-shot exchanges [\eref{eq:price-exchange}],
order greedily by \eref{eq:price-lex}, and return the ordered batch\;
\end{algorithm}

\emph{Warm start, oracle queries, and virtual step.} To build an initial covering schedule, observe that adding one hit to a covered Pauli term decreases $L_\alpha$ by
\begin{equation}
    d_P(k_P)=w_P\left[k_P^{-\alpha}-(k_P+1)^{-\alpha}\right],\qquad k_P\ge 1.
    \label{eq:price-fill}
\end{equation}
During greedy initialization, replacing $k_P=0$ by a small floor $\varepsilon_0\in(0,1)$ ($\varepsilon_0=10^{-3}$ in our runs) simply avoids the divergence at zero counts so uncovered terms receive finite priority. After a fixed number of greedy queries using these regularized gains, any remaining uncovered terms are repaired by querying the oracle at unit priority on uncovered terms (falling back to one uncovered term at a time on a stall). Deduplicating hit rows yields the initial covering library $\cB$ and its empirical proportions $q$. The warm schedule must fit within budget $b_0$; if needed, pad it to that budget to obtain $\bm m_0$. If coverage repair exceeds the budget, the initialization has failed at that budget (which does not establish global infeasibility).

During library expansion, querying the oracle with sharpened priorities $\omega_P\propto\ell_P^\gamma$ ($\gamma\in\{1,1.5,2,3\}$) broadens candidate diversity and helps the heuristic oracle escape local basins. Each returned circuit is verified by exact hit evaluation and scored on the unsharpened $\ell_P$. This checks $h(V,P)$ without making oracle search exact. Rather than re-solving full-library MM after every insertion, whenever a new row $h_V$ with entries $h_{V,P}=h(V,P)$ satisfies $\score_\alpha(V;\eta)>1+\delta_{\mathrm{ins}}$ we take a fast one-dimensional virtual step along $\phi(t)=f_\alpha\bigl(\eta+t(h_V-\eta)\bigr)$, whose derivatives for $t\in[0,1)$ are
\begin{equation}
    \phi'(t)=-\sum_{P\in\cM}
      \frac{\alpha w_P(h_{V,P}-\eta_P)}
           {[\eta_P+t(h_{V,P}-\eta_P)]^{\alpha+1}},
    \qquad
    \phi''(t)=\sum_{P\in\cM}
      \frac{\alpha(1+\alpha)w_P(h_{V,P}-\eta_P)^2}
           {[\eta_P+t(h_{V,P}-\eta_P)]^{\alpha+2}}\ge 0.
    \label{eq:price-line}
\end{equation}
For any step cap $\varepsilon\in(0,1)$, continuity on $[0,1-\varepsilon]$ guarantees an attained minimum. Since $\score_\alpha(V;\eta)>1$ implies $\phi'(0)<0$ by \eref{eq:price-direction}, the minimizer lies in $(0,1-\varepsilon]$ and strictly lowers $f_\alpha$ while preserving $\eta>0$. Full-library MM updates [\eref{eq:price-mm}] run every $S_{\mathrm{corr}}$ queries---stopping once the relative optimality gap $1-s_{\max}^{-\alpha}$ (\thref{thm:price-certificate}) falls below tolerance or a step cap is reached---and once more after the final query.

The following guarantee concerns the idealized exact loop with $S_{\mathrm{corr}}=1$ and $\gamma=1$, with exact library solves and an exact oracle, rather than the heuristic used in the benchmarks.

\begin{proposition}[Finite termination under an exact oracle]
\label{prop:price-colgen}
Suppose the initial library is optimized exactly, every insertion in \Algref{alg:price-outer} is followed by an exact library solve on $\cB$, and every oracle call maximizes the original $\score_\alpha(U;\eta)$ exactly over the finite family $\cC_D$. Let $\delta_{\mathrm{ins}}=0$, impose no query budget, and stop when the maximum score equals $1$. Starting from an initial covering library $\cB_0\subseteq\cC_D$, the routine adds at most $|\cC_D\setminus\cB_0|$ circuits and terminates at a certified optimum of the full family $\cC_D$.
\end{proposition}

\begin{proof}
At each iteration, the current allocation $q$ is an exact optimum on the current library $\cB$, so every circuit in $\cB$ has score at most $1$ by \thref{thm:price-score}. If the exact oracle returns a circuit $V\in\cC_D$ with $\score_\alpha(V;\eta)>1$, then $V\notin\cB$, and adding $V$ strictly lowers the library optimum by \eref{eq:price-insertion}. Since each insertion strictly enlarges $\cB\subseteq\cC_D$ without revisiting previous libraries, at most $|\cC_D\setminus\cB_0|$ circuits can be added. When no circuit in $\cC_D$ scores above $1$, \coref{cor:price-full-family} certifies global optimality on $\cC_D$.
\end{proof}

\subsection{Finite-budget rounding and integer batch construction}\label{app:price-rounding}
\begin{proposition}[Finite-budget rounding]
\label{prop:integer-rounding}
For a covering continuous allocation with hit rates $\eta$ supported on $K$ circuits and any integer $b_0\ge K$, there is a covering $b_0$-shot allocation with loss at most $(b_0-K+1)^{-\alpha}f_\alpha(\eta)$.
\end{proposition}

\begin{proof}
Give each supported circuit $\lceil(b_0-K+1)q_j\rceil$ shots. Since $\lceil x\rceil<x+1$, the total number of these shots is strictly less than $(b_0-K+1)\sum_j q_j+K=b_0+1$. It is an integer, hence at most $b_0$. Assign any remaining shots to the same support. Each hit count is at least $(b_0-K+1)\eta_P$, proving the proposition.
\end{proof}

In particular, if the continuous optimum on $\cB$ uses $K$ circuits and $L_{\alpha,b_0}^\star$ denotes the minimum integer loss on $\cB$, then
\begin{equation}
\frac{\cA^\star_{\cB}}{b_0^\alpha}\le L_{\alpha,b_0}^\star\le
\frac{\cA^\star_{\cB}}{(b_0-K+1)^\alpha}.
\label{eq:integer-rounding}
\end{equation}
One may take $K\le r\le|\cM|$ by \pref{prop:price-structure}. Thus at most $K-1$ additional shots are needed to match the loss of a continuous allocation at a given integer budget. The lower bound follows by continuous relaxation, and the upper bound follows from the proposition applied to an optimal allocation.

This construction guarantees coverage and quantifies the rounding overhead. It is distinct from the greedy reconstruction and exchange polishing used in the reported benchmarks.

From the final continuous allocation $q$ on $\cB$, let $\eta$ be the unpruned hit-rate vector and set $s_{\max}=\max_{U\in\cB}\score_\alpha(U;\eta)$. By \thref{thm:price-certificate} and homogeneity, every covered $b_0$-shot integer schedule on $\cB$ obeys the library lower bound
\begin{equation}
    L_\alpha(\bm k)\ge
       b_0^{-\alpha}\frac{f_\alpha(\eta)}{s_{\max}^{\alpha}}.
\end{equation}
To reconstruct a covered integer batch, we drop negligible entries $q_j<1/(2b_0)$ whenever the remaining rows still cover $\cM$, renormalize to $\widetilde q$, and take floor counts $m_j=\lfloor b_0\widetilde q_j\rfloor$. Each of the $b_0-\sum_j m_j$ residual shots is assigned greedily to the surviving row with lexicographically largest key
\begin{equation}
    \left(\sum_{P\in\cM:\,k_P=0}w_Ph_{jP},\;
          \sum_{P\in\cM:\,k_P\ge 1}d_P(k_P)h_{jP}\right),
    \label{eq:price-lex}
\end{equation}
whose first entry prioritizes uncovered terms and whose second entry gives the exact covered loss reduction. Retaining the filled schedule only when it is covered and improves on the same-budget warm baseline $\bm m_0$ guarantees that rounding never degrades the initial schedule.

To refine the rounded integer counts, let $\cM_j=\{P\in\cM:h_{jP}=1\}$ denote the set of Pauli strings hit by circuit $U_j$. A unit exchange transferring one shot from donor $i$ to receiver $j$ is feasible whenever $m_i>0$ and every term in $\cM_i\setminus\cM_j$ satisfies $k_P\ge 2$, updating the hit-count vector to $\bm k'$ with entries $k'_P=k_P-h_{iP}+h_{jP}$. Common hits in $\cM_i\cap\cM_j$ cancel, giving the exact loss decrease
\begin{equation}
    \Delta_{i\to j}
    =L_\alpha(\bm k)-L_\alpha(\bm k')
    =\sum_{P\in\cM_j\setminus\cM_i}d_P(k_P)
     -\sum_{P\in\cM_i\setminus\cM_j}d_P(k_P-1).
    \label{eq:price-exchange}
\end{equation}
Every accepted exchange with $\Delta_{i\to j}>0$ preserves coverage and the total shot count while strictly lowering $L_\alpha$. To bound classical post-processing time on large libraries, our recorded runs restricted candidates to a capped set of receivers with the largest addition gains, paired each with its best feasible donor, and accepted moves exceeding a numerical tolerance up to a fixed move cap. Both policies guarantee monotone improvement at every accepted move, though neither certifies the global integer optimum.

Finally, we order the polished multiset $\bm m$ greedily from zero prefix counts using \eref{eq:price-lex} over circuits with remaining copies. This ordering leaves the full-batch counts $\bm k$ unchanged while prioritizing early coverage if execution stops before a full batch finishes; across repeated batches, the effect of within-batch order becomes negligible. Since the executed schedule is fixed prior to readout, \thref{thm:confidence} applies directly to its positive hit counts.
\section{Clifford gate alphabets and circuit search}\label{app:oracle}

\subsection{Measurement equivalence and the four-core decomposition}
\label{sec:app-cliff-cores}

Shallow classical shadow protocols bridge one-qubit Pauli measurements and global Clifford measurements using a depth-$D$ brickwall circuit on a one-dimensional chain, in which every two-qubit slot applies an element of the two-qubit Clifford group $\Cliff_2$~\cite{HuChoiYou23,BertoniEtAl24,IppolitiEtAl23,VanKirk24DSS}. While sampling uniformly from $\Cliff_2$ is inexpensive in randomized shadows, optimizing a deterministic measurement circuit on the same brickwall topology over all of $\Cliff_2$ ($11{,}520$ unitaries modulo global phase, or $720$ unsigned Pauli maps per slot) is highly redundant: Pauli signs do not alter which observables are diagonalized, and local Clifford rotations can be factored out of each two-qubit gate and merged into interleaved one-qubit layers. Here we determine a compact discrete gate alphabet that covers the exact same set of unsigned measurements as arbitrary $\Cliff_2$ circuits on the same fixed layout without increasing depth, and we examine whether this alphabet can be reduced further at depths $D=1$ and $D=2$.

We characterize Clifford measurements through their unsigned conjugation action on Pauli operators. Let $\Cliff_n$ denote the $n$-qubit Clifford group modulo global phase, and let $\cP_n=\{I,X,Y,Z\}^{\otimes n}$ be the set of unsigned $n$-qubit Pauli strings. Represent an unsigned Pauli string by a binary vector $\bm v=(x_1,\ldots,x_n,z_1,\ldots,z_n)\in\Ftwo^{2n}$, where the pair $(x_j,z_j)$ takes the values $(0,0)$, $(1,0)$, $(0,1)$, and $(1,1)$ for $I$, $X$, $Z$, and $Y$ on qubit $j$, respectively. Two strings $\bm v=(x_1,\ldots,x_n,z_1,\ldots,z_n)$ and $\bm w=(x'_1,\ldots,x'_n,z'_1,\ldots,z'_n)$ commute if and only if their symplectic inner product vanishes,
\begin{equation}
    [\bm v,\bm w]=\sum_{j=1}^n(x_jz'_j+z_jx'_j)=0\pmod 2,
    \label{eq:cliff-symplectic}
\end{equation}
and conjugation by a Clifford unitary induces an invertible linear map that preserves this pairing, called a symplectic map. The group of these maps is $\Sp(2n,2)$. Up to Pauli signs, every symplectic map is induced by a Clifford unitary; the kernel of the homomorphism $\Cliff_n\to\Sp(2n,2)$ is the Pauli group modulo global phase~\cite{AaronsonG04}. Throughout, operator products act from right to left (so in $U=U_D\cdots U_1$, $U_1$ acts on the state first and $U_D$ immediately precedes readout), and tensor factors retain their physical qubit labels.

A Clifford circuit $U\in\Cliff_n$ \emph{hits} an unsigned Pauli string $P\in\cP_n$ under computational-basis readout when $UPU^\dagger$ is diagonal, i.e., a signed tensor product of $I$ and $Z$. Equivalently, $P$ belongs to the \emph{unsigned measured subspace}
\begin{equation}
    \Zsub(U)=U^\dagger\{I,Z\}^{\otimes n}U\quad(\text{modulo signs}),
    \label{eq:cliff-subspace}
\end{equation}
so the hit indicator $h(U,P)\in\{0,1\}$ equals $1$ if $P\in\Zsub(U)$ and $0$ otherwise. Viewed inside $\Ftwo^{2n}$, $\Zsub(U)$ is an $n$-dimensional isotropic subspace (the pairing vanishes between all its elements). It represents the stabilizer group of $U^\dagger\ket{0^n}$ when Pauli signs are ignored. Two circuits are \emph{measurement-equivalent} when their unsigned measured subspaces coincide. For any subsystem $A\subseteq\{1,\ldots,n\}$ with complement $\bar{A}=\{1,\ldots,n\}\setminus A$, let $\Zsub_A\subseteq\Zsub$ be the subspace of operators supported exclusively on $A$ (acting as $I$ on $\bar{A}$). The entanglement entropy (in bits) of the stabilizer state $U^\dagger\ket{0^n}$ between $A$ and $\bar{A}$ is given by~\cite{FattalEtAl04Entropy}
\begin{equation}
    S_A(\Zsub)=|A|-\dim_{\Ftwo}\Zsub_A.
    \label{eq:cliff-entropy}
\end{equation}
To see the formula, recall that the projector onto a pure stabilizer state is the average of its signed stabilizers. Tracing out $\bar A$ removes all stabilizers that act nontrivially on it. The remaining sum is proportional to a projector of rank $2^{|A|-\dim\Zsub_A}$, with equal nonzero eigenvalues. Its entropy is therefore given by \eref{eq:cliff-entropy}. This quantity is invariant under unitaries acting separately on $A$ and on $\bar A$.

A fixed depth-$D$ circuit layout consists of an ordered sequence of $D$ \emph{matchings} (layers of disjoint two-qubit gate slots) interleaved with $D+1$ layers of one-qubit Cliffords (before the first matching, between consecutive matchings, and immediately before readout), ordered from the state toward readout; only the two-qubit layers are counted in $D$. For an even number $n\ge4$ of qubits arranged on a periodic ring (sites $1,\ldots,n$ with $n+1\equiv 1$), the alternating brickwall matchings are
\begin{equation}
    E_0=\{(1,2),(3,4),\ldots,(n-1,n)\},\qquad
    E_1=\{(2,3),(4,5),\ldots,(n,1)\}.
    \label{eq:cliff-matchings}
\end{equation}
For $n=2$, the two matchings coincide, and the circuit reduces to repeated gates on one pair.

\begin{figure}[htbp]
    \centering
    \includegraphics[width=138.9mm]{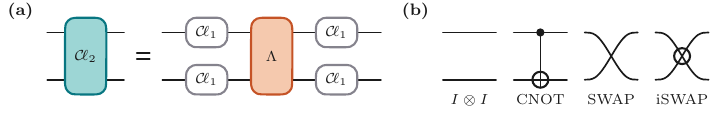}
    \caption{Every two-qubit Clifford is a core $\Lambda\in\cG^{(2)}$ dressed by
    one-qubit Cliffords (\thref{thm:cliff-four-cores}).}
    \label{fig:cliff-cores}
\end{figure}

Modulo signs, each one-qubit Clifford permutes $\{X,Y,Z\}$. The $24$ elements of $\Cliff_1$ have a four-element Pauli kernel. Thus, the six gates
\begin{equation}
    \cG^{(1)}=\{I,\rmH,\rmS,\rmH\rmS\rmH,\rmS\rmH,\rmH\rmS\}
    \label{eq:cliff-one-gates}
\end{equation}
exhaust all unsigned one-qubit Clifford actions (\tabref{tab:cliff-local}), where $\rmH$ is the Hadamard gate and $\rmS=\diag(1,\rmi)$ is the phase gate. For the two-qubit slots, we define the four-core gate set (\tabref{tab:cliff-cores})
\begin{equation}
    \cG^{(2)}=\{\I2,\CX,\SW,\IS\},
    \label{eq:cliff-four-cores}
\end{equation}
where $\CX$ has its control on the first qubit and $\IS$ maps $\ket{01}\mapsto\rmi\ket{10}$ and $\ket{10}\mapsto\rmi\ket{01}$ while fixing $\ket{00}$ and $\ket{11}$, so that $\IS^\dagger=(Z\otimes Z)\IS$. \thref{thm:cliff-four-cores} (illustrated in \fref{fig:cliff-cores}) shows that every two-qubit Clifford factors into one of these four cores dressed by one-qubit Cliffords.

\begin{table}[htbp]
    \centering
    \caption{Unsigned one-qubit axis permutations.}\label{tab:cliff-local}
    \setlength{\tabcolsep}{6pt}
    \begin{tabular}{@{}ccccccc@{}}
        \toprule
        Index & $0$ & $1$ & $2$ & $3$ & $4$ & $5$ \\
        \midrule
        Gate & $I$ & $\rmH$ & $\rmS$ & $\rmH\rmS\rmH$ & $\rmS\rmH$ & $\rmH\rmS$ \\
        Action & --- & $X\leftrightarrow Z$ & $X\leftrightarrow Y$
            & $Y\leftrightarrow Z$ & $X\to Z\to Y$ & $X\to Y\to Z$ \\
        \bottomrule
    \end{tabular}
\end{table}

\begin{table}[htbp]
    \centering
    \caption{Unsigned generator images $P'=UPU^\dagger$ for the four cores.}\label{tab:cliff-cores}
    \setlength{\tabcolsep}{7pt}
    \begin{tabular}{@{}clcccc@{}}
        \toprule
        Index & Core & $XI$ & $ZI$ & $IX$ & $IZ$ \\
        \midrule
        $0$ & $\I2$ & $XI$ & $ZI$ & $IX$ & $IZ$ \\
        $1$ & $\CX$ & $XX$ & $ZI$ & $IX$ & $ZZ$ \\
        $2$ & $\SW$ & $IX$ & $IZ$ & $XI$ & $ZI$ \\
        $3$ & $\IS$ & $ZY$ & $IZ$ & $YZ$ & $ZI$ \\
        \bottomrule
    \end{tabular}
\end{table}

\begin{theorem}[Four-core completeness on fixed slots]
\label{thm:cliff-four-cores}
Up to global phase, every two-qubit Clifford has the form $U=L_{\mathrm{out}}\Lambda L_{\mathrm{in}}$, where $L_{\mathrm{in}},L_{\mathrm{out}}\in\Cliff_1^{\otimes 2}$ are products of one-qubit Cliffords and $\Lambda\in\cG^{(2)}$. Fix any ordered sequence of matchings with arbitrary one-qubit Clifford layers at every matching boundary. Every circuit with arbitrary two-qubit Cliffords on those slots is then measurement-equivalent to a circuit using $\cG^{(2)}$ on two-qubit slots and $\cG^{(1)}$ on one-qubit slots.
\end{theorem}

\begin{proof}
Write the two-qubit symplectic space as $\Ftwo^4=V_1\oplus V_2$, where $V_j=\langle e_j,f_j\rangle_{\Ftwo}$ is spanned by the vectors $e_j,f_j$ corresponding to $X_j,Z_j$ on qubit $j\in\{1,2\}$. Set $K=\Sp(V_1)\times\Sp(V_2)$, the subgroup of symplectic maps acting separately on the two qubits. It has order $|K|=6^2=36$. We classify the possible symplectic maps up to pre- and post-composition with elements of $K$. For a map $F$, this equivalence class is the double coset $KFK=\{LFR:L,R\in K\}$. For any symplectic map $F\in\Sp(4,2)$, let $\pr_i:\Ftwo^4\to V_i$ denote the coordinate projection onto $V_i$. The $2\times 2$ rank profile $r_{ij}(F)=\dim_{\Ftwo}\pr_i(FV_j)$ is invariant under left and right multiplication by $K$. Writing $F_\Lambda\in\Sp(4,2)$ for the symplectic map induced by each core $\Lambda\in\cG^{(2)}$, evaluating $(r_{ij}(F_\Lambda))$ from \tabref{tab:cliff-cores} gives
\begin{equation}
    \I2:\begin{pmatrix}2&0\\0&2\end{pmatrix},\quad
    \CX:\begin{pmatrix}2&1\\1&2\end{pmatrix},\quad
    \SW:\begin{pmatrix}0&2\\2&0\end{pmatrix},\quad
    \IS:\begin{pmatrix}1&2\\2&1\end{pmatrix},
    \label{eq:cliff-rank-profiles}
\end{equation}
which distinguishes the four double cosets $KF_\Lambda K$. To count their sizes, the map $(L,R)\mapsto LFR$ has equally sized fibers of size $|K\cap F K F^{-1}|$, since two pairs represent the same product exactly when their differences correspond to an element of this intersection. Consequently,
\begin{equation}
    |KFK|=\frac{|K|^2}{|K\cap FKF^{-1}|}.
    \label{eq:double-coset-size}
\end{equation}
Both $\I2$ and $\SW$ normalize $K$ (conjugation leaves $K$ invariant), giving sizes $|K|=36$.

 For $\CX$, the two image planes are
\begin{equation}
    F_{\CX}V_1=\langle e_1+e_2,f_1\rangle_{\Ftwo},\quad
    F_{\CX}V_2=\langle e_2,f_1+f_2\rangle_{\Ftwo}.
    \label{eq:cnot-planes}
\end{equation}
Since $V_1\cap F_{\CX}V_1=\langle f_1\rangle_{\Ftwo}$ and $V_2\cap F_{\CX}V_2=\langle e_2\rangle_{\Ftwo}$, any element of the stabilizer intersection $K\cap F_{\CX}KF_{\CX}^{-1}$ must fix $\langle f_1\rangle_{\Ftwo}$ and $\langle e_2\rangle_{\Ftwo}$. Conversely, fixing $f_1$ and $e_2$, each of the four local symplectic maps $e_1\mapsto e_1+af_1$ and $f_2\mapsto f_2+be_2$ with $a,b\in\Ftwo$ preserves both image planes. These four maps form the entire intersection, so the $\CX$ double coset has size $|K|^2/4=36^2/4=324$. The unitary identity $\IS=(\rmS\otimes\rmS)\,\SW\,\CZ$, with $\CZ=(I\otimes\rmH)\,\CX\,(I\otimes\rmH)$, places $\IS$ in the $\SW$ translate of the $\CX$ double coset, also of size $324$. To count $\Sp(4,2)$, choose the first nonzero basis vector in $2^4-1=15$ ways. For each chosen vector $\bm v$, the condition $[\bm v,\bm w]=1$ defines an affine hyperplane of size $2^3=8$, giving eight choices for its partner $\bm w$. Their span is a symplectic plane; its symplectic orthogonal complement is another plane, in which a paired basis can be chosen in $3\cdot2$ ways. Thus, $|\Sp(4,2)|=720$. Since $36+324+36+324=720$, the four distinct double cosets exhaust the group. The Pauli kernel is local, so the same factorization lifts to Clifford unitaries modulo global phase. Finally, factoring every two-qubit gate on a fixed sequence of matchings produces local dressings that merge into adjacent one-qubit layers; replacing each merged one-qubit gate by its $\cG^{(1)}$ representative preserves every unsigned Pauli image and hence $\Zsub(U)$.
\end{proof}

The four cores represent distinct double cosets of the local symplectic subgroup, of sizes $36$, $324$, $36$, and $324$ in the order of \eref{eq:cliff-four-cores}.

\subsection{Single-matching equivalence and necessity of \texorpdfstring{$\IS$}{iSWAP} at depth two}\label{sec:app-cliff-depth}
\begin{figure}[htbp]
    \centering
    \includegraphics[width=115.1mm]{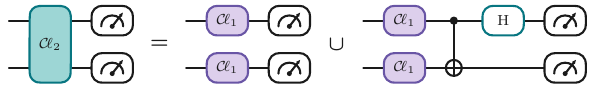}
    \caption{On one matching, Clifford measurements split into a product
    measurement and a Bell measurement, so only $\{\I2,\CX\}$ is required.
    The symbols $=$ and $\cup$ equate measurement families, not circuits.}
    \label{fig:cliff-single-layer}
\end{figure}

\begin{figure}[htbp]
    \centering
    \includegraphics{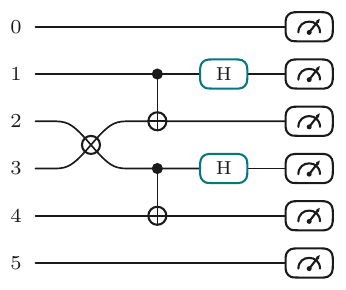}
    \caption{Four-core implementation of the unsigned measurement of $U_\star$
    in \eref{eq:cliff-witness}, shown in measurement order.  Wire
    $j\in\{0,\ldots,5\}$ corresponds to qubit $j+1$.  The $\IS$ gate acts on
    wires $(2,3)$, the $\CX$ gates on $(1,2)$ and $(3,4)$, and the Hadamard gates
    on wires $1$ and $3$.  Idle slots are omitted.}
    \label{fig:cliff-witness}
\end{figure}

We next ask whether the four-core alphabet $\cG^{(2)}$ can be reduced further without changing the circuit topology. On a single matching---or on the terminal matching immediately before readout---local Clifford freedom absorbs both $\SW$ and $\IS$, leaving only $\{\I2,\CX\}$ (\fref{fig:cliff-single-layer}). At depth $D=2$, however, restricting to $\{\I2,\CX\}$ (or even to $\cG_{\mathrm{red}}=\{\I2,\CX,\SW\}$) can no longer cover all two-qubit Clifford measurements on the same brickwall slots: an internal $\IS$ core is required. To exhibit this on a six-qubit periodic ring, specialize \eref{eq:cliff-matchings} to
\begin{equation}
    E_0=\{(1,2),(3,4),(5,6)\},\qquad
    E_1=\{(2,3),(4,5),(6,1)\},
    \label{eq:cliff-witness-matchings}
\end{equation}
applied in the order $E_0$ followed by $E_1$ before readout, and consider the witness circuit $U_\star=V_\star^\dagger$ with preparation unitary
\begin{equation}
    V_\star=\IS_{34}\,\CX_{23}\,\CX_{45}\,\rmH_2\rmH_4.
    \label{eq:cliff-witness}
\end{equation}
In measurement order, $U_\star=\rmH_2\rmH_4\,\CX_{45}\,\CX_{23}\,\IS_{34}^\dagger$. Replacing $\IS^\dagger=(Z\otimes Z)\IS$ by $\IS$ preserves the unsigned measurement; this four-core implementation of $U_\star$ is shown in \fref{fig:cliff-witness}. \pref{prop:cliff-single-layer} proves both the single-matching reduction and that no circuit using $\cG_{\mathrm{red}}$ on these depth-two slots reproduces $\Zsub(U_\star)$.

\begin{proposition}[Single-matching reduction and necessity of \texorpdfstring{$\IS$}{iSWAP} at depth two]
\label{prop:cliff-single-layer}
Every unsigned Clifford measurement on one matching is measurement-equivalent to one using only $\{\I2,\CX\}$, with reselected one-qubit Cliffords. The same replacement applies to the terminal matching of a deeper circuit after reselecting its boundary one-qubit layers. On the fixed six-qubit depth-two layout of \eref{eq:cliff-witness-matchings}, however, the four-core alphabet $\cG^{(2)}$ realizes the measurement of \eref{eq:cliff-witness}, whereas no circuit using $\cG_{\mathrm{red}}=\{\I2,\CX,\SW\}$ on those same slots does so, even with arbitrary one-qubit Cliffords.
\end{proposition}

\begin{proof}
For a single qubit pair, let $\Zsub$ be its two-dimensional unsigned measured subspace. If $\Zsub$ contains a weight-one Pauli, local Cliffords map that generator to $ZI$ (or symmetrically to $IZ$). Commutation then forces the first-qubit factor of the second generator to be $I$ or $Z$, so multiplying it by $ZI$ if needed and rotating the second qubit yields the product stabilizer $\langle ZI,IZ\rangle_{\Ftwo}$, realized by $\I2$. Otherwise, the two distinct weight-two generators commute globally and therefore anticommute on both qubits. Local Cliffords map them to $XX$ and $ZZ$, the Bell stabilizer realized in measurement order by a $\CX$ gate followed by a Hadamard on its control. Disjoint pairs in one matching reduce independently. In a deeper circuit, treating the terminal matching and its adjacent one-qubit layers as a suffix gives that suffix the same unsigned measured subspace; conjugating both subspaces by the unchanged prefix preserves equality and hence the full measurement.

For the depth-two lower bound, read $V_\star$ in \eref{eq:cliff-witness} as a state-preparation circuit acting on $\ket{0}^{\otimes 6}$: it prepares Bell pairs on qubit pairs $(2,3)$ and $(4,5)$, leaves qubits $1$ and $6$ in $\ket{0}$, and applies $\IS_{34}$. Direct unsigned conjugation of the initial stabilizer generators $\{Z_1,\ldots,Z_6\}$ gives
\begin{equation}
    \Zsub_\star=\langle ZIIIII,\,IXZYII,\,IZIZII,\,IIYZXI,\,IIZIZI,\,IIIIIZ
    \rangle_{\Ftwo}.
    \label{eq:cliff-witness-subspace}
\end{equation}
For any $A$, the subspace supported on $A$ is the kernel of the restriction map to its complement. The restrictions of the six generators in \eref{eq:cliff-witness-subspace} to the complement of $A$ have binary ranks $6,5,5,4$ for $A=\{3,4\},\{1,2\},\{1,2,3\},\{1,2,4\}$, respectively. These ranks follow by inspecting the independent $X$ and $Z$ components on the complement. Subtracting these ranks from $6$ gives dimensions $0,1,1,2$. Thus \eref{eq:cliff-entropy} yields the entanglement entropies
\begin{equation}
    S_{\{3,4\}}(\Zsub_\star)=2,\qquad
    S_{\{1,2\}}(\Zsub_\star)=1,\qquad
    S_{\{1,2,3\}}(\Zsub_\star)=2,\qquad
    S_{\{1,2,4\}}(\Zsub_\star)=1.
    \label{eq:cliff-entropies}
\end{equation}

Suppose for contradiction that a $\cG_{\mathrm{red}}$ circuit $U$ on the same slots of \eref{eq:cliff-witness-matchings} had $\Zsub(U)=\Zsub_\star$. Running the preparation circuit $U^\dagger$ on $\ket{0}^{\otimes 6}$ applies matching $E_1$ followed by matching $E_0$, interleaved with arbitrary one-qubit layers. Immediately after $E_1$, the state is a tensor product of pure two-qubit stabilizer states on the disjoint pairs $(2,3)$, $(4,5)$, and $(6,1)$, with one-qubit entanglement entropies $e_{23},e_{45},e_{61}\in\{0,1\}$. Since every gate in $E_0$ acts wholly within $\{1,2\}$, $\{3,4\}$, or $\{5,6\}$, the final layer $E_0$ and all one-qubit gates leave both $S_{\{3,4\}}$ and $S_{\{1,2\}}$ unchanged. Additivity across the product state after $E_1$ therefore gives $S_{\{3,4\}}=e_{23}+e_{45}$ and $S_{\{1,2\}}=e_{23}+e_{61}$, so \eref{eq:cliff-entropies} forces $(e_{23},e_{45},e_{61})=(1,1,0)$.

Consequently, immediately after $E_1$ the state consists of Bell pairs on $(2,3)$ and $(4,5)$ and product states on qubits $1$ and $6$, and thus factorizes between $\{1,2,3\}$ and $\{4,5,6\}$. In the final layer $E_0$, only slot $(3,4)$ connects these two subsystems, while slots $(1,2)$ and $(5,6)$ act wholly within one of them. If slot $(3,4)$ carries $\I2$, the final state remains a product and $S_{\{1,2,3\}}=0$; if it carries $\CX$, which is a sum of two product operators across this cut, the Schmidt rank of the resulting state is at most two because the initial state is a product across the cut. Its entropy is at most one bit, giving $S_{\{1,2,3\}}\le 1$. Both choices violate $S_{\{1,2,3\}}=2$ in \eref{eq:cliff-entropies}. If instead slot $(3,4)$ carries $\SW$, exchanging qubits $3$ and $4$ moves the two Bell pairs to $(2,4)$ and $(3,5)$ while leaving qubits $1$ and $6$ unentangled, so the state factorizes between $\{1,2,4\}$ and $\{3,5,6\}$. Since the remaining $E_0$ gates on $(1,2)$ and $(5,6)$ and all one-qubit Cliffords act wholly within $\{1,2,4\}$ or within $\{3,5,6\}$, this yields $S_{\{1,2,4\}}=0$, contradicting $S_{\{1,2,4\}}=1$ in \eref{eq:cliff-entropies}. No gate in $\cG_{\mathrm{red}}$ can therefore reproduce $\Zsub_\star$.
\end{proof}

Thus $\IS$ cannot be omitted if we wish to cover all unsigned two-qubit Clifford measurements on the same depth-two brickwall topology; in particular, $\{\I2,\CX\}$ alone (or even $\cG_{\mathrm{red}}$) does not suffice at $D=2$, although this witness does not settle whether $\IS$ remains necessary at larger fixed depth $D\ge 3$.

\subsection{Product ensembles, exact gradients, and conditional projection}
\label{sec:app-oracle-projection}

Each outer oracle query seeks a circuit $U$ maximizing a linear hit reward over a circuit family on a fixed layout with gate choices in $\prod_a\cG_a$ and $M_{\mathrm{gate}}$ gate slots ($a=1,\ldots,M_{\mathrm{gate}}$), where $\cG_a$ is a finite nonempty gate alphabet on slot $a$ encoding layout and hardware restrictions (such as $\cG^{(1)}$ on one-qubit slots and $\cG^{(2)}$ on two-qubit slots). Each tuple of choices defines a circuit in $\cC_D$; distinct tuples may implement the same unitary. Since exact maximization over $\cC_D$ is NP-hard (\sref{app:complexity}), we relax the discrete domain to a factorized product ensemble $\Pi=\bigotimes_a\pi_a$ over gates, jointly optimize the expected reward across all layers via exact softmax gradients, and round back to a deterministic circuit by sequential conditional projection.

Formally, for nonnegative priorities $\omega_P\ge 0$ ($P\in\cM$) and a product gate law $\Pi=\bigotimes_a\pi_a$, define the deterministic hit reward $R_\omega(U)$ and its ensemble expectation $\cR_\omega(\Pi)$ by
\begin{equation}
    R_\omega(U)=\sum_{P\in\cM}\omega_P h(U,P),\qquad
    \cR_\omega(\Pi)=\bbE_{U\sim\Pi}[R_\omega(U)].
    \label{eq:expected-reward}
\end{equation}
Let $\Pi_{a\leftarrow g}$ denote the product law obtained by replacing $\pi_a$ with a point mass at gate $g\in\cG_a$. Parametrizing each slot distribution by real logits $\theta=(\theta_{a,g})$ at inverse temperature $\beta>0$ gives the product ensemble $\Pi_\theta=\bigotimes_a\pi_a(\theta)$, with conditional reward and softmax gate probabilities
\begin{equation}
    \cR_\omega(a,g)=\cR_\omega(\Pi_{a\leftarrow g}),
    \qquad
    \pi_{a,g}(\theta)=\frac{\exp(\beta\theta_{a,g})}
    {\sum_{g'\in\cG_a}\exp(\beta\theta_{a,g'})}.
    \label{eq:app-conditional}
\end{equation}
Expanding the expectation over slot $a$ writes $\cR_\omega(\Pi)$ as a convex combination of the conditional rewards $\cR_\omega(a,g)$:
\begin{equation}
    \cR_\omega(\Pi)=\sum_{g\in\cG_a}\pi_{a,g}\cR_\omega(a,g)
    \le\max_{g\in\cG_a}\cR_\omega(a,g).
    \label{eq:app-conditional-average}
\end{equation}
The conditional reward $\cR_\omega(a,g')$ does not depend on the logits of slot $a$, since that slot is fixed. Differentiating the softmax probabilities in \eref{eq:app-conditional} gives
\begin{equation}
    \frac{\partial\pi_{a,g'}}{\partial\theta_{a,g}}=\beta\pi_{a,g'}(\delta_{g'g}-\pi_{a,g}),
    \label{eq:softmax-derivative}
\end{equation}
where $\delta_{g'g}$ is the Kronecker delta. Substitution into \eref{eq:app-conditional-average} gives the exact logit gradient
\begin{equation}
    \frac{\partial\cR_\omega}{\partial\theta_{a,g}}
    =\sum_{g'\in\cG_a}\beta\pi_{a,g'}(\delta_{g'g}-\pi_{a,g})\cR_\omega(a,g')
    =\beta\pi_{a,g}\bigl[\cR_\omega(a,g)-\cR_\omega(\Pi)\bigr].
    \label{eq:logit-gradient}
\end{equation}
The next proposition guarantees that sequential conditional projection converts any ensemble $\Pi$ into a deterministic circuit without losing expected reward, and that the continuous relaxation is tight.

\begin{proposition}[Conditional projection guarantee]
\label{prop:app-oracle-projection}
For any product ensemble $\Pi$ and nonnegative priorities $\omega$, sequentially visit the slots in any order. Under the current law, replace each visited factor by a point mass at a gate of largest conditional reward. The resulting circuit $U_\omega(\Pi)$ satisfies
\begin{equation}
    R_\omega\bigl(U_\omega(\Pi)\bigr)\ge\cR_\omega(\Pi).
    \label{eq:projection-guarantee}
\end{equation}
Moreover,
\begin{equation}
    \max_{\Pi}\cR_\omega(\Pi)
    =\max_{U\in\cC_D}R_\omega(U)
    =\sup_{\theta}\cR_\omega(\Pi_\theta).
    \label{eq:app-oracle-tight}
\end{equation}
\end{proposition}

\begin{proof}
At each visit, \eref{eq:app-conditional-average} bounds the current reward by the maximum attained by the selected point mass. The reward cannot decrease, and the last law is a point mass at $U_\omega(\Pi)$. Setting $\omega_P=\ell_P$ and dividing by $\sum_P\eta_P\ell_P>0$ gives \eref{eq:score-projection}.

Every product-law expectation is a convex combination of circuit rewards, so it is at most $\max_U R_\omega(U)$. Conversely, each circuit is a product-simplex vertex, approached by softmax laws as the relevant logit gaps diverge. This proves \eref{eq:app-oracle-tight}.
\end{proof}

\begin{corollary}[Retaining the better projection]\label{cor:app-oracle-baseline}
Let $\Pi_0$ be the initial ensemble, $U_0=U_\omega(\Pi_0)$ its greedy projection, and $U_T=U_\omega(\Pi_{\theta_T})$ the projection of any final ensemble. Retaining the higher-reward circuit $U_{\mathrm{out}}\in\{U_0,U_T\}$ gives
\begin{equation}
    R_\omega(U_{\mathrm{out}})
    \ge\max\{R_\omega(U_0),\cR_\omega(\Pi_{\theta_T})\}
    \ge\cR_\omega(\Pi_0).
    \label{eq:app-oracle-retention}
\end{equation}
\end{corollary}

\begin{proof}
Both projected circuits have rewards at least as large as the expectations before projection by \pref{prop:app-oracle-projection}. By construction, the retained reward is the larger of these two circuit rewards, giving \eref{eq:app-oracle-retention}.
\end{proof}

Subtracting the initial projected reward from the first inequality in \eref{eq:app-oracle-retention} gives the following quantitative guarantee. Let $\Delta_T=\cR_\omega(\Pi_{\theta_T})-\cR_\omega(\Pi_0)$ be the improvement in expected reward and $G_0=R_\omega(U_0)-\cR_\omega(\Pi_0)$ the initial projection gain. Then,
\begin{equation}
    R_\omega(U_{\mathrm{out}})-R_\omega(U_0)
    \ge\max\{0,\Delta_T-G_0\}.
    \label{eq:app-oracle-gap}
\end{equation}

\subsection{Exact Pauli-transfer contraction and its complexity}
\label{sec:app-tensor}

To optimize and project a product ensemble, we need to evaluate the expected reward $\cR_\omega(\Pi)$, all conditional rewards $\cR_\omega(a,g)$, and the logit gradient in \eref{eq:logit-gradient} without enumerating $4^n$ Pauli strings. We show how sign-free Pauli-transfer tensors reduce this evaluation on a depth-$D$ periodic brickwall to cyclic products of $4^{D-1}\times 4^{D-1}$ matrices and how a shared DAG reuses repeated target substrings. Preserving the internal structure of each matrix instead of forming dense products improves the forward and gradient cost to $\cO\left(|\cM|nD\,4^{2D}\right)$.

\begin{figure}[htbp]
    \centering
    \includegraphics[width=0.85\linewidth,trim=0 8bp 0 8bp,clip]{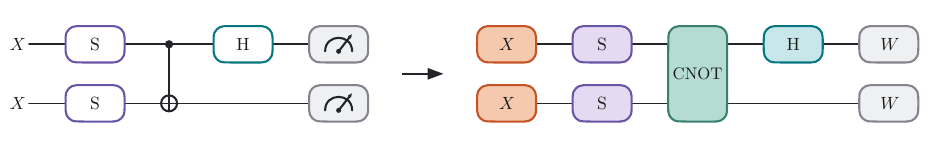}
    \caption{Unsigned Pauli-transfer network.  Input tensors select the
    target, gate tensors conjugate its label, and the boundary $W$ accepts
    $I$ and $Z$.  The contraction equals \eref{eq:app-tn-hit}.}
    \label{fig:app-tn-port}
\end{figure}

The hit indicator depends only on unsigned Pauli conjugation. For $P\in\cP_n$, write $P^{[k]}\in\{I,X,Y,Z\}$ for the one-qubit Pauli factor of $P$ on site $k\in\{1,\ldots,n\}$, and let $\ket P$ denote the real orthonormal label vector of $P$ (not a quantum state), ordered on each site as $(I,X,Y,Z)$. If an $m$-qubit Clifford gate $G$ ($m\in\{1,2\}$) maps $P\in\cP_m$ to $\varepsilon_G(P)\tau_G(P)$ with sign $\varepsilon_G(P)\in\{\pm 1\}$ and unsigned image $\tau_G(P)\in\cP_m$, define its sign-free transfer tensor by
\begin{equation}
    T_G=\sum_{P\in\cP_m}\ket{\tau_G(P)}\!\bra P,
    \qquad
    \braket{Q|T_G|P}
    =\delta_{Q,\tau_G(P)}
    =\left[2^{-m}\Tr\left(QGPG^\dagger\right)\right]^2
    \quad (P,Q\in\cP_m).
    \label{eq:app-oracle-transfer}
\end{equation}
Connecting output and input legs composes these maps. Thus, for a circuit $U=g_{M_{\mathrm{gate}}}\cdots g_1$ (ordered from the state at slot $1$ toward readout at slot $M_{\mathrm{gate}}$), the transfer operator is $T_U=T_{g_{M_{\mathrm{gate}}}}\cdots T_{g_1}$, with each factor acting trivially off its support. The boundary $\ket{W_n}=\ket W^{\otimes n}$, where $\ket W=\ket I+\ket Z$, accepts exactly the diagonal labels, so
\begin{equation}
    h(U,P)=\braket{W_n|T_U|P}.
    \label{eq:app-tn-hit}
\end{equation}
The dense $4^n\times4^n$ transfer matrix is never formed (\fref{fig:app-tn-port}).

For the product law $\Pi=\bigotimes_a\pi_a$, average each gate tensor before contraction:
\begin{equation}
    T_a(\pi_a)=\sum_{g\in\cG_a}\pi_{a,g}T_g,
    \quad
    T_\Pi=T_{M_{\mathrm{gate}}}(\pi_{M_{\mathrm{gate}}})\cdots T_1(\pi_1),
    \quad
    \bbE_{U\sim\Pi}[h(U,P)]=\braket{W_n|T_\Pi|P}.
    \label{eq:app-tn-probability}
\end{equation}
Expanding the local sums recovers the product-law average. Replacing one mixed tensor by $T_g$ gives the conditional reward in \eref{eq:app-conditional}; making every distribution one-hot gives the fixed-circuit hit.

This four-label network is equivalent to the two-copy construction in \rcite{VanKirk24DSS}. Define the two-copy diagonal readout operator
\begin{equation}
    \cW_n=\left(\frac{\I2+Z\otimes Z}{4}\right)^{\otimes n}.
    \label{eq:app-oracle-two-copy}
\end{equation}
Then $\Tr\left(\cW_nQ^{\otimes2}\right)=1$ for any diagonal Pauli $Q$ and zero otherwise. Clifford signs disappear upon squaring, and hence
\begin{equation}
    \bbE_{U\sim\Pi}[h(U,P)]=\bbE_{U\sim\Pi}\Tr\left[\cW_n \left(UPU^\dagger\right)^{\otimes2}\right].
    \label{eq:two-copy-identity}
\end{equation}
\Eref{eq:app-tn-probability} evaluates the same quantity directly in the unsigned Pauli basis.

Now let an even number $n\ge4$ of qubits form a periodic brickwall with $D\ge 1$ two-qubit layers (indexed $r=0,\ldots,D-1$ from the state toward readout) and $D+1$ one-qubit layers. Label the $n_b=n/2$ unshifted pairs $(2i+1,2i+2)\in E_0$ in \eref{eq:cliff-matchings} as columns $i=0,\ldots,n_b-1$; even two-qubit layers ($r$ even) act on $E_0$, and odd two-qubit layers ($r$ odd) act on $E_1$. Assign each unshifted gate to its input-pair column and each shifted gate to the column on its left, cyclically. Across every interface between consecutive two-qubit layers, one wire stays in its column and one crosses each column boundary. The resulting column decomposition therefore has exactly $D-1$ four-valued indices across every boundary.

\begin{figure}[htbp]
    \centering
    \includegraphics[width=0.92\textwidth]{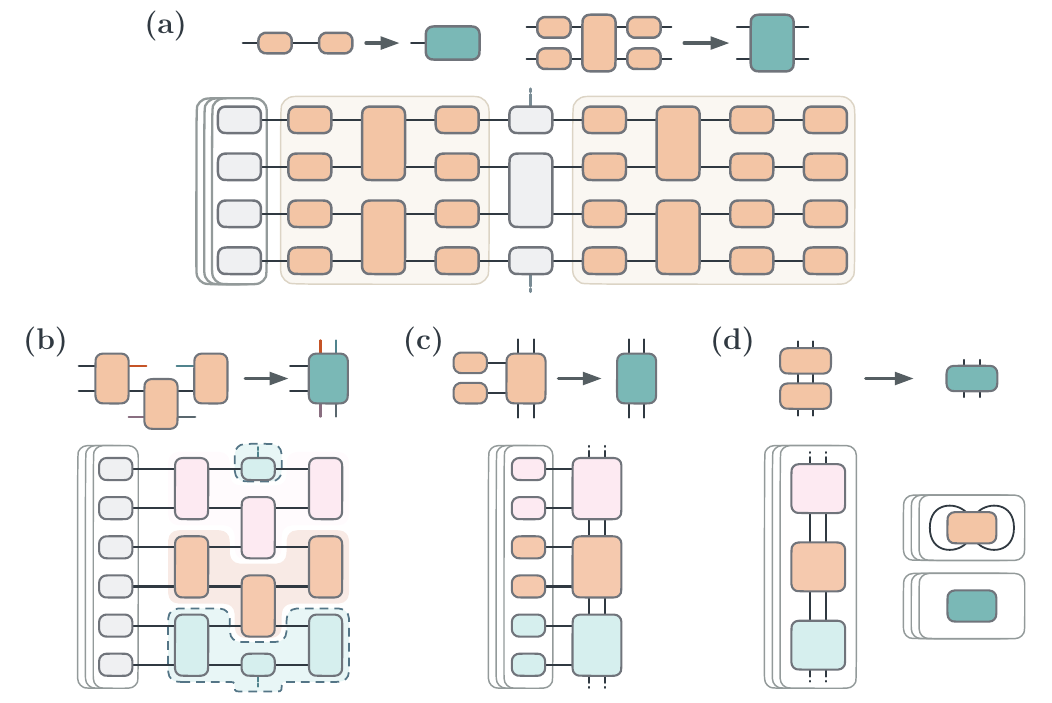}
    \caption{Periodic brickwall contraction.  (a)~One-qubit maps fuse or are
    absorbed by \eref{eq:app-oracle-absorb}.  (b)~A backward sweep preserves
    the shifted bond across sites $n$ and $1$.  (c)~The target pair label
    selects a matrix slice.  (d)~Their ordered cyclic product gives
    \eref{eq:app-oracle-pair-ring}.}
    \label{fig:app-brickwork}
\end{figure}

Write $T^{(1)}_r$ and $T^{(2)}_r$ for the mixed transfer maps in the one- and two-qubit layer $r$, respectively. The full map is
\begin{equation}
    T_\Pi=T^{(1)}_D T^{(2)}_{D-1} T^{(1)}_{D-1}\cdots T^{(2)}_0 T^{(1)}_0.
    \label{eq:transfer-layers}
\end{equation}
Absorb each one-qubit map into an adjacent unshifted two-qubit pair map $T^{(2)}$ via its adjacent one-qubit pair maps $T^{(1)}_{\mathrm{in}}$ and $T^{(1)}_{\mathrm{out}}$:
\begin{equation}
    T^{(2)}\leftarrow T^{(1)}_{\mathrm{out}}\,T^{(2)}\,T^{(1)}_{\mathrm{in}}.
    \label{eq:app-oracle-absorb}
\end{equation}
For odd $D$, the unshifted layers $T^{(2)}_0,T^{(2)}_2,\ldots,T^{(2)}_{D-1}$ absorb all $T^{(1)}_0,\ldots,T^{(1)}_D$. For even $D$, first absorb $T^{(1)}_D$ into the diagonal readout boundary $\ket{W_n}=\ket W^{\otimes n}$ because $T^{(2)}_{D-1}$ is shifted. In either case, absorb the readout boundary into the final two-qubit layer $T^{(2)}_{D-1}$. A backward sweep (from readout toward the state) within each column contracts $\cO(D)$ constant-size tensors through intermediates with at most $2(D-1)+\cO(1)$ open four-valued legs. It leaves one shared tensor $\sfA_i$ per input pair, with two Pauli input legs and two spatial bonds of dimension $\chi_{\rmP}=4^{D-1}$ (\fref{fig:app-brickwork}).

For target $P$, its pair label $P^{(i)}=\left(P^{[2i+1]},P^{[2i+2]}\right)$ selects a matrix slice of $\sfA_i$. We denote this matrix by $M_i(P)$; its size is $\chi_{\rmP}\times\chi_{\rmP}$. Closing the periodic bonds gives
\begin{equation}
    \bbE_{U\sim\Pi}[h(U,P)]
    =\Tr\bigl[M_0(P)\cdots M_{n_b-1}(P)\bigr].
    \label{eq:app-oracle-pair-ring}
\end{equation}
The tensors $\sfA_i$ are built once per gate law and shared by all targets.

\begin{figure}[htbp]
    \centering
    \includegraphics{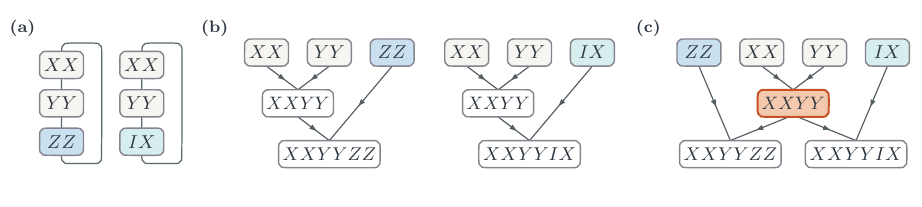}
    \caption{Ordered-product reuse.
    (a)~Cyclic traces for the Pauli strings $XXYYZZ$ and $XXYYIX$.
    (b)~Separate contraction trees compute the prefix product for $XXYY$
    twice.  (c)~The shared DAG computes the product once for both traces.}
    \label{fig:app-dag-reuse}
\end{figure}

To reuse repeated target substrings while preserving their order, fix one ordered interval tree for all $P\in\cM$. For $0\le u<v\le n_b$, define the distinct interval words
\begin{equation}
    \cS_{u:v}=\left\{\left(P^{(u)},\ldots,P^{(v-1)}\right):P\in\cM\right\}.
    \label{eq:app-dag-words}
\end{equation}
The shared DAG in \fref{fig:app-dag-reuse} stores one product $M_{u:v}(s)$ for each interval and each $s\in\cS_{u:v}$. If the tree splits $[u,v)$ at $u<m<v$, writing $s=(s_{u:m},s_{m:v})$ for its left and right subwords and $s_i\in\{I,X,Y,Z\}^2$ for a single-pair label gives
\begin{equation}
    M_{u:v}(s)=M_{u:m}(s_{u:m})M_{m:v}(s_{m:v}),
    \qquad M_{i:i+1}(s_i)=\sfA_i(s_i).
    \label{eq:app-dag-recurrence}
\end{equation}
At the root interval $[0,n_b)$, each target $P\in\cM$ reads out its full product $M_{0:n_b}\left(P^{(0)},\ldots,P^{(n_b-1)}\right)$ and takes the trace in \eref{eq:app-oracle-pair-ring}.

The DAG topology depends only on $\cM$ and is reused across optimization steps, restarts, and projection commitments. A bottom-up pass updates it when the gate law changes. Each interval caches repeated products only when reuse amortizes memory-gather overhead; otherwise it recomputes them. In reverse mode, several parents may contribute to one shared child. A fixed schedule writes these contributions into disjoint slots and reduces each child row once, avoiding write conflicts while reproducing term-by-term reverse accumulation.

For $D=0$, no matrix ring is needed. If $T_k$ is the mixed one-qubit map at site $k$, then
\begin{equation}
    \bbE_{U\sim\Pi}[h(U,P)]
    =\prod_{k=1}^n\braket{W|T_k|P^{[k]}}.
    \label{eq:app-d0}
\end{equation}
For each target, prefix and suffix products of the $n$ local factors give all local derivatives in $\cO(n)$ time, even when some factors vanish. Thus all target probabilities and the full reward gradient cost $\cO(|\cM|n)$.

Removing $T_a$ leaves the environment $\widetilde E_a=\partial\cR_\omega/\partial T_a$; by linearity in $T_a(\pi_a)$, each $g\in\cG_a$ is scored by
\begin{equation}
    \cR_\omega(a,g)=\langle\widetilde E_a,T_g\rangle_{\rmF}
    =\sum_{P,Q\in\cP_m}(\widetilde E_a)_{QP}(T_g)_{QP},
    \label{eq:app-environment}
\end{equation}
where $\langle\cdot,\cdot\rangle_{\rmF}$ is the Frobenius inner product and $P,Q\in\cP_m$ label the input and output Paulis of slot $a$, respectively, with $m=1$ or $2$ the number of qubits in the slot.

\begin{theorem}[Exact hit evaluation and gradient complexity]
\label{thm:app-oracle-contraction}
Consider a periodic chain of even length $n\ge2$ with $D\ge1$ two-qubit layers, fixed bounded gate alphabets, a nonempty set of targets $\cM$ with fixed priorities, and a prepared contraction topology. All hit probabilities, the expected reward $\cR_\omega(\Pi)$, and its full logit gradient can be computed in
\begin{equation}
    \cO\left(|\cM|nD\,4^{2D}\right).
    \label{eq:app-tn-cost}
\end{equation}
Here, the cost counts arithmetic operations, with softmax exponentials counted separately or at unit cost.
\end{theorem}

The cost is polynomial in $n$ when $|\cM|=\poly(n)$ and $D=\cO(\log n)$. Recomputing the rewards after each commitment gives the upper bound $\cO\left(|\cM|n^2D^2\,4^{2D}\right)$ for a complete conditional projection over $\cO(nD)$ gate slots.

\begin{figure}[htbp]
    \centering
    \includegraphics{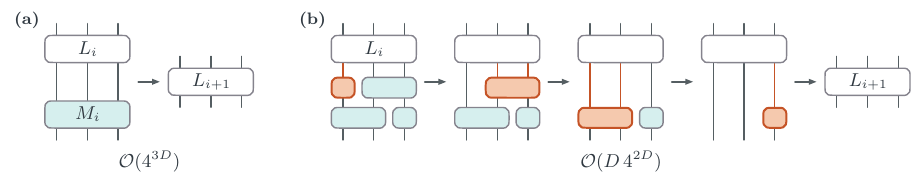}
    \caption{Column boundary update $L_i\mapsto L_{i+1}=L_i M_i$ illustrated for
    depth $D=4$ ($D-1=3$ four-valued legs per bond, with $M_i\equiv M_i(P)$).
    Cyan blocks mark $M_i$ and uncontracted column gates, while orange fill, a
    heavier border, and matching bonds mark the active contraction at each step.
    (a)~Dense multiplication contracts $M_i$ into the prefix tensor $L_i$ in one
    step at cost $\cO(4^{3D})$.  (b)~Contracting the internal gates directly---all
    even-layer gates (top row) before the odd-layer gates (bottom row)---preserves
    $2(D-1)$ open legs on every intermediate boundary and reduces the per-column
    cost to $\cO(D\,4^{2D})$.}
    \label{fig:app-depth-sweep}
\end{figure}

\begin{proof}
For $n=2$, the two matchings coincide. For each target, a sequence of $\cO(D)$ transfer matrices of fixed dimension $16$ suffices to evaluate its hit probability and all derivatives by forward and reverse contraction. The stated bound follows in this case. For $n\ge4$, first consider the dense implementation used for the numerical results. Building the pair tensors costs $\cO\left(nD\,4^{2D}\right)$ by the above column sweep. Evaluating every ring by dense matrix products costs $\cO\left(|\cM|n\,4^{3(D-1)}\right)$, and sharing products in the DAG cannot increase this bound. The resulting cost is $\cO\left(|\cM|n\,4^{3D}\right)$.

For the improved bound, when $D=1$ no spatial bonds occur and each column reduces to a scalar, giving cost $\cO(|\cM|n)$. For $D\ge 2$, fix a target $P$, apply the one-qubit absorptions of \eref{eq:app-oracle-absorb} together with readout absorption, and retain the $D$ effective two-qubit tensors of each column instead of forming $M_i(P)$. Consecutive layers $r$ and $r+1$ in column $i$ share one site, creating $D-1$ internal four-valued legs within the column. The even-layer tensors are mutually disjoint and attach only to the $D-1$ left spatial bond legs and these $D-1$ internal legs; each carries $k\in\{1,2\}$ left-bond legs and the same number $k$ of internal legs. Likewise, the odd-layer tensors are mutually disjoint, and each connects $k\in\{1,2\}$ internal legs to $k$ right spatial bond legs.

Cut the spatial ring at one bond and keep its $D-1$ cut indices open until the final trace. Initialize the prefix boundary tensor $L_0$ as the $\chi_{\rmP}\times\chi_{\rmP}$ identity on this cut, with $D-1$ cut indices and $D-1$ moving-boundary indices, and sweep across columns $i=0,\ldots,n_b-1$ to update $L_i\mapsto L_{i+1}=L_i M_i(P)$ (\fref{fig:app-depth-sweep}, suppressing the $P$ dependence of $L_i$). Within column $i$, first contract all even-layer tensors into the current boundary tensor, then contract all odd-layer tensors. Each even-layer contraction replaces $k\in\{1,2\}$ left-bond indices by $k$ internal legs, and each odd-layer contraction replaces $k\in\{1,2\}$ internal legs by $k$ right-bond indices. Every intermediate boundary tensor therefore retains exactly $2(D-1)$ four-valued indices, and each gate contraction touches $2(D-1)+k\le 2D$ four-valued indices, costing $\cO\left(4^{2D}\right)$ arithmetic operations. Updating one column over its $D$ gates thus costs $\cO\left(D\,4^{2D}\right)$, and summing over $n_b=n/2$ columns and all targets gives $\cO\left(|\cM|nD\,4^{2D}\right)$. Closing the cut recovers the trace in \eref{eq:app-oracle-pair-ring}.

Reverse-mode differentiation evaluates the derivative of each earlier tensor by propagating derivatives backward through the contraction sequence. For a contraction of two tensors, the derivatives with respect to either tensor are obtained by contracting the derivative of the output with the other tensor, over the complementary indices. Each contraction has the same leading arithmetic cost as the forward operation. Thus, retaining intermediate tensors and reversing the contraction sequence yields the same leading cost as its forward pass, including the one-qubit absorptions. Accumulating the target contributions gives the environment $\widetilde E_a$ of each original gate tensor. Scoring all candidates by \eref{eq:app-environment} and applying the exact softmax derivative \eref{eq:logit-gradient} cost $\cO\left(\sum_a|\cG_a|\right)=\cO(nD)$, since the alphabets are bounded. This proves \eref{eq:app-tn-cost}.
\end{proof}

\emph{Why identity versus nonidentity is insufficient.}
One might ask whether the four-state Pauli-transfer network above can be compressed to the two-state occupancy contraction---recording only whether each site carries $I$ or a nonidentity Pauli---used for randomized shallow shadows~\cite{HuChoiYou23,BertoniEtAl24,IppolitiEtAl23,VanKirk24DSS}. Such a reduction is exact under independent uniform one-qubit Clifford twirls at every layer boundary (before the first two-qubit layer when present, between successive two-qubit layers, and immediately before computational-basis readout): each occupied site is then uniform over $\{X,Y,Z\}$, giving a terminal factor of $1/3$ per occupied site. General biased laws break this symmetry already at $D=0$: assign probability $1/2$ to $I$ and $1/10$ to each other gate in $\cG^{(1)}$. The one-site hit probabilities are then $3/5$ for input $Z$ and $1/5$ for input $X$, although both inputs have the same nonidentity occupancy. Thus this identity/nonidentity collapse cannot supply general conditional rewards or gradients; the argument does not exclude other compressed representations.
\subsection{Circuit-search algorithm}\label{sec:sm-oracle-algorithm}

\begin{figure}[htbp]
    \centering
    \includegraphicsnogroup{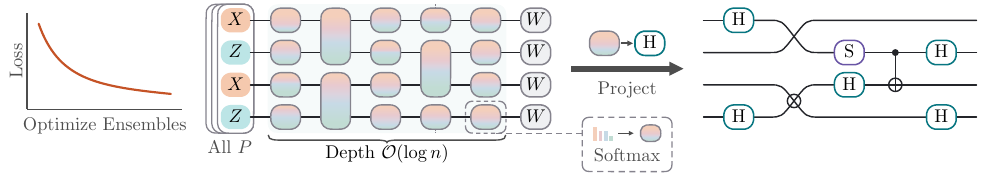}
    \caption{Gradient steps move the product law; conditional projection then
    replaces each soft gate by one Clifford gate
    (\pref{prop:app-oracle-projection}).  The curve is schematic, and the depth
    label marks the illustrated layout.}
    \label{fig:app-oracle-flow}
\end{figure}

Combining the smooth softmax relaxation, the lossless conditional projection of \pref{prop:app-oracle-projection}, and the retained baseline of \coref{cor:app-oracle-baseline} yields the complete variational circuit oracle in \Algref{alg:weighted-hit-oracle} (illustrated in \fref{fig:app-oracle-flow}). Starting from the uniform-law projection $U_0$, each restart perturbs the logits, trains the locally biased product ensemble~\cite{HadfieldEtAl20LBCS} via Adam ascent~\cite{KingmaB15} using the exact gradients in \eref{eq:logit-gradient}, projects the trained ensemble to a deterministic circuit by conditional-expectation derandomization~\cite{HuangKP21,VanKirk24DSS}, and applies cyclic single-gate sweeps to seek further local improvements. The visiting order $\varrho$ is an input to the algorithm. In the reference order, all two-qubit slots precede the one-qubit slots, and each type is visited from deepest to shallowest layer and by increasing site index; the numerical ablation instead visits the one-qubit layers from shallowest to deepest (\sref{app:numerics}). Ties are broken in favor of the earliest gate in the listed alphabet. Under identical order, tie-breaking, and starting law, the retained uniform baseline $U_0$ coincides with direct \textsf{Greedy} projection. Every gradient and conditional-reward evaluation invokes the exact tensor-network contraction developed in \sref{sec:app-tensor}.

\begin{algorithm}[tbp]
    \caption{Reward-maximizing circuit oracle}
    \label{alg:weighted-hit-oracle}
    \KwIn{Fixed priorities $\omega\ge0$, seed $\xi$, restarts $n_{\rmr}\ge1$,
    perturbation variance $\sigma_0^2\ge0$, Adam steps $T\ge0$, sweep cap
    $n_{\mathrm{sw}}\ge0$, visiting order $\varrho$, and $\beta>0$.}
    \KwOut{One retained circuit of largest exact reward $R_\omega$.}
    Project $\Pi_0$ in order $\varrho$ to obtain $U_0$; evaluate $R_\omega(U_0)$
    and retain $U_0$\;
    \For{$r=1,\ldots,n_{\rmr}$}{
        Draw $\zeta_r\sim\cN\left(0,\sigma_0^2I\right)$ using random seed $\xi$ and set
        $\theta\leftarrow\zeta_r$ (with fresh Adam state)\;
        \For{$t=1,\ldots,T$}{
            Evaluate $\cR_\omega(\Pi_\theta)$ via \eref{eq:expected-reward}
            and \eref{eq:app-tn-probability}, and its gradient via
            \eref{eq:logit-gradient}; take one Adam ascent step\;
        }
        Project $\Pi_\theta$ in order $\varrho$ to obtain $U_T^{(r)}$\;
        Refine $U_T^{(r)}$ by up to $n_{\mathrm{sw}}$ cyclic single-gate sweeps along
        $\varrho$, accepting only strict increases in $R_\omega$\;
        Evaluate $R_\omega(U_T^{(r)})$ and retain $U_T^{(r)}$ if it improves the
        best retained reward\;
    }
    \Return the retained circuit\;
\end{algorithm}

\subsection{Examples of improved joint search}\label{sec:sm-joint-examples}

\subsubsection{Improving a greedy choice with one gradient step}
To illustrate concretely how a single gradient step can shift conditional projection to a strictly better vertex, consider a two-slot toy reward table over the alphabet $\{A,B,C\}$ with $R_\omega(AA)=R_\omega(AB)=1$, $R_\omega(BB)=r_0=199/100$, and all other entries zero, so that
\begin{equation}
    \cR_\omega(\Pi)=\pi_{1,A}(\pi_{2,A}+\pi_{2,B})+r_0\pi_{1,B}\pi_{2,B}.
    \label{eq:app-twoslot-reward}
\end{equation}
Under the uniform law $\Pi_0$ ($\theta=0$, $\pi_{a,g}=1/3$), projecting in order $(1,2)$ with tie-breaking order $(A,B,C)$ picks $A$ on slot $1$ because $\cR_\omega(1,A)=2/3>r_0/3=\cR_\omega(1,B)$, and then picks $A$ on slot $2$, returning reward $1$. At $\theta=0$ and $\beta=1$, however, the slot-$2$ conditional rewards satisfy $\cR_\omega(2,B)-\cR_\omega(2,A)=r_0/3$, so the common mean in \eref{eq:logit-gradient} cancels and yields the gradient gap
\begin{equation}
    \frac{\partial\cR_\omega}{\partial\theta_{2,B}}-\frac{\partial\cR_\omega}{\partial\theta_{2,A}}=\frac{r_0}{9}.
    \label{eq:toy-gradient-gap}
\end{equation}
After a single gradient-ascent step of size $1/20$ (shifting $\theta_{2,B}-\theta_{2,A}$ by $r_0/180$), the updated slot-$2$ odds satisfy
\begin{equation}
    \frac{\pi_{2,B}}{\pi_{2,A}}
    =\exp\left(\frac{r_0}{180}\right)>1+\frac{r_0}{180}>\frac{100}{99}=\frac{1}{r_0-1},
    \label{eq:app-twoslot-odds}
\end{equation}
which implies
\begin{equation}
    \cR_\omega(1,B)=r_0\pi_{2,B}>\pi_{2,A}+\pi_{2,B}=\cR_\omega(1,A).
    \label{eq:toy-choice}
\end{equation}
Sequential projection in the same order therefore picks $B$ on both slots, recovering the optimal reward $r_0$.
\subsubsection{Depth separation on four qubits}
\label{sec:oracle-depth-separation}

Consider the four targets $(XZXZ,ZZZZ,YYXI,IIYY)$ with respective gains $(1,1,0.85,0.85)$. The maximum gain at depth one with matching $E_0$ is $1.85$: $XZXZ$ and $ZZZZ$ anticommute on each pair, and $YYXI$ anticommutes globally with both $ZZZZ$ and $IIYY$. The value $1.85$ is attained by measuring $Z$ on the first pair and the commuting pair $ZZ,YY$ on the second. At depth two all three strings $XZXZ,ZZZZ,IIYY$ can be hit together, attaining the global maximum $2.85$. To construct the circuit on four consecutive qubits, rotate the axes on qubits $2,3,4$ respectively so that $Z\mapsto X$ on qubit $2$, $(X,Y,Z)\mapsto(X,Z,Y)$ on qubit $3$, and $(X,Y,Z)\mapsto(Y,Z,X)$ on qubit $4$. Applying $\CX$ gates $2\to1$ and $3\to4$ transforms the commuting triple into $(IXXI,YYYI,IIIZ)$, up to signs. Map $Y\mapsto Z$ on qubits $2,3$ while preserving $X$, and apply a $\CX$ gate $2\to3$. The three images are now $IXII,YIZI,IIIZ$, up to signs; one-qubit rotations diagonalize them. Both layers use only the fixed brickwall slots.

For the greedy example in the main text, start uniformly over the six one-qubit and four two-qubit gates. Visit the two-qubit slots deepest first and the one-qubit layers deepest first, in site order within each layer, breaking ties by the order of the listed alphabet. To evaluate each candidate, propagate the vector of each target through the fixed gates and uniform averages of the unfixed gates, as in \eref{eq:app-tn-probability}. Evaluating these conditional rewards shows that the second matching receives identity gates and the first receives $\CX$ gates. The subsequent visits select $\rmH$ gates on qubits $1$ and $3$ between the matchings and identity at the other one-qubit slots. This circuit hits $ZZZZ$ and $IIYY$ but misses $XZXZ$. The single-query numerical ablation in \sref{app:numerics} uses a different order for the one-qubit layers.

\section{Computational complexity of circuit search and shot allocation}\label{app:complexity}

Building on the unified problem formulation of \sref{sec:app-complex-setup}, we prove that inner reward-maximizing circuit search (\sref{sec:app-complex-search}) and outer integer shot allocation (\sref{sec:app-complex-allocation}) are separately NP-hard for every Clifford family between product bases and the full Clifford group. Both reductions rely only on the pairwise commutation of Pauli strings measured by a single Clifford circuit and attain their optima with depth-zero circuits, so hardness holds uniformly across all intermediate entangling families. Prior work addresses the NP-hardness of minimum commuting partitions and multiset groupings~\cite{GokhaleEtAl19Commuting,JenaGM19Partition,VerteletskyiYI20QWC,YenVI20FC,VeltheimK25Multiset} and of optimizing product-basis Pauli settings under a confidence upper bound~\cite{GreschK25}. By contrast, we establish uniform NP-hardness for reward-maximizing circuit search across these Clifford families and prove that integer shot allocation remains NP-hard even on a given polynomial-size library where exact circuit search is solvable in polynomial time. Separating circuit search from integer shot allocation isolates both bottlenecks of joint optimization and motivates the continuous relaxation of \sref{app:schedule} together with the variational heuristic oracle of \sref{app:oracle}.

\subsection{Circuit families and optimization problems}
\label{sec:app-complex-setup}

Fix a nonempty $n$-qubit Pauli target set $\cM\subseteq\{I,X,Y,Z\}^{\otimes n}\setminus\{I^{\otimes n}\}$ with nonzero real Hamiltonian coefficients $c_P$ and coefficient magnitudes $w_P=|c_P|>0$. Let $\Cliff_1$ and $\Cliff_n$ denote the single- and $n$-qubit Clifford groups modulo global phase. We consider any sequence of circuit families $\cC(n)$ satisfying
\begin{equation}
    \Cliff_1^{\otimes n}\subseteq\cC(n)\subseteq\Cliff_n.
    \label{eq:complex-family}
\end{equation}
Since placing $\I2$ in every two-qubit slot recovers $\Cliff_1^{\otimes n}$, every depth-$D$ brickwall family $\cC_D(n)$ with arbitrary one-qubit Clifford layers (\sref{app:oracle}) satisfies \eref{eq:complex-family}, even when $D$ grows with $n$. In fact, both constructions below use only depth-zero circuits in $\{I,\rmH\}^{\otimes n}$, where $\rmH$ denotes the one-qubit Hadamard gate, so our hardness results extend to any Clifford family containing $\{I,\rmH\}^{\otimes n}$.

As in \sref{app:oracle}, a circuit $U\in\Cliff_n$ \emph{hits} a target $P\in\cM$ when $UPU^\dagger$ is diagonal in the computational basis, and we record this event by the hit indicator $h(U,P)\in\{0,1\}$. Targets hit by a single circuit $U$ pairwise commute because $U$ conjugates them to diagonal operators.

We analyze two exact optimization problems over $\cC(n)$. In \emph{reward-maximizing circuit search}, given $(n,\cM)$ and nonnegative priorities $\omega=(\omega_P)_{P\in\cM}$, we seek a circuit $U\in\cC(n)$ maximizing the hit reward
\begin{equation}
    R_\omega(U)=\sum_{P\in\cM}\omega_P h(U,P).
    \label{eq:complex-reward}
\end{equation}
In the outer loop of \sref{app:schedule}, $\omega_P$ equals the current marginal gain $\ell_P$, whereas in \thref{thm:complex-search} we treat $\omega$ as an arbitrary nonnegative input.

For a fixed exponent $\alpha>0$, \emph{integer shot allocation} takes as input $(n,\cM,(w_P)_{P\in\cM})$ and an integer budget $b_0\in\bbZ_{\ge 1}$. A \emph{$b_0$-shot schedule} consists of a finite library $\cB=\{U_1,\ldots,U_J\}\subseteq\cC(n)$ and integer shot counts $\bm m=(m_1,\ldots,m_J)\in\bbZ_{\ge 0}^J$ satisfying
\begin{equation}
    \sum_{j=1}^J m_j=b_0,
    \qquad
    k_P=\sum_{j=1}^J m_j h(U_j,P)
    \label{eq:complex-counts}
\end{equation}
for every $P\in\cM$, yielding the hit-count vector $\bm k=(k_P)_{P\in\cM}$. The schedule is \emph{covering} when $k_P\ge 1$ for all $P\in\cM$. We seek a covering $b_0$-shot schedule minimizing the inverse-power count loss
\begin{equation}
    L_\alpha(\bm k)=\sum_{P\in\cM}w_P k_P^{-\alpha},
    \label{eq:complex-loss}
\end{equation}
either over the full family $\cC(n)$ or restricted to a polynomial-size library $\cB\subseteq\cC(n)$ supplied with the input.

\subsection{Hardness of reward-maximizing circuit search}
\label{sec:app-complex-search}

To prove hardness uniformly across all families in \eref{eq:complex-family}, we must prevent entangling circuits from outscoring depth-zero circuits without restricting $\cC(n)$. We achieve this by reducing from $\MaxCut$ on a nonempty finite simple graph $G=(V,E)$~\cite{GareyJ79}, where $\MaxCut(G)$ denotes the maximum number of edges crossing a bipartition of $V$. Heavy one-qubit anchor targets then lock every maximizer onto either $X$ or $Z$ on each qubit. We assign one qubit to each vertex, setting $n=|V|$, and construct a Pauli target set of size $2|V|+2|E|$. For each vertex $v\in V$, we introduce two one-qubit anchor targets $X_v$ and $Z_v$, each with integer priority $w_{\mathrm{anc}}=2|E|+1$. For each edge $\{u,v\}\in E$, we introduce two unit-priority targets $X_u Z_v$ and $Z_u X_v$ acting on qubits $u$ and $v$ and as $I$ elsewhere. All $2|V|+2|E|$ targets are distinct and nonidentity, each acts on at most two qubits, and every priority is a positive integer bounded by $2|E|+1\le n(n-1)+1$.

For any vertex labeling $\lambda\colon V\to\{X,Z\}$, let $U_\lambda\in\{I,\rmH\}^{\otimes n}\subseteq\cC(n)$ apply $\rmH$ on qubit $v$ when $\lambda(v)=X$ and $I$ when $\lambda(v)=Z$ for each $v\in V$. Under conjugation, $U_\lambda$ maps $X_v$ to $Z_v$ when $\lambda(v)=X$ and fixes $Z_v$ when $\lambda(v)=Z$, while mapping the opposite anchor to $X_v$. On each edge $\{u,v\}\in E$, it maps $X_u Z_v$ to $Z_u Z_v$ when $(\lambda(u),\lambda(v))=(X,Z)$ and $Z_u X_v$ to $Z_u Z_v$ when $(\lambda(u),\lambda(v))=(Z,X)$, leaving every remaining edge target with at least one $X$ factor and thus unhit. Hence $R_\omega(U_\lambda)$ equals $|V|w_{\mathrm{anc}}$ plus the number of edges cut by $\lambda$.

\begin{theorem}[Reward-maximizing circuit search]
\label{thm:complex-search}
For every Clifford family $\cC(n)$ satisfying \eref{eq:complex-family}, exact reward-maximizing circuit search for \eref{eq:complex-reward} is NP-hard, even when every target acts on at most two qubits and every priority is a positive integer bounded by a polynomial in $n$.
\end{theorem}

\begin{proof}
Consider the Pauli instance constructed above from $G=(V,E)$. At each vertex $v\in V$, the anchors $X_v$ and $Z_v$ anticommute, so any circuit $U\in\cC(n)$ hits at most one of them. If $U$ misses both anchors at some vertex, it hits at most $|V|-1$ anchors in total, and even hitting all $2|E|$ edge targets gives $R_\omega(U)\le (|V|-1)w_{\mathrm{anc}}+2|E|=|V|w_{\mathrm{anc}}-1$. Since $R_\omega(U_\lambda)\ge |V|w_{\mathrm{anc}}$ for any labeling $\lambda$, every maximizer $U\in\cC(n)$ hits exactly one anchor at each vertex, inducing a labeling $\lambda\colon V\to\{X,Z\}$ with $\lambda(v)=X$ when $U$ hits $X_v$ and $\lambda(v)=Z$ when $U$ hits $Z_v$.

Every edge target hit by a maximizer $U\in\cC(n)$ must commute with all $|V|$ selected anchors. Since $X_u Z_v$ anticommutes with $Z_u$ and $X_v$, it commutes with the selected anchors if and only if $(\lambda(u),\lambda(v))=(X,Z)$. Similarly, $Z_u X_v$ commutes with them if and only if $(\lambda(u),\lambda(v))=(Z,X)$. Each edge $\{u,v\}\in E$ therefore contributes at most one hit edge target when $\lambda(u)\ne\lambda(v)$ and none when $\lambda(u)=\lambda(v)$, so $R_\omega(U)\le |V|w_{\mathrm{anc}}+\MaxCut(G)$ for every maximizer $U\in\cC(n)$. Maximizing $R_\omega(U_\lambda)$ over $\lambda$ attains this upper bound, yielding
\begin{equation}
    \max_{U\in\cC(n)}R_\omega(U)=|V|w_{\mathrm{anc}}+\MaxCut(G).
    \label{eq:complex-maxcut}
\end{equation}
Given any maximizer $U\in\cC(n)$ attaining \eref{eq:complex-maxcut}, evaluating $h(U,X_v)$ at each vertex $v\in V$ recovers $\lambda$ in polynomial time. Since $U$ hits $|V|$ anchors and at most one unit-priority edge target per cut edge, attaining \eref{eq:complex-maxcut} forces $\lambda$ to cut $\MaxCut(G)$ edges, yielding a maximum cut of $G$.
\end{proof}

\subsection{Hardness of integer shot allocation}
\label{sec:app-complex-allocation}

Integer shot allocation remains NP-hard even when both an exact polynomial-time circuit oracle and a covering $b_0$-shot schedule are supplied in advance. The hardness therefore stems solely from integrality rather than from circuit search or coverage. To isolate this barrier, we reduce from partitioning a simple graph $G=(V,E)$ on $|V|=3p$ vertices ($p\in\bbZ_{\ge 1}$) containing no four-vertex clique ($K_4$-free) into $p$ vertex-disjoint triangles, an NP-complete problem since the classical reduction from Exact Cover by 3-Sets yields $K_4$-free graphs~\cite[Sec.~4]{RosgenS07}. The reduction below constructs Pauli targets whose compatible subsets encode the cliques of an augmented graph. Auxiliary targets consume a fixed part of the shot budget, so attaining the minimum possible count loss requires the remaining shots to form a triangle partition.

\emph{Triangular Pauli encoding.} We label the vertices of $G$ as $V=\{1,\ldots,3p\}$ and form an augmented graph $\widetilde G=(V(\widetilde G),E(\widetilde G))$ on $n=6p$ vertices by attaching one pendant auxiliary vertex $a_i$ to each $i\in V$, setting
\begin{equation}
    V(\widetilde G)=V\cup\{a_1,\ldots,a_{3p}\},
    \qquad
    E(\widetilde G)=E\cup\bigl\{\{i,a_i\}:1\le i\le 3p\bigr\}.
    \label{eq:complex-graph}
\end{equation}
Each auxiliary vertex $a_i$ is adjacent only to $i$ in $\widetilde G$. Any clique of $\widetilde G$ containing an auxiliary vertex $a_i$ is therefore contained in $\{i,a_i\}$ and has size at most $2$, whereas any clique without auxiliary vertices lies in the $K_4$-free graph $G$ and has size at most $3$. Testing all subsets of $V(\widetilde G)$ of size at most $3$ for pairwise adjacency thus enumerates all $\cO(p^3)$ cliques of $\widetilde G$ in polynomial time.

We assign one qubit to each vertex of $\widetilde G$ and fix an arbitrary total order $<$ on $V(\widetilde G)$, such as $1<\cdots<3p<a_1<\cdots<a_{3p}$. For each $u\in V(\widetilde G)$, we define the $n$-qubit Pauli target
\begin{equation}
    T_u=X_u\prod_{\substack{v<u\\\{u,v\}\notin E(\widetilde G)}}Z_v,
    \label{eq:complex-pauli}
\end{equation}
acting as $X$ on qubit $u$, as $Z$ on every earlier non-neighbor $v<u$, and as $I$ elsewhere. Since $T_u$ acts as $X$ on qubit $u$ and as $I$ on every qubit $w>u$, the $6p$ targets are nonidentity and pairwise distinct. We write $P_i=T_i$ for the vertex targets and $A_i=T_{a_i}$ for the auxiliary targets ($1\le i\le 3p$), forming $\cM_G=\{P_1,\ldots,P_{3p},A_1,\ldots,A_{3p}\}$. We assign unit coefficient magnitudes $w_P=1$ to every $P\in\cM_G$ and set the shot budget to $b_0=4p$. For each subset $S\subseteq V(\widetilde G)$, let $U_S\in\{I,\rmH\}^{\otimes n}$ apply $\rmH$ on the qubits in $S$ and $I$ elsewhere, and set the $\cO(p^3)$-circuit library $\cB_G=\{U_S:S\text{ is a clique of }\widetilde G\}\subseteq\{I,\rmH\}^{\otimes n}$.

\begin{lemma}[Complete depth-zero clique library]
\label{lem:complex-library}
For the $6p$-qubit instance $(\cM_G,b_0)$ defined by Eqs.~\eqref{eq:complex-graph} and~\eqref{eq:complex-pauli} and any Clifford family $\cC(n)$ satisfying \eref{eq:complex-family}, two distinct targets $T_u,T_v\in\cM_G$ commute if and only if $\{u,v\}\in E(\widetilde G)$. For any subset $S\subseteq V(\widetilde G)$, the target subset $\{T_u:u\in S\}$ is the hit set of some circuit $U\in\cC(n)$ if and only if $S$ is a clique of $\widetilde G$, in which case $U_S\in\cB_G$ hits it exactly. Consequently, $\cB_G$ realizes every hit set achievable in $\cC(n)$ and supports exact polynomial-time reward-maximizing queries over $\cC(n)$.
\end{lemma}

\begin{proof}
Take any two distinct vertices $v,u\in V(\widetilde G)$ with $v<u$. On qubits $w>v$, the target $T_v$ acts as $I$, and on qubits $w<v$, both $T_v$ and $T_u$ act only as $I$ or $Z$, so the two targets commute on every qubit other than $v$. On qubit $v$, the target $T_v$ acts as $X_v$, whereas $T_u$ acts as $Z_v$ if $\{u,v\}\notin E(\widetilde G)$ and as $I_v$ if $\{u,v\}\in E(\widetilde G)$. They therefore commute if and only if $\{u,v\}\in E(\widetilde G)$.

Since targets hit by a single circuit in $\cC(n)$ pairwise commute, every achievable hit set corresponds to a clique $S$ of $\widetilde G$. Conversely, let $S\subseteq V(\widetilde G)$ be a clique. For every $u\in S$, no non-neighbor $v$ of $u$ lies in $S$, so conjugation by $U_S\in\cB_G\subseteq\cC(n)$ maps $X_u$ to $Z_u$ and leaves every $Z_v$ factor of $T_u$ unchanged, thereby hitting $T_u$. For every $w\notin S$, the circuit $U_S$ acts as $I$ on qubit $w$ and fixes $X_w$, so $U_S$ misses $T_w$. Thus $U_S$ hits exactly $\{T_u:u\in S\}$, and $\cB_G$ realizes every hit set achievable in $\cC(n)$. Maximizing \eref{eq:complex-reward} over $\cC(n)$ therefore reduces to scanning the $\cO(p^3)$ circuits in $\cB_G$, which takes polynomial time.
\end{proof}

By \lref{lem:complex-library}, each pair circuit $B_i=U_{\{i,a_i\}}\in\cB_G$ ($1\le i\le 3p$) hits $\{P_i,A_i\}$. Executing each $B_i$ once and repeating $B_1$ another $p$ times uses $b_0=4p$ shots and supplies an explicit covering schedule without invoking any triangle of $G$.

Now consider any covering $b_0$-shot schedule on $\cM_G$ using circuits from $\cC(n)$. Since no edge of $\widetilde G$ joins distinct auxiliary vertices, \lref{lem:complex-library} implies that the $3p$ auxiliary targets $A_1,\ldots,A_{3p}$ pairwise anticommute. Each shot therefore hits at most one of them, so the auxiliary hit count $k_{\mathrm{aux}}=\sum_i k_{A_i}\le b_0$ equals the number of shots hitting an auxiliary target. Coverage requires $k_{A_i}\ge 1$ for all $i$, allowing us to write $k_{\mathrm{aux}}=3p+\delta_{\mathrm{aux}}$ with integer excess $\delta_{\mathrm{aux}}\ge 0$. Again by \lref{lem:complex-library}, any shot hitting an auxiliary target $A_i$ has its hit set contained in $\{P_i,A_i\}$ and contributes at most $2$ hits, whereas each of the remaining $b_0-k_{\mathrm{aux}}$ shots hits a clique of $G$ of size at most $3$. Summing over all $b_0=4p$ shots bounds the total hit count $k_{\mathrm{tot}}=\sum_i(k_{P_i}+k_{A_i})$ by
\begin{equation}
    k_{\mathrm{tot}}
    \le 2k_{\mathrm{aux}}+3(b_0-k_{\mathrm{aux}})
    =3b_0-k_{\mathrm{aux}}
    =9p-\delta_{\mathrm{aux}}.
    \label{eq:complex-count}
\end{equation}

To translate this hit-count ceiling into a sharp lower bound on $L_\alpha(\bm k)$, fix an exponent $\alpha>0$ and set $c_\alpha=1-2^{-\alpha}>0$. Since $x\mapsto x^{-\alpha}$ is strictly convex on $(0,\infty)$, its graph lies strictly above the secant line through $(1,1)$ and $\left(2,2^{-\alpha}\right)$ for all $x>2$. Every integer $x\ge 1$ therefore satisfies
\begin{equation}
    x^{-\alpha}\ge 1-(x-1)c_\alpha,
    \label{eq:complex-secant}
\end{equation}
with equality if and only if $x\in\{1,2\}$.

\begin{lemma}[Sharp count-loss lower bound]
\label{lem:complex-bound}
Fix $\alpha>0$. For the instance $(\cM_G,b_0)$ defined by Eqs.~\eqref{eq:complex-graph} and~\eqref{eq:complex-pauli} and any Clifford family $\cC(n)$ satisfying \eref{eq:complex-family}, consider any covering $b_0$-shot schedule with hit-count vector $\bm k=(k_P)_{P\in\cM_G}$ given by \eref{eq:complex-counts}. Its count loss in \eref{eq:complex-loss} satisfies
\begin{equation}
    L_\alpha(\bm k)\ge 3p\left(1+2^{-\alpha}\right),
    \label{eq:complex-lower}
\end{equation}
with equality if and only if $k_{A_i}=1$ and $k_{P_i}=2$ for all $1\le i\le 3p$. Moreover, a covering $b_0$-shot schedule attaining equality over $\cC(n)$, or equivalently over $\cB_G$, exists if and only if $G$ admits a partition of $V$ into $p$ vertex-disjoint triangles.
\end{lemma}

\begin{proof}
Summing \eref{eq:complex-secant} over all $6p$ unit-coefficient targets in $\cM_G$ and applying \eref{eq:complex-count} with $\delta_{\mathrm{aux}}\ge 0$ gives
\begin{equation}
    L_\alpha(\bm k)=\sum_{P\in\cM_G}k_P^{-\alpha}\ge 6p-c_\alpha(k_{\mathrm{tot}}-6p)\ge 3p\left(1+2^{-\alpha}\right)+c_\alpha\delta_{\mathrm{aux}}\ge 3p\left(1+2^{-\alpha}\right),
    \label{eq:complex-loss-bound}
\end{equation}
establishing \eref{eq:complex-lower}. When $k_{A_i}=1$ and $k_{P_i}=2$ for all $1\le i\le 3p$, direct substitution gives $L_\alpha(\bm k)=3p\left(1+2^{-\alpha}\right)$. Conversely, if equality holds in \eref{eq:complex-lower}, then every step in \eref{eq:complex-loss-bound} is tight. Since $c_\alpha>0$, tightness of the three inequalities forces $\delta_{\mathrm{aux}}=0$, $k_{\mathrm{tot}}=9p$, and $k_P\in\{1,2\}$ for every $P\in\cM_G$ by \eref{eq:complex-secant}. From $\delta_{\mathrm{aux}}=0$ we obtain $k_{\mathrm{aux}}=\sum_i k_{A_i}=3p$, which combined with $k_{A_i}\ge 1$ yields $k_{A_i}=1$ for all $i$. The vertex counts then satisfy $k_{P_i}\le 2$ and $\sum_i k_{P_i}=k_{\mathrm{tot}}-k_{\mathrm{aux}}=6p$, forcing $k_{P_i}=2$ for all $i$.

Since $\cB_G\subseteq\cC(n)$ realizes every hit set achievable in $\cC(n)$ (\lref{lem:complex-library}), replacing each circuit in any schedule over $\cC(n)$ by its equal-hit-set representative in $\cB_G$ preserves $\bm k$, so equality is attainable over $\cC(n)$ if and only if it is attainable over $\cB_G$. If $V$ is partitioned into $p$ vertex-disjoint triangles $S_1,\ldots,S_p$, executing each pair circuit $B_i$ once and each triangle circuit $U_{S_j}\in\cB_G$ once uses $b_0=4p$ shots and achieves $k_{A_i}=1$ and $k_{P_i}=2$ for all $i$, attaining equality. Conversely, suppose a covering $b_0$-shot schedule attains equality, so that $k_{A_i}=1$ and $k_{P_i}=2$ for all $i$. Then $k_{\mathrm{aux}}=3p$, $\delta_{\mathrm{aux}}=0$, and $k_{\mathrm{tot}}=9p$, making \eref{eq:complex-count} an equality. Tightness of \eref{eq:complex-count} forces the shot hitting each $A_i$ to hit $\{P_i,A_i\}$ and each of the remaining $p$ shots to hit a triangle of $G$. Since each vertex $i\in V$ receives one hit from its auxiliary shot and has $k_{P_i}=2$, every vertex belongs to exactly one of these $p$ triangles, which partition $V$.
\end{proof}

\begin{theorem}[Integer shot allocation]
\label{thm:complex-allocation}
For every fixed $\alpha>0$ and every Clifford family $\cC(n)$ satisfying \eref{eq:complex-family}, exact integer shot allocation for \eref{eq:complex-loss} is NP-hard with unit coefficient magnitudes, even when the input supplies both a covering $b_0$-shot schedule and a polynomial-size library $\cB\subseteq\cC(n)$ realizing every hit set achievable in $\cC(n)$. In particular, integer shot allocation remains NP-hard on the supplied library even though reward-maximizing circuit search over $\cC(n)$ is solvable in polynomial time on these instances.
\end{theorem}

\begin{proof}
Given a $K_4$-free simple graph $G=(V,E)$ on $|V|=3p$ vertices, we construct in polynomial time the $6p$-qubit instance $(\cM_G,b_0)$ of Eqs.~\eqref{eq:complex-graph} and~\eqref{eq:complex-pauli} with unit coefficient magnitudes, together with the $\cO(p^3)$-circuit library $\cB_G$ and the explicit covering $b_0$-shot schedule built from the pair circuits $B_i$. By \lref{lem:complex-library}, $\cB_G$ realizes every hit set achievable in $\cC(n)$ and supports exact polynomial-time reward-maximizing queries over $\cC(n)$.

We invoke an exact optimizer for integer shot allocation over either $\cC(n)$ or $\cB_G$ on $(\cM_G,b_0)$, and let $\bm k$ be the hit-count vector of the returned optimal schedule. If $G$ admits a triangle partition, then \lref{lem:complex-bound} guarantees a covering $b_0$-shot schedule in $\cB_G\subseteq\cC(n)$ attaining the lower bound \eref{eq:complex-lower}, so the returned optimal schedule must also attain equality and satisfy $k_{A_i}=1$ and $k_{P_i}=2$ for all $1\le i\le 3p$. Conversely, if these hit-count equalities hold, then \lref{lem:complex-bound} implies that the schedule attains equality and hence $G$ admits a triangle partition. At most $b_0=4p$ distinct circuits appear in the returned schedule, and Clifford conjugation evaluates each $h(U,P)$ in polynomial time. We can therefore compute $\bm k$ and check these integer hit counts to decide triangle partition in polynomial time, proving that exact integer shot allocation is NP-hard.
\end{proof}

On a fixed library $\cB$, relaxing the integer shot counts $\bm m\in\bbZ_{\ge 0}^J$ to continuous nonnegative real variables makes $L_\alpha(\bm k)$ convex on the covering region, because each hit count $k_P$ is linear in $\bm m$ and $x\mapsto x^{-\alpha}$ is convex. This contrast shows that the fixed-library hardness of \thref{thm:complex-allocation} arises strictly from the integrality constraint, motivating the continuous relaxation and integer batch rounding developed in \sref{app:schedule}.
\section{Simulation methods and numerical benchmarks}\label{app:numerics}

\subsection{MPS sampling with cached suffixes and parity decoding}
\label{sec:app-sampling}

To evaluate measurement schedules on $8$- to $20$-qubit molecular reference states without storing $2^n$ amplitudes or outcome probabilities, we simulate exact computational-basis readout of periodic shallow Clifford circuits acting on an MPS and decode all hit Pauli parities in packed bit-word form.

For a selected circuit $U$ and normalized pure state $\ket{\psi}$, readout samples a bit string $x_t\in\{0,1\}^n$ from
\begin{equation}
    \bbP(x_t\mid U,\psi)=\bigl|\braket{x_t|U|\psi}\bigr|^2.
    \label{eq:app-readout-born}
\end{equation}
Let $\ket{\psi}$ be an open-boundary MPS of bond dimension $\chi$. On the even ring, group qubits into $n_b=n/2$ columns using the unshifted pairs $E_0$ as input groups and the physical output pairs of the last two-qubit matching as output groups (for $D=0$, use unshifted output pairs as well); outcomes are written back in physical-qubit order. Contracting $U$ into the MPS produces pair transfer maps $\Phi_i(x)$ for column $i\in\{0,\ldots,n_b-1\}$ and two-bit pair outcome $x\in\{00,01,10,11\}$, with circuit bond dimension $d_{\rmc}=2^{\max(D-1,0)}$. For a periodic circuit, the prefix vector $\ket{L_i}$ retains an auxiliary label for the periodic wrap bond between columns $n_b-1$ and $0$ (dimension $d_{\rmc}$), on which each $\Phi_i(x)$ acts trivially. At the start of every shot, $\ket{L_0}$ is initialized as the left MPS boundary tensored with the unnormalized identity state $\sum_\mu\ket{\mu}_{\mathrm{in}}\ket{\mu}_{\mathrm{cut}}$ ($\mu=1,\ldots,d_{\rmc}$), tying the incoming circuit bond to this retained cut label.

\begin{figure}[htbp]
    \centering
    \includegraphics[width=0.92\textwidth]{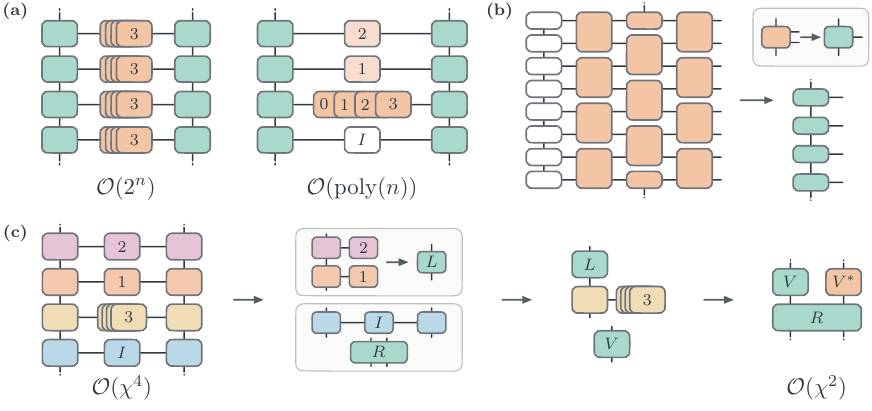}
    \caption{Cached-suffix MPS sampling.
    (a)~Joint enumeration considers all $2^n$ bit strings; sequential
    sampling branches only over the current qubit pair.
    (b)~Grouping two qubit legs into one four-valued leg.
    (c)~Reusing the cached suffix avoids repeated suffix contractions and gives a per-pair cost $\cO(\chi^2)$ at fixed circuit bond dimension, where $\chi$ is the MPS bond dimension. Here, $L$ is the prefix, $V$ is
    the candidate prefix update, $V^*$ is its conjugate, and $R$ is the
    suffix Gram matrix $\Omega_i$ (at the corresponding suffix boundary).}
    \label{fig:app-coherent}
\end{figure}

Let $\bra{\phi_{\mathrm{end}}}$ be the coherent terminal functional that closes the right MPS bond and identifies the outgoing circuit bond with the retained cut label. We calculate the suffix Gram matrices once per circuit by the backward recursion
\begin{equation}
    \Omega_{n_b}=\ket{\phi_{\mathrm{end}}}\!\bra{\phi_{\mathrm{end}}},\qquad
    \Omega_i=\sum_x\Phi_i(x)^\dagger\Omega_{i+1}\Phi_i(x).
    \label{eq:suffix-recursion}
\end{equation}
The sum over $x$ is over the four possible outcomes at column $i$. The recursion sums the squared amplitudes of all outcomes in the suffix without enumerating them. Given a prefix $\ket{L_i}$, the four branch probabilities are
\begin{equation}
    \ket{V_i(x)}=\Phi_i(x)\ket{L_i},\qquad
    p_i(x)=\braket{V_i(x)|\Omega_{i+1}|V_i(x)}.
    \label{eq:app-oracle-suffix-weight}
\end{equation}
By recursion, the weights $p_i(x)$ are proportional to the probabilities of the next pair outcome conditioned on the preceding outcomes, with $\sum_x p_i(x)=\braket{L_i|\Omega_i|L_i}$. Initially, this sum equals $1$ by normalization of $\ket\psi$. We draw $x_\star$ with probability $p_i(x_\star)$ and update the prefix according to
\begin{equation}
    \ket{L_{i+1}}=\frac{\ket{V_i(x_\star)}}{\sqrt{p_i(x_\star)}}.
    \label{eq:sampling-prefix-update}
\end{equation}
The sampled outcome has positive weight, so this normalization is well defined and ensures $\braket{L_{i+1}|\Omega_{i+1}|L_{i+1}}=1$. By induction, $p_i(x)$ is the normalized conditional probability at each step. Iterating from $i=0$ to $n_b-1$ samples $x_t$ from \eref{eq:app-readout-born} by the chain rule of conditional probabilities. Retaining the cut label keeps all periodic-boundary sectors coherent because the quadratic form takes the squared modulus of their sum rather than the sum of their squared moduli. \Fref{fig:app-coherent} depicts this cached branching.

The suffix cache can be constructed in $\cO\left(n\chi^3d_{\rmc}^6\right)$ arithmetic operations using dense matrices of dimension at most $\chi d_{\rmc}^2$, once the pair transfer maps are available. With the suffix cache built, each quadratic form acts on a length-$\chi d_{\rmc}^2$ vector in $\cO\left(\chi^2d_{\rmc}^4\right)$ time, giving $\cO\left(bn\chi^2d_{\rmc}^4\right)$ shot-dependent work for $b$ shots.

Fix a covering execution schedule and a target $P\in\cM$ with hit count $N_P\ge 1$. For each shot $t$ whose circuit $U^{(t)}$ hits $P$, conjugation gives $U^{(t)}PU^{(t)\dagger}=(-1)^{\varphi_{t,P}}Z^{z_{t,P}}$ for a stored sign bit $\varphi_{t,P}\in\{0,1\}$ and support bit vector $z_{t,P}\in\{0,1\}^n$ (where $Z^z=\bigotimes_k Z_k^{z_k}$). From the readout bit string $x_t$, we decode the parity outcome
\begin{equation}
    o_{t,P}=(-1)^{\varphi_{t,P}+z_{t,P}\cdot x_t},
    \label{eq:app-decoding}
\end{equation}
where the inner product $z_{t,P}\cdot x_t$ is taken modulo $2$. On a hit, the outcome is the eigenvalue of $U^{(t)}PU^{(t)\dagger}$ in the computational basis. By the Born rule,
\begin{equation}
    \bbE[o_{t,P}]=\braket{\psi|U^{(t)\dagger}\left[(-1)^{\varphi_{t,P}}Z^{z_{t,P}}\right]U^{(t)}|\psi}=\braket{\psi|P|\psi}.
    \label{eq:parity-expectation}
\end{equation}
Thus, averaging over the $N_P$ hits is unbiased, while misses enter neither the sum nor $N_P$.

To evaluate \eref{eq:app-decoding} efficiently, pack each circuit-specific $z_{t,P}$ and readout $x_t$ into $n_{\rmw}=\lceil n/32\rceil$ zero-padded 32-bit words $Z_{t,P,r}$ and $u_{t,r}$ ($r=0,\ldots,n_{\rmw}-1$). Then
\begin{equation}
    z_{t,P}\cdot x_t\equiv\sum_{r=0}^{n_{\rmw}-1}
    \popcount(Z_{t,P,r}\mathbin{\&}u_{t,r})\pmod 2,
    \label{eq:app-packed-parity}
\end{equation}
where $\mathbin{\&}$ denotes bitwise AND, and $\popcount$ counts set bits. The packed readout is reused across all targets, and chunked accumulation retains only exact signed sums and hit counts rather than per-shot arrays.
\subsection{Benchmark setup and statistical estimation}
\label{sec:app-protocol}

\emph{Hamiltonians, reference states, and estimator error.} Across all seven molecular benchmarks (H$_2$, LiH, BeH$_2$, H$_2$O, NH$_3$, C$_2$, and HCl), every compared arm uses the same Jordan--Wigner Hamiltonian from \rcite{HadfieldAdaptiveShadows}, restricted to nonidentity Pauli terms with $|c_P|\ge 10^{-5}$, and the same bond-$16$ reference MPS. We evaluate errors against the MPS expectation $E_{\mathrm{ref}}$ of this retained Hamiltonian (matching the estimators' constant-term convention) rather than the exact ground-state energy. Given $R$ independent measurement trajectories yielding energy estimates $\whE_r(b)$ at shot budget $b$, the aggregate mean absolute error is
\begin{equation}
    \MAE(b)=\frac{1}{R}\sum_{r=1}^R
    \bigl|\whE_r(b)-E_{\mathrm{ref}}\bigr|.
    \label{eq:app-aggregate-mae}
\end{equation}
For the main-text chemical-accuracy benchmark (\fref{fig:benchmark}), \textsf{Joint} and \textsf{Greedy} optimize $L_{1/2}$ at brickwall depths $D=0$--$3$ and repeat a fixed covering batch of $b_0=2\times 10^4$ shots for $n<16$ or $b_0=4\times 10^4$ shots for $n\ge 16$, whereas product-basis \textsf{SG} ($D=0$) generates a single-pass schedule~\cite{GreschK25}.

\emph{Power-law threshold fitting and seed median.} To estimate the shot count for chemical accuracy with low variance, we fix the circuit order before sampling and use five independent seeds ($R=100$ trajectories per seed) for each arm and molecule. We evaluate each seed at checkpoints spaced by $2\times 10^4$ shots, continuing to $1.2$ times its first checkpoint satisfying $\MAE(b)\le 1.6$~mHa, rounded up to the grid. Each seed reached the threshold on its executed grid. For each arm, we align its five seeds to their shared checkpoint grid ending at $b_{\max}$ and fit the power-law decay $\MAE(b)\approx A b^{-c}$ on the window $b\ge 0.1 b_{\max}$ by raw-scale nonlinear least squares. At each checkpoint $b$, the residual is weighted by $1/\SE(b)^2$, where $\SE(b)$ is the population standard deviation of the $R$ absolute errors $|\whE_r(b)-E_{\mathrm{ref}}|$ in \eref{eq:app-aggregate-mae} divided by $\sqrt{R}$. Writing $\epsilon_{\mathrm{chem}}=1.6$~mHa, solving $A b_\star^{-c}=\epsilon_{\mathrm{chem}}$ yields one fitted threshold $b_\star=(A/\epsilon_{\mathrm{chem}})^{1/c}$ per seed, and we report the median across the five seeds. Of the $63$ arm--molecule medians, $18$ fall outside the shared fit window (including $14$ slightly beyond $b_{\max}$), yet the resulting cross-molecule medians agree closely with raw observed first crossings.

\emph{Standard errors from pooled trajectories.} We quantify sampling uncertainty for both the fitted thresholds in \fref{fig:benchmark} and the fixed-shot MAEs in \tabref{tab:app-fixed-shot-mae} via a pooled-trajectory bootstrap over the $500$ trajectories (five seeds of $100$ trajectories each). In each of $1{,}000$ bootstrap replicates, we draw five groups of $100$ whole trajectories with replacement from the pooled $500$, recompute the five group MAEs from \eref{eq:app-aggregate-mae} (together with their checkpoint weights and power-law fits on the same window for \fref{fig:benchmark}), and take the median across the five groups. The sample standard deviation of these $1{,}000$ replicate medians gives the $\pm 1$ standard error. In \fref{fig:benchmark}, we divide each arm's median threshold and standard error by the fixed molecular \textsf{SG} median; these error bars therefore reflect numerator sampling uncertainty. They do not include uncertainty in the denominator, its covariance with the numerator, or design, model, and stopping uncertainty.

\emph{Reference implementation and ablation settings.} Algorithms~\ref{alg:price-outer} and~\ref{alg:weighted-hit-oracle} present self-contained reference versions of our outer and inner routines. In the molecular benchmarks, the outer loop adaptively selects among the sharpening exponents $\gamma\in\{1,1.5,2,3\}$ and terminates once candidate scores stall near $1$, while inner \textsf{Joint} queries warm-start Adam from library circuits and polish the projected circuit with single-gate sweeps. Under $L_1$ over $2\times 10^4$ shots, $D=2$ \textsf{Joint} exhibits the same circuit compression as \fref{fig:mechanism}(d), using $26$--$961$ distinct circuits across the seven molecules versus $91$--$12{,}902$ for \textsf{SG}.

For the single-query ablation in \fref{fig:mechanism}(b,c), we freeze $\eta$ at an intermediate $500$-call $D=2$ \textsf{Joint} NH$_3$ library and evaluate $64$ paired Gaussian logit perturbations (variance $0.32$ around uniform one-qubit and canonical two-qubit priors, $\omega_P=\ell_P$, no library seeding). Conditional projection visits two-qubit layers from deepest to shallowest and then one-qubit layers from shallowest to deepest. \textsf{Joint} runs $900$ Adam steps at learning rate $0.03$, \textsf{Var Greedy} projects directly without Adam, and \textsf{Var Greedy+Sweep} adds up to two improving single-gate sweeps.

\subsection{Additional comparisons at a fixed shot budget}
\label{sec:app-fixed-shot}

Estimating the shot count for chemical accuracy requires $10^5$--$10^7$ shots per molecule and trajectory. To compare more baselines without fitting an error threshold, we evaluate $18$ measurement arms on all seven molecules at $200{,}000$ physical shots per trajectory.

\begin{table}[!htbp]
    \centering
    \caption{Fixed-shot MAE (mHa) at $200{,}000$ physical shots per
    trajectory.  Entries report the median of five seed MAEs ($100$
    trajectories each) $\pm$ one pooled-bootstrap standard error
    (\sref{sec:app-protocol}).  Boldface marks each molecule's lowest median.}
    \label{tab:app-fixed-shot-mae}
    \small
    \setlength{\tabcolsep}{3.15pt}
    \begin{tabular*}{\textwidth}{@{\extracolsep{\fill}}lccccccc@{}}
        \toprule
        Method & H$_2$ & LiH & BeH$_2$
        & H$_2$O & NH$_3$ & C$_2$
        & HCl\\
        \midrule
        \textsf{LDF-QWC} & $7.76 \pm 0.29$ & $13.21 \pm 0.53$ & $21.84 \pm 0.92$ & $57.50 \pm 2.17$ & $56.32 \pm 2.43$ & $60.89 \pm 2.41$ & $252.89 \pm 10.03$\\
        \textsf{LBCS} & $7.50 \pm 0.32$ & $7.08 \pm 0.27$ & $16.09 \pm 0.63$ & $27.35 \pm 1.14$ & $34.87 \pm 1.30$ & $65.20 \pm 2.53$ & $99.74 \pm 4.16$\\
        \textsf{Derand} & $2.94 \pm 0.12$ & $2.53 \pm 0.09$ & $5.29 \pm 0.19$ & $12.48 \pm 0.54$ & $14.56 \pm 0.66$ & $21.83 \pm 0.93$ & $43.29 \pm 1.74$\\
        \textsf{APS} & $55.08 \pm 2.22$ & $31.84 \pm 1.22$ & $49.19 \pm 1.83$ & $73.96 \pm 3.10$ & $71.86 \pm 2.84$ & $481.83 \pm 19.77$ & $190.97 \pm 8.01$\\
        \textsf{OGM} & $2.98 \pm 0.12$ & $2.28 \pm 0.09$ & $5.17 \pm 0.21$ & $13.56 \pm 0.52$ & $15.23 \pm 0.63$ & $19.38 \pm 0.83$ & $41.91 \pm 1.82$\\
        \textsf{SG} & $2.28 \pm 0.09$ & $1.96 \pm 0.08$ & $3.95 \pm 0.15$ & $6.00 \pm 0.26$ & $7.99 \pm 0.33$ & $13.76 \pm 0.56$ & $16.32 \pm 0.68$\\
        \midrule
        \makebox[5.6em][l]{\textsf{DSS}}($D=0$) & $2.51 \pm 0.10$ & $2.66 \pm 0.11$ & $4.82 \pm 0.19$ & $8.31 \pm 0.34$ & $11.10 \pm 0.42$ & $18.59 \pm 0.74$ & $19.67 \pm 0.88$\\
        \makebox[5.6em][l]{}($D=1$) & $2.74 \pm 0.10$ & $2.57 \pm 0.11$ & $4.36 \pm 0.18$ & $8.89 \pm 0.35$ & $11.13 \pm 0.45$ & $15.62 \pm 0.62$ & $20.55 \pm 0.86$\\
        \makebox[5.6em][l]{}($D=2$) & $1.99 \pm 0.08$ & $2.43 \pm 0.10$ & $3.82 \pm 0.16$ & $8.43 \pm 0.32$ & $10.44 \pm 0.41$ & $16.49 \pm 0.62$ & $22.64 \pm 0.91$\\
        \makebox[5.6em][l]{}($D=3$) & $2.07 \pm 0.09$ & $2.27 \pm 0.10$ & $4.07 \pm 0.16$ & $8.38 \pm 0.32$ & $9.61 \pm 0.40$ & $13.76 \pm 0.55$ & $20.69 \pm 0.84$\\
        \midrule
        \makebox[5.6em][l]{\textsf{Joint} $L_{1/2}$}($D=0$) & $2.63 \pm 0.10$ & $1.78 \pm 0.07$ & $3.61 \pm 0.13$ & $5.79 \pm 0.24$ & $8.01 \pm 0.34$ & $12.87 \pm 0.56$ & $14.79 \pm 0.62$\\
        \makebox[5.6em][l]{}($D=1$) & $1.89 \pm 0.08$ & $1.56 \pm 0.06$ & $3.04 \pm 0.13$ & $5.16 \pm 0.23$ & $7.96 \pm 0.32$ & $9.48 \pm 0.44$ & $14.55 \pm 0.61$\\
        \makebox[5.6em][l]{}($D=2$) & $1.75 \pm 0.07$ & $1.32 \pm 0.05$ & $2.54 \pm 0.11$ & $3.98 \pm 0.17$ & $5.03 \pm 0.21$ & $5.62 \pm 0.23$ & $11.44 \pm 0.45$\\
        \makebox[5.6em][l]{}($D=3$) & $1.62 \pm 0.07$ & $1.48 \pm 0.06$ & $2.25 \pm 0.09$ & {\boldmath$3.64 \pm 0.15$} & {\boldmath$4.95 \pm 0.20$} & {\boldmath$4.87 \pm 0.20$} & {\boldmath$7.81 \pm 0.31$}\\
        \midrule
        \makebox[5.6em][l]{\textsf{Joint} $L_1$}($D=0$) & $2.41 \pm 0.10$ & $1.62 \pm 0.07$ & $3.55 \pm 0.14$ & $5.94 \pm 0.23$ & $7.84 \pm 0.34$ & $12.73 \pm 0.53$ & $15.88 \pm 0.63$\\
        \makebox[5.6em][l]{}($D=1$) & $1.82 \pm 0.07$ & $1.50 \pm 0.06$ & $2.92 \pm 0.12$ & $5.45 \pm 0.22$ & $7.61 \pm 0.31$ & $10.84 \pm 0.43$ & $14.33 \pm 0.62$\\
        \makebox[5.6em][l]{}($D=2$) & {\boldmath$1.54 \pm 0.06$} & {\boldmath$1.20 \pm 0.05$} & $2.16 \pm 0.09$ & $4.19 \pm 0.16$ & $5.09 \pm 0.21$ & $5.92 \pm 0.24$ & $9.68 \pm 0.44$\\
        \makebox[5.6em][l]{}($D=3$) & $1.57 \pm 0.07$ & $1.54 \pm 0.06$ & {\boldmath$2.13 \pm 0.10$} & $3.99 \pm 0.16$ & $5.01 \pm 0.20$ & $5.10 \pm 0.20$ & $8.85 \pm 0.35$\\
        \bottomrule
    \end{tabular*}
\end{table}

The results in \tabref{tab:app-fixed-shot-mae} show the advantage of shallow joint optimization over the tested baselines. At every entangling depth $D=1,2,3$, both \textsf{Joint} objectives ($L_{1/2}$ and $L_1$) achieve lower median MAE than every product-basis comparator---including \textsf{SG}---on all seven molecules. Compared with derandomized shallow shadows (\textsf{DSS})~\cite{VanKirk24DSS} at matched depth, \textsf{Joint} $L_{1/2}$ improves median MAE in $27$ of $28$ cells and \textsf{Joint} $L_1$ improves all $28$ of $28$ cells. As in the main-text chemical-accuracy benchmark, the gains are particularly pronounced for some larger molecules: at $D=3$, \textsf{Joint} $L_{1/2}$ lowers the $200{,}000$-shot MAE relative to \textsf{DSS} by factors of $2.8$ on C$_2$ ($4.87$ versus $13.76$~mHa) and $2.6$ on HCl ($7.81$ versus $20.69$~mHa), and relative to \textsf{SG} by factors of $2.8$ and $2.1$, respectively. Meanwhile, $L_{1/2}$ and $L_1$ track each other closely across all molecules and depths, indicating that the improvements are not sensitive to the choice between these two exponents.

All arms share the molecular Hamiltonians, reference matrix-product states, and statistics from the five seeds and pooled bootstrap detailed in \sref{sec:app-protocol}; only the physical shot count is matched. The product-basis baselines comprise qubit-wise commuting grouping with largest-degree-first ordering (\textsf{LDF-QWC}), locally biased classical shadows (\textsf{LBCS}), derandomized shadows (\textsf{Derand}), adaptive Pauli shadows (\textsf{APS}), overlapped grouping (\textsf{OGM}), and \textsf{SG}~\cite{VerteletskyiYI20QWC,HadfieldEtAl20LBCS,HuangKP21,Hadfield21APS,WuEtAl23,GreschK25}. Outcome-adaptive estimators such as \textsf{AEQuO}~\cite{ShlosbergEtAl23AEQuO} and unrestricted Cliffordized grouping schedules~\cite{JorgensenEtAl26Variance} lie outside this outcome-nonadaptive, bounded-depth benchmark. For \textsf{OGM}, we use a modified implementation that optimizes the group probabilities with Adam rather than the original local nonlinear optimizer~\cite{WuEtAl23} (zero-filling any unhit retained terms on NH$_3$, C$_2$, and HCl). Among shallow-Clifford methods ($D=0$--$3$), \textsf{DSS} optimizes its exponential cost function at $\epsilon=0.1$ over $200{,}000$ shots using an $\{\I2,\CX,\SW\}$ two-qubit prior (with its final layer on $(1,2),(3,4),\ldots$). \textsf{Joint} $L_{1/2}$ simply repeats each $20{,}000$- or $40{,}000$-shot covering batch ten or five times with independent readout, whereas \textsf{Joint} $L_1$ optimizes dedicated schedules.

\subsection{Scale dependence of exponential loss functions}
\label{sec:app-proxy-saturation}

Unlike our homogeneous $L_\alpha$ losses, fixed-$\epsilon$ exponential confidence proxies~\cite{HuangKP21,VanKirk24DSS},
\begin{equation}
    L_{\exp}(\epsilon)=\sum_{P\in\cM}w_P\exp\left(-\frac{\epsilon^2 N_P}{2}\right),
    \label{eq:exponent-loss}
\end{equation}
are not scale-invariant in $N_P$: their marginal gain $w_P\epsilon^2\exp\left(-\epsilon^2 N_P/2\right)/2$ decays on the preset scale $N_P\sim\epsilon^{-2}$, which can misallocate shots whenever the operating budget departs from $\epsilon^{-2}$. Homogeneous $L_\alpha$ losses instead produce $\epsilon$-free marginal gains and budget-independent shot proportions [Eqs.~\eqref{eq:cert-scaling} and~\eqref{eq:price-prices}].

\begin{figure}[!htbp]
    \centering
    \includegraphics[width=0.92\textwidth]{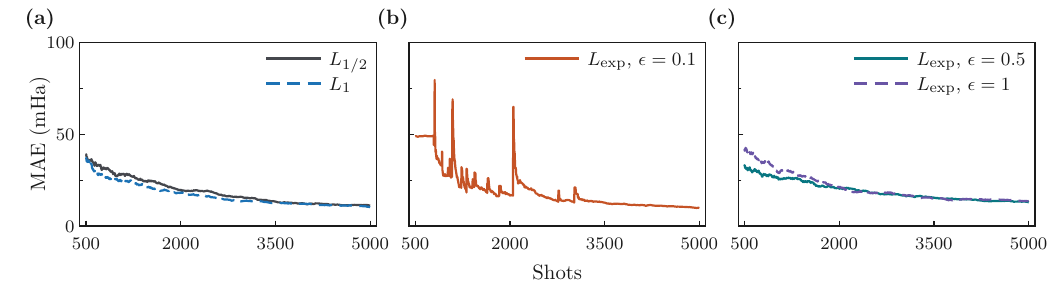}\par
    \setlength{\abovecaptionskip}{1pt}
    \caption{Mean absolute energy error versus shot count for H$_2$
    at brickwall depth $D=1$, evaluated over $100$ measurement runs of one
    fixed design per method.  Panels show unsmoothed prefix MAEs for
    (a)~$L_{1/2}$ and $L_1$, (b)~$L_{\exp}$ at $\epsilon=0.1$, and
    (c)~$L_{\exp}$ at $\epsilon=0.5$ and $\epsilon=1$.}
    \label{fig:app-overfit}
\end{figure}

\Fref{fig:app-overfit} compares $L_{1/2}$ and $L_1$ against $L_{\exp}(\epsilon)$ on H$_2$ at brickwall depth $D=1$ over $100$ measurement runs of one fixed design per method. Between $500$ and $5{,}000$ shots, the $L_{1/2}$ and $L_1$ MAEs drop smoothly from $39.1$ and $37.4$~mHa to $11.1$ and $10.2$~mHa, respectively. By contrast, the $\epsilon=0.1$ proxy spikes to $79.6$~mHa at shot $807$ and finishes at $9.7$~mHa while still leaving $28/184$ Pauli terms unmeasured; raising $\epsilon$ to $0.5$ or $1$ suppresses intermediate spikes but degrades the final error to $12.9$ and $13.5$~mHa. Thus none of the tested choices of $\epsilon$ matches both the stability and final accuracy of $L_\alpha$. Here all curves share the reference MPS of \sref{sec:app-protocol}; prefixes reuse each trial's shot sequence (correlating adjacent points), and only the exponential proxies zero-fill unmeasured terms, whereas the $L_\alpha$ schedules are fully covered.

\end{document}